\documentclass[
  aps,
  prl,
  reprint,
  superscriptaddress,
  nofootinbib,
  floatfix,
  longbibliography
]{revtex4-2}

\usepackage{amsmath}
\usepackage{amssymb}
\usepackage{bm}
\usepackage{graphicx}
\usepackage{float}
\usepackage[nopatch=footnote]{microtype}
\usepackage[normalem]{ulem}
\usepackage{xcolor}
\let\oldig\includegraphics
\renewcommand{\includegraphics}[2][]{\IfFileExists{#2}{\oldig[#1]{#2}}{\fbox{\parbox{0.9\columnwidth}{\centering missing figure: \detokenize{#2}}}}}

\newcommand{\Lm}{L_{\mathrm{M}}}

\begin{document}
\addtocontents{toc}{\protect\setcounter{tocdepth}{-1}}
\title{Cone-Selective Aharonov--Bohm Flux from a Dislocation in Twisted Bilayer Graphene}

\author{Donghao Liu}
\email[Contact author: ]{donghaoliu@gbu.edu.cn}
\affiliation{School of Science, Great Bay University,
Dongguan 523000, China}

\author{Dmitri Gutman}
\affiliation{Department of Physics, Bar-Ilan University,
Ramat Gan 52900, Israel}

\date{\today}

\begin{abstract}
An elementary dislocation in one layer of twisted bilayer graphene is a mesoscopic moir\'e defect. Despite hybridization, Dirac
cones remember their layer of origin: the dislocated layer's cone sees exactly a third of a flux quantum, opposite in the two
valleys; the other none. This Aharonov--Bohm flux deflects electrons into a valley Hall current without Berry curvature; valley
polarization makes it a charge Hall signal. A displacement field tunes the deflection by moving carriers between cones.
Atomistic calculations confirm this at low density; at higher density the mean deflection fades.
\end{abstract}

\maketitle

\begin{figure}[!t]
\centering
\includegraphics[width=0.92\columnwidth]{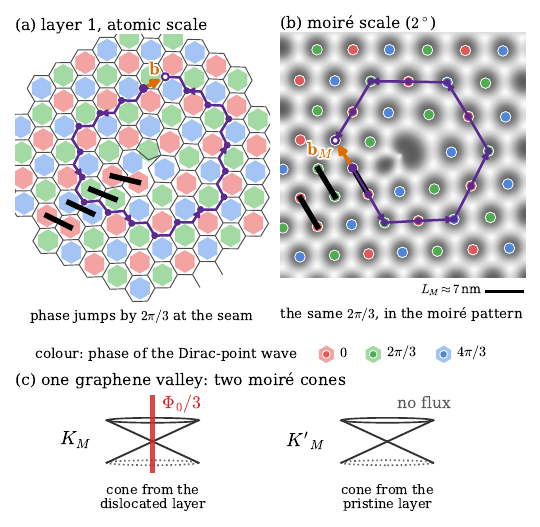}
\caption{Where the flux comes from. (a) Layer~1 with an edge
dislocation (Burgers vector $\mathbf b=\mathbf a_1$). The three colours encode
the phase $e^{i\mathbf K\cdot\mathbf R}$ of the graphene Dirac-point wave.
In a perfect lattice neighbouring hexagons always differ in colour. The
purple circuit (three steps per direction) closes in a perfect
lattice but around the core it misses by $\mathbf b$ (orange). Every
such loop crosses a seam marked by black bars connecting like-coloured
neighbours (see also Ref.~\cite{Garcia2026}). The phase mismatch
$\mathbf K\cdot\mathbf b=4\pi/3\equiv-2\pi/3$ corresponds to an Aharonov--Bohm
flux of magnitude $\Phi_0/3$. (b) The moir\'e pattern (interlayer
tunneling at $2^\circ$) magnifies the dislocation. Its AA spots,
coloured by the phase of a wave at a moir\'e Brillouin-zone
corner, show the same seam. The circuit (two steps per
direction) misses by $\mathbf b_M$ (orange), about thirty times larger,
yet the phase mismatch is unchanged. (c) In the cone inherited
from the dislocated layer, the pristine-layer component at these
momenta acquires the same phase from the moir\'e translation,
so hybridization cannot dilute the flux. In the other cone the
layers exchange roles and the two phases cancel. Only the first
cone carries flux, with opposite signs in the two valleys.}
\label{fig:tbg_dislocation_schematic}
\end{figure}

In a moir\'e material the relative registry of the layers is magnified by the moir\'e pattern~\cite{Cosma2014}, so a defect in one layer
becomes a defect of the whole superlattice: an atomic dislocation turns into a dislocation of the moir\'e lattice, a
mesoscopic defect (Fig.~\ref{fig:tbg_dislocation_schematic}). Such defects have been imaged in tear-and-stack twisted
bilayer graphene (TBG)~\cite{deJong2022}. How does such a defect
affect electron transport in a moir\'e material? A dislocation acts in two different ways. Its
strain field, magnified by the moir\'e pattern, acts locally: it shifts the Dirac point and the local energy, as a
valley-dependent gauge field and a scalar potential~\cite{GuineaKatsnelsonGeim2010,Katsnelson2010,Levy2010}, and pushes
electrons that pass through it. Its core acts globally~\cite{AharonovBohm1959,Kawamura1978}: in a single layer it carries a fractional Aharonov--Bohm
flux~\cite{Mesaros2009,Garcia2026}, which exerts no force anywhere outside the core and is felt only
through the phase an electron accumulates around it. Which of the two decides how the electrons are deflected? In a moir\'e
bilayer every low-energy state is shared between the dislocated and the pristine layer. We answer this question for TBG, the prototypical moir\'e material. In TBG the question is sharpest, because its
Dirac cones carry no Berry curvature: the combined symmetry $C_2\mathcal T$ forces it to vanish away from the Dirac
points~\cite{Po2018}. A valley Hall effect, which in gapped graphene comes from the curvature of the
bands~\cite{Haldane2004,Xiao2007,Gorbachev2014}, must then come from the defect, through the anomalous terms of
scattering, skew scattering and side jump~\cite{Sinitsyn2006,Sinitsyn2007,Sinitsyn2008,Nagaosa2010,Ado2016,Messica2023,Xu2017}.

Hybridization does not dilute the flux. In each graphene valley, the moir\'e Dirac cone inherited from the dislocated layer
sees an Aharonov--Bohm flux of exactly $\pm\Phi_0/3$, opposite in the two valleys, while the other cone sees none. Both cones
feel the smooth fields of the strain. At low density the flux, not the magnified strain, deflects the electrons, in opposite
directions in the two valleys; the strain reshapes the flow. The core, about one moir\'e period across, matters once
the electron wavelength is short enough to resolve it. The opposite deflections give a pure valley Hall current;
valley polarization turns it into a charge Hall signal. A displacement field tunes the deflection by moving the carriers
between the two cones.

\paragraph{Local fields and a global phase.}
Each graphene valley of TBG, $K$ ($\eta=+$) or $K'$ ($\eta=-$), has two Dirac cones, at the corners $K_M$ ($\xi=+$) and $K'_M$ ($\xi=-$) of the
moir\'e Brillouin zone. Without tunneling each cone belongs to one layer: in valley $K$ the cone at $K_M$ comes from layer~1 and the cone at $K'_M$ from
layer~2; in valley $K'$ the two are exchanged. In short, the cone $\xi=\eta$ comes from layer~1 and the cone $\xi=-\eta$ from layer~2.
Near each corner
\begin{equation}
H_{\eta\xi}=\xi\hbar v_*\big[\eta(k_x-A_x)\sigma_x+(k_y-A_y)\sigma_y\big]+U ,
\label{eq:main-H}
\end{equation}
with $v_*$ the renormalized velocity~\cite{BistritzerMacDonald2011} and $\mathbf k$ measured from the corner. Around the
core, the strain of layer~1 and the resulting change of local stacking produce three smooth fields (Supplemental Material~\cite{SM},
Sec.~\ref{sec:S-fields}). A gauge field $\mathbf A$ whose pseudomagnetic field is multipolar,
\begin{equation}
B(r,\varphi)\propto\frac{\hbar}{er^2}\sum_{m=2,4}\big[c_m\cos m\varphi+s_m\sin m\varphi\big],
\label{eq:main-B}
\end{equation}
with zero angular average at every radius, so that it encloses no flux. A pseudo-electric potential $U$, a dipole
perpendicular to the Burgers vector, of opposite sign on the two cones~\cite{Ochoa2020}. And a local change of the twist angle and heterostrain,
which makes the Dirac velocity non-uniform. The shear also tilts the cones slightly, and a displacement field
adds a small gauge field of its own; both are included in the results below and change them little (Supplemental Material,
Sec.~\ref{sec:S-scattering}). The moir\'e pattern magnifies the dipole and the velocity change, and relative to the
Fermi energy all three grow as $v_*$ decreases. In addition, $\mathbf A$
contains the core flux, $\oint\mathbf A_{\rm core}\cdot d\mathbf l=2\pi\Phi/\Phi_0$ on any circle around the core.  It produces no field outside the core.

\paragraph{Why hybridization cannot dilute the flux.}
On a circuit far from the core ($r\gg L_M$) the displacement of layer~1 changes by $\mathbf b$, which translates the moir\'e
pattern by one lattice vector $\mathbf b_M$ [Fig.~\ref{fig:tbg_dislocation_schematic}(b)]. The interlayer momentum transfers
$\mathbf q_j$ satisfy $\mathbf q_j\cdot\mathbf b_M=\mathbf K_j\cdot\mathbf b$, with $\mathbf K_j$ the three equivalent Dirac momenta
of valley $K$: the moir\'e magnification preserves the translation phase.
At the corner of the dislocated layer ($\xi=\eta$), the layer-1 component acquires the atomic
phase factor $z_\eta=e^{i\eta\mathbf K\cdot\mathbf b}$, and the layer-2 component, whose momenta are offset from this corner by
$\eta\mathbf q_j$, acquires exactly the same factor from the moir\'e translation. At the other corner ($\xi=-\eta$), the offsets
$-\eta\mathbf q_j$ of layer~1 give the inverse factor $z_\eta^{-1}$, which cancels the atomic phase, while layer~2 acquires
neither. In both cases the phase is common to the whole hybridized state, irrespective of the layer weights.
The two Dirac-point states of a corner can also mix along the circuit, as described by the Wilson loop
\begin{equation}
W_{\eta\xi}=\begin{cases}z_\eta R_{\eta\xi},&\xi=\eta,\\ R_{\eta\xi},&\xi=-\eta,\end{cases}
\qquad R_{\eta\xi}\in SU(2).
\label{eq:main-W}
\end{equation}
The rotation $R_{\eta\xi}$ has a traceless generator by $C_3$ symmetry and reduces to the identity for decoupled layers
(Supplemental Material, Sec.~\ref{sec:S-core-flux}). Hybridization can thus rotate the doublet but cannot change its common
phase. For an elementary dislocation $\mathbf K\cdot\mathbf b=\pm2\pi/3$ modulo $2\pi$: the cone inherited from the dislocated
layer carries the full graphene flux $\pm\Phi_0/3$, of opposite sign in the two valleys, and the other cone none, for any
twist angle and tunneling, as long as $C_3$ pins the Dirac points to the moir\'e corners. The numbers below are for $2^\circ$
unless stated otherwise.

\begin{figure*}[t]
\centering
\includegraphics[width=\textwidth]{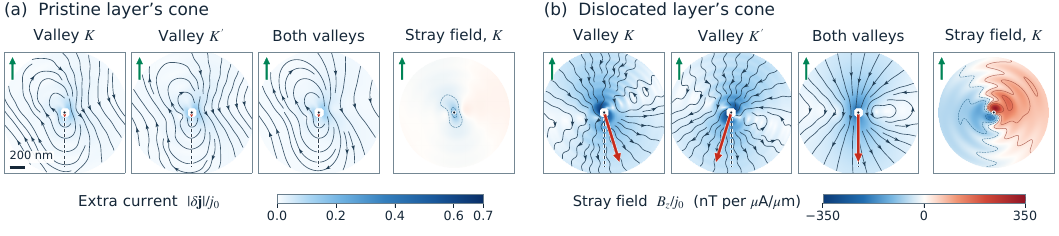}
\caption{A dislocation in a current at low density ($2^\circ$, $10^{10}\,$cm$^{-2}$, continuum model with a point-like core), with the carriers put
by a displacement field into the cone of (a) the pristine and (b) the dislocated layer. First three maps: extra current that the defect adds to a
uniform current (green arrow), averaged over the direction of the current, which keeps its Hall part; red arrow: net extra current, dashed:
straight back.
The ripples in (b) are interference fringes with period
$\pi/k\approx180\,\mathrm{nm}$.
The current is carried by valley $K$, by valley $K'$, or by both equally, as in an unpolarized sample. Fourth map: stray field
$20\,$nm above the sample, valley $K$ alone, per unit current.}
\label{fig:main-flow}
\end{figure*}

\paragraph{What symmetry allows.}
Two symmetries decide what each part of this geometry can do. The first is time reversal of the crystal, which maps
one graphene valley onto the other and reverses the flux and the pseudomagnetic field but not the pseudo-electric
potential. For the defect it implies an Onsager relation: the sideways (Hall) part of the momentum the defect takes from the
current is exactly opposite in the two valleys, while the rest, the resistance of the defect including its dependence on the
current direction, is the same in both if the valleys do not mix. The core mixes them somewhat, but the Hall parts remain opposite once
all scattered electrons are counted (Supplemental Material, Sec.~\ref{sec:S-onsager}). Without valley polarization the Hall part therefore cancels exactly,
and the effect is a pure valley current, which carries no charge current and no stray field. A charge Hall signal needs valley polarization, and its sign
follows the polarization; spontaneously valley-polarized states of TBG~\cite{Sharpe2019,Serlin2020,Grover2022} are found
near the magic angle, outside the dispersive regime of our model. In uniform TBG, valley polarization alone
preserves $C_2\mathcal T$, since both $C_2$ and $\mathcal T$ exchange the two valleys, and $C_2\mathcal T$ forbids an anomalous
Hall effect, even in a perpendicular electric field~\cite{Penaranda2026}. A single dislocation breaks it: $C_2$ reverses its Burgers vector, $\mathcal T$ does not. Its flux can then
deflect electrons within each valley.

The second symmetry acts within one cone. A linearized cone has its own time reversal, $\sigma_y\mathcal K$, which maps
Eq.~\eqref{eq:main-H} onto itself with $\mathbf A\to-\mathbf A$, and skew scattering within one valley requires breaking it.
The pseudo-electric potential and the texture preserve it, so by themselves they cannot skew: for them the transverse
cross section vanishes identically, as for a scalar impurity~\cite{Xu2017}. The flux and the gauge field break it, in different ways. The flux
does so through its phase alone. Three terms of Eq.~\eqref{eq:main-H} fall off as $1/r$: the vector potential of the flux, the
smooth strain gauge field and the dipole. Without the core and the texture the scattering problem has no length scale and every cross section has the form
$\sigma=c/k$, with $k$ the Fermi wavenumber measured from the moir\'e Dirac point; the core and the texture add a
dependence on $kr_c$ and on $k\ell$, with $\ell$ the length of the texture. For the flux alone the problem is exact: the phase shifts
$\delta_j=\frac\pi2(|j|-|j-\Phi/\Phi_0|)$ in total angular momentum $j$ give
\begin{equation}
\begin{gathered}
k\sigma_\parallel=2\sin^2(\pi\Phi/\Phi_0),\qquad k\sigma_\perp=\sin(2\pi\Phi/\Phi_0),\\
\tan\theta_H=\sigma_\perp/\sigma_\parallel=\cot(\pi\Phi/\Phi_0) ,
\end{gathered}
\label{eq:main-ab}
\end{equation}
a Hall angle of $30^\circ$ for $\Phi=\Phi_0/3$. This transverse cross section, the fermionic analogue of the Iordanskii force on
a vortex~\cite{Sonin1997}, comes from forward interference of incident and scattered waves~\cite{Shelankov2000}. The gauge field breaks $\sigma_y\mathcal K$
smoothly, but encloses no flux. Nothing forbids it to skew, and it does, mainly through interference with the
pseudo-electric dipole, but an order of magnitude more weakly than the flux (Supplemental Material,
Sec.~\ref{sec:S-scattering}). With all smooth fields and the flux together, the deflection keeps the sign of the flux: the fields
reduce its size, mainly by adding momentum relaxation, but do not reverse it (Supplemental Material, the curve in Fig.~\ref{fig:core-hall}). So far
the core was a point. A finite core that breaks the sublattice symmetry, as the five- and seven-membered rings of a $5|7$ core do, also breaks $\sigma_y\mathcal K$ and can skew, and it can convert one cone into the other; we
return to it below.

\paragraph{Transport.}
For dilute dislocations, transport follows from a Boltzmann equation with all anomalous terms (Supplemental Material,
Sec.~\ref{sec:S-kinetic}), which reproduces the exact wave calculation of the momentum transfer. The smooth fields act as
forces that reshape the flow; the flux exerts no force outside the core and acts only through collisions. Dislocations with opposite Burgers vectors carry opposite flux, so their Hall responses
cancel unless one sign dominates; the three Burgers vectors related by $C_3$ carry the same flux. In bulk the cone without flux is scattered only weakly, carries most of
the current and shunts the Hall response, so the bulk Hall angle is small unless a displacement field empties that cone.

\paragraph{The core.}
The continuum description fails in the core of the moir\'e dislocation, a region about one moir\'e period across. As for a
short-range impurity in a long-range potential~\cite{Messica2023}, the scattering by the flux and the smooth fields can be
solved exactly and the core added through scattering phases (Supplemental Material, Sec.~\ref{sec:S-phases}). At long wavelength the electrons do not resolve the core, and the Hall angle approaches a universal
value. The flux makes this approach slow, because it enhances one partial wave near the core. How low
the density must be depends on the real core, so we compute it. We solve the scattering of a relaxed $5|7$ dislocation in
an atomistic lattice model and match the solution outside the core to the continuum waves of both cones and both valleys
(Supplemental Material, Sec.~\ref{sec:S-lattice}). The atomic core can sit anywhere in the moir\'e cell, depending on how the layers happen to be stacked, and its position
matters, so we repeat the calculation for ten positions that sample the cell evenly.

The result has two regimes (Supplemental Material, Fig.~\ref{fig:lattice}). At low density the electrons in the cone with flux are deflected in the sense of the flux for
every computed position of the core, at twist angles from $4.5^\circ$ down to $2^\circ$, and those in the cone without flux are scattered weakly. The average deflection is somewhat smaller than for an ideal point-like core and approaches that value as the density is lowered. As the density grows, the electrons begin to
resolve the core. It converts them from one cone into the other and shifts the phases of those that stay; both weaken the
interference that produces the deflection (Supplemental Material, Sec.~\ref{sec:S-lattice}). With increasing density the deflection
comes to depend on the position of the core and its average falls to nearly zero; its sense is thus a signature of the flux only at low density.

\begin{figure}[t]
\centering
\includegraphics[width=\columnwidth]{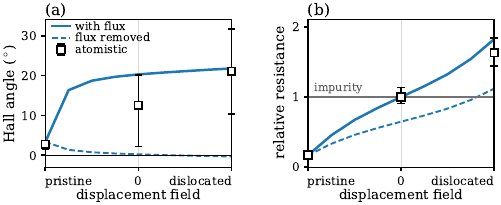}
\caption{Control by the displacement field, whose two ends, at about $\pm0.13\,$V/nm, leave only the cone of the pristine or of the dislocated layer
filled. (a) Hall deflection (valley $K$) and (b) longitudinal resistance of the defect, relative to its value at zero
displacement field (dashed: relative to the solid line at zero field). Lines: model of Fig.~\ref{fig:main-flow}; dashed: flux
removed; grey: charged impurity. Squares: atomistic calculation, average over ten positions of the core in the moir\'e cell; bars: range over
the positions, not an error.}
\label{fig:main-switch}
\end{figure}

\paragraph{What the current looks like.}
The current around one dislocation makes these statements visible (Fig.~\ref{fig:main-flow}). A uniform current is
carried by both moir\'e cones of a valley, and a displacement field decides how it is shared: the two cones come
from different layers, so the field shifts them oppositely in energy and moves the carriers from one to the other~\cite{Phinney2021}. Only
the cone of the dislocated layer sees the flux. When the carriers are in that cone, the dislocation pushes the current
sideways in the sense of the flux, to opposite sides in the two valleys [Fig.~\ref{fig:main-flow}(b)]: in a
valley-polarized state a single dislocation is a microscopic Hall element. Without a field both cones carry current and the
deflection is smaller but has the same sense. When the carriers are in the cone of the pristine layer, only the weak
scattering by the smooth fields and the core remains, and the dislocation hardly disturbs the flow
[Fig.~\ref{fig:main-flow}(a)]. The field therefore tunes the deflection between weak and strong
[Fig.~\ref{fig:main-switch}(a)]. It also strongly changes the longitudinal resistance of the dislocation, i.e., the momentum it takes from the current along the
direction of flow [Fig.~\ref{fig:main-switch}(b)]. The deflection is due to the flux; the change of the resistance is due in large part to the
pseudomagnetic field, which is much stronger on the cone of the dislocated layer. The maps use a point-like core; the atomistic calculation with the field gives the same switching for every computed
position of the core [squares in Fig.~\ref{fig:main-switch}]. Without valley polarization the Hall contributions of the two valleys cancel at any displacement
field, and the current is pushed straight back [Fig.~\ref{fig:main-flow}, both valleys]. An ordinary charged impurity pushes the
current straight back in each valley separately, because a potential cannot break the time reversal of one cone, and its effect does not depend on
the displacement field, because its long-range potential acts on both cones alike.

The flux gives the deflection; the strain fields shape the rest of the pattern, and symmetry tells which field gives what (Supplemental
Material, Table~\ref{tab:S-sources}). In particular, the polar dipole and texture break inversion and allow the defect to rectify an ac current
(Supplemental Material, Sec.~\ref{sec:S-rectification}). Because the defect is anisotropic, the deflection measured for one
direction of the current also contains an anisotropic part, which swings as the current is rotated and averages out.
Through the pseudomagnetic field this part can differ between the valleys even without the flux, so the Hall deflection is the average over current
directions, as in Fig.~\ref{fig:main-flow} (Supplemental Material, Fig.~\ref{fig:flow}). Closer to the defect the pattern is a wave phenomenon, with Friedel-like oscillations
$\propto\cos2kr$, and the maps are computed from the scattering states.

\paragraph{What an experiment measures.} Scanning magnetometry, with a nanoSQUID on a tip or NV centres~\cite{Vasyukov2013,Ku2020,Uri2020,Grover2022},
images the stray field of the total charge current around a single dislocation, from which the current map is reconstructed.
In an unpolarized sample the Hall parts of the two valleys cancel. The rest of the disturbance remains, much stronger when the carriers are in the cone with
flux [Fig.~\ref{fig:main-flow}, both valleys]; its calculated field $20\,$nm above the sample peaks at $9$ to $17\,$nT for a sheet current of $0.1\,\mu$A/$\mu$m, within linear response.
This contrast shows that the dislocation couples to one cone, but it is not evidence for the flux: strain alone [Fig.~\ref{fig:main-switch}(b), dashed]
and point defects in one layer also produce it (Supplemental Material, Sec.~\ref{sec:S-current-flux-removed}).

The evidence for the flux is the Hall deflection. To see it the two valleys must carry different currents, which requires a valley-selective drive~\cite{DeBeule2020} or a gapless
valley-polarized state, not yet known in TBG (Supplemental Material, Sec.~\ref{sec:S-onsager}). The deflection then follows the cone that carries the flux: it is
large with only that cone filled and small with only the pristine layer's cone filled [Fig.~\ref{fig:main-switch}(a)]. A field beyond this second limit fills the cone with flux
with holes, which the flux deflects opposite to electrons, and for a point-like core the deflection reverses; without the flux it stays small (Supplemental Material,
Sec.~\ref{sec:S-current-flux-removed}). The Hall angle follows in three steps. The stray field of a current carried by one valley [Fig.~\ref{fig:main-flow}], which peaks at about $35\,$nT
for $0.1\,\mu$A/$\mu$m with only the cone with flux filled and unchanged valley populations, is inverted to the two-dimensional current map. The uniform current is subtracted, and the
extra current is averaged over a ring around the defect at least one Friedel period wide. This is repeated for two
orthogonal directions of the current and for both valley polarizations: the part transverse to the current that is
antisymmetric under exchange of the two directions and reverses with the polarization is the Hall part, and its ratio to the
backward part estimates $\tan\theta_H$ (Supplemental Material, Sec.~\ref{sec:S-current-flux-removed}). The sample must be cold, homogeneous in density and strain, and
ballistic over the few hundred nanometres of the pattern.

\paragraph{Conclusion.}
A dislocation in one layer of a moir\'e bilayer is magnified into a mesoscopic, strongly strained defect, yet what
decides how it deflects electrons is set at the atomic scale: the phase $\mathbf K\cdot\mathbf b$ of the dislocated layer.
The moir\'e pattern hands the same phase to the pristine layer, so hybridization cannot dilute it. In TBG the cone
inherited from the dislocated layer sees exactly a third of a flux quantum, of opposite sign in the two valleys, the other
cone sees none, and both feel the smooth pseudo-fields of the strain. This separates the roles of topology and geometry.
The flux acts on no trajectory and enters only through collisions, yet it produces the valley Hall deflection; the
magnified strain acts as a force that reshapes the flow but barely deflects it. The core sets the range where this holds.
At low density the flux fixes the sense of the deflection for every position of the core that we computed; at higher
density the core converts electrons between the cones and adds phases of its own, so the deflection depends on where the core sits and its average falls to nearly zero. The displacement field, which moves the
carriers between the cones, decides whether they see the flux at all. In bands where symmetry forbids a Hall response of
the bulk, a single dislocation is thus the source of one: in a valley-polarized state a microscopic Hall element whose
current pattern can be imaged. A dislocation in the other layer acts on the other cone,
so the effect is layer resolved.

\begin{acknowledgments}
We thank Rafi Bistritzer and Haim Beidenkopf for discussions.
D.L.\ acknowledges support from the National Natural
Science Foundation of China (Grant No.~12504003)
and from the Guangdong Basic and Applied Basic
Research Foundation (Grant No.~2026A1515010641).
\end{acknowledgments}

\clearpage
\onecolumngrid
\setcounter{section}{0}
\setcounter{equation}{0}
\setcounter{figure}{0}
\setcounter{table}{0}
\renewcommand{\thesection}{S\arabic{section}}
\renewcommand{\thesubsection}{\thesection.\Alph{subsection}}
\renewcommand{\thesubsection}{\thesection.\Alph{subsection}}
\makeatletter
\renewcommand{\p@subsection}{}
\makeatother
\renewcommand{\theequation}{S\arabic{equation}}
\renewcommand{\thefigure}{S\arabic{figure}}
\renewcommand{\thetable}{S\arabic{table}}

\begin{center}
{\large\bfseries
Supplemental Material for\\
``Cone-Selective Aharonov--Bohm Flux from a Dislocation\\ in Twisted Bilayer Graphene''}
\end{center}

\setlength{\tabcolsep}{5pt}%

\emph{Overview.} The Supplemental Material follows the logic of the main text. Sections~S1 and~S2 fix conventions and
derive the Hamiltonian of each moir\'e cone, Eq.~\eqref{eq:main-H}. Sections~S3--S5 derive the geometry of a dislocation:
the smooth pseudomagnetic field and its vanishing flux, Eq.~\eqref{eq:main-B}, the quantized core flux,
Eq.~\eqref{eq:main-W}, the pseudo-electric potential and the texture. Section~S6 solves the scattering problem and derives
the symmetry statements of the main text; Sec.~S7 gives the physical picture with numbers. Section~S8 describes the core
by scattering phases and derives the Boltzmann equation and its consequences (Sec.~\ref{sec:S-kinetic}); Sec.~S9 models the core atomistically and computes its scattering matrix (Sec.~\ref{sec:S-lattice}).

\section{Single-Layer Graphene: Lattice and Dirac Conventions}
In this section we fix the conventions for a single graphene layer: the lattice, the valleys $\eta=\pm$ and the
Dirac Hamiltonian. They determine the sign of the core flux used throughout.

To keep the derivation self-contained and to establish our conventions, we
briefly summarize the corresponding results for a single graphene layer.
{As in the main text, $\eta=\pm1$ denotes the microscopic graphene
valley and $\xi=\pm1$ denotes the moir\'e corner associated with the mBZ
corners $K_M$ and $K'_M$.  An unqualified ``valley'' refers to the
graphene valley $\eta$; the two moir\'e corners of a valley are called its two cones.}

\begingroup

\subsection{Lattice geometry}
Here we fix the lattice vectors, the Burgers vector and the Dirac points.

We use $a$ for the carbon--carbon nearest-neighbor distance. {Thus
$a_{\mathrm G}=\sqrt{3}\,a$ is the graphene Bravais-lattice constant and
$L_M=a_{\mathrm G}/[2\sin(\theta/2)]$ is the moir\'e period.} Before any
layer rotation, the triangular Bravais lattice and its reciprocal lattice
are generated by
\begin{align}
\mathbf a_1&=a\left(\frac32,\frac{\sqrt3}{2}\right),
&
\mathbf a_2&=a\left(\frac32,-\frac{\sqrt3}{2}\right),
\\
\mathbf b_1&=\frac{2\pi}{3a}(1,\sqrt3),
&
\mathbf b_2&=\frac{2\pi}{3a}(1,-\sqrt3),
\end{align}
with $\mathbf a_i\cdot\mathbf b_j=2\pi\delta_{ij}$.

The two sublattice positions are
\begin{equation}
\boldsymbol\tau_A=\mathbf 0,
\qquad
\boldsymbol\tau_B=a(1,0),
\end{equation}
and the three nearest-neighbor vectors from an $A$ site to $B$ sites are
\begin{equation}
\boldsymbol\delta_1=a(1,0),
\qquad
\boldsymbol\delta_2=a\left(-\frac12,-\frac{\sqrt3}{2}\right),
\qquad
\boldsymbol\delta_3=a\left(-\frac12,\frac{\sqrt3}{2}\right).
\label{deltas}
\end{equation}

\subsection{Bloch Hamiltonian and Dirac points}
Here we derive the Dirac Hamiltonian of each valley and fix its sign conventions.

For nearest-neighbor hopping $t_{\rm gr}>0$, the Bloch Hamiltonian is
\begin{equation}
h(\mathbf k)=-t_{\rm gr}
\begin{pmatrix}
0&f(\mathbf k)\\
f^*(\mathbf k)&0
\end{pmatrix},
\end{equation}
with
\begin{equation}
f(\mathbf k)
=\sum_{j=1}^{3}e^{i\mathbf k\cdot\boldsymbol\delta_j}
=e^{iak_x}+2e^{-iak_x/2}
\cos\left(\frac{\sqrt3 ak_y}{2}\right).
\end{equation}

For the microscopic valley used below, we choose the three
reciprocal-lattice-equivalent representatives
\begin{align}
\mathbf K_A
&=\frac{2\mathbf b_1+\mathbf b_2}{3}
=\frac{2\pi}{3a}\left(1,\frac{1}{\sqrt3}\right),
\label{KA}\\
\mathbf K_B
&=\mathbf K_A-\mathbf b_1-\mathbf b_2
=\frac{2\pi}{3a}\left(-1,\frac{1}{\sqrt3}\right),
\\
\mathbf K_C
&=\mathbf K_A-\mathbf b_1
=\frac{4\pi}{3\sqrt3 a}(0,-1).
\end{align}
The time-reversed valley is represented by $-\mathbf K_A$ and its
reciprocal-lattice translates. The choice of the graphene \(K\) point among the equivalent corners \(K_A\), \(K_B\), and \(K_C\) is essentially a gauge choice: it affects the intermediate form of the derivation and the momentum-space labeling, but not the final physical results.

Expanding about $\mathbf K_A$,
$\mathbf k=\mathbf K_A+\delta\mathbf k$, with
$|\delta\mathbf k|a\ll1$, gives
\begin{equation}
f(\mathbf K_A+\delta\mathbf k)
=-\frac{3a}{2}e^{i\pi/6}
\left(\delta k_x-i\delta k_y\right)
+\mathcal O\!\left(a^2|\delta\mathbf k|^2\right).
\label{eq:structure-factor-linear}
\end{equation}
Hence
\begin{equation}
h_{\rm Dirac}(\delta\mathbf k)
=\hbar v_F
\begin{pmatrix}
0&e^{i\pi/6}(\delta k_x-i\delta k_y)\\
e^{-i\pi/6}(\delta k_x+i\delta k_y)&0
\end{pmatrix},
\qquad
v_F=\frac{3at_{\rm gr}}{2\hbar}.
\label{linear}
\end{equation}

We now perform a constant sublattice rephasing,
\begin{equation}
\Psi\rightarrow U\Psi,
\qquad
U=
\begin{pmatrix}
1&0\\
0&e^{i\pi/6}
\end{pmatrix},
\qquad
h\rightarrow U h U^\dagger .
\end{equation}
This removes the constant phase in the off-diagonal matrix element and gives
\begin{equation}
h_{\rm Dirac}^+(\delta \mathbf k)=
\hbar v_F
\begin{pmatrix}
0&\delta k_x-i \delta k_y\\
\delta k_x+i \delta k_y&0
\end{pmatrix}=
\hbar v_F(\delta k_x\sigma_x+\delta k_y\sigma_y).
\end{equation}
In the following, all spinors and Hamiltonians are written in this rephased sublattice basis.

\endgroup

\section{Continuum model and low-energy Hamiltonian of TBG}

In this section we summarize the continuum model used in the main text and
derive the renormalized Dirac velocity. We label the microscopic graphene
valleys by $\eta=\pm1$, corresponding to $K$ and $K'$, and the two moir\'e
Dirac points by $\xi=\pm1$, corresponding to $K_M$ and $K'_M$.

{The differences between corresponding reciprocal lattice vectors of the
two layers generate the moir\'e reciprocal lattice.
Figure~\ref{fig:si-corner-layers}(a) illustrates how the relative rotation
of the two graphene Brillouin zones gives rise to the three momentum
mismatches $\mathbf{q}_j$ and the moir\'e Brillouin zone.
Panels (b) and (c) identify the layer from which each moir\'e Dirac cone
originates in the decoupled limit.

\begin{figure}[htbp]
  \centering
  \includegraphics[width=\linewidth]{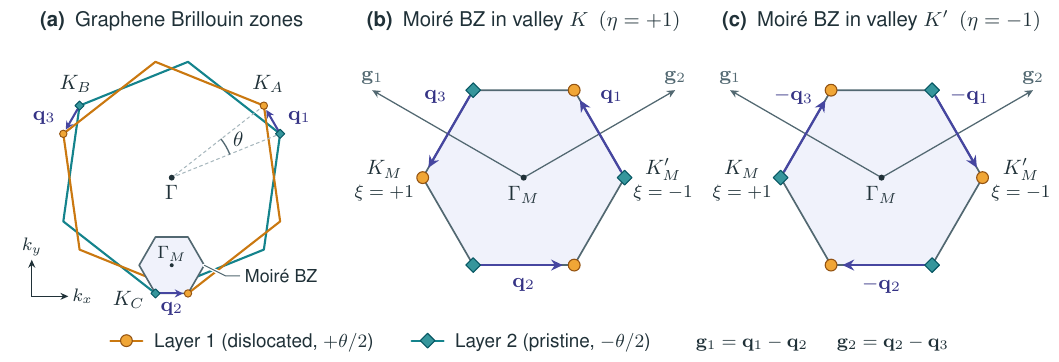}
  \caption{Moir\'e Brillouin zone and layer of origin of the moir\'e Dirac cones.
  (a) The graphene Brillouin zones of layers 1 and 2 are rotated by
  $+\theta/2$ and $-\theta/2$, respectively, about $\Gamma$.
  The twist angle is exaggerated for clarity.
  The arrows $\mathbf{q}_j$ connect corresponding Dirac points of the
  graphene $K$ valley from layer 2 to layer 1.
  The shaded hexagon shows a moir\'e Brillouin zone near $K_C$.
  (b) and (c) Enlarged moir\'e Brillouin zones for graphene valleys
  $K$ and $K'$, respectively. The momentum mismatches reverse sign
  between valleys, while the same moir\'e reciprocal lattice vectors
  $\mathbf{g}_1$ and $\mathbf{g}_2$ are used in both panels.
  Within each of these two panels, the three vertices with the same
  marker are equivalent modulo moir\'e reciprocal lattice vectors.
  At zero interlayer tunneling, gold circles denote cones originating
  from the dislocated layer 1 ($\eta\xi=+1$), and teal diamonds denote
  cones originating from layer 2 ($\eta\xi=-1$).
  Time reversal relates opposite corners in the two valleys and
  preserves the layer of origin.}
  \label{fig:si-corner-layers}
\end{figure}
}

\subsection{First-star continuum model}
In this subsection we set up the first-star continuum model from which the low-energy cones follow.

Before constructing the first-star continuum Hamiltonian, we briefly derive the
interlayer tunneling matrices from the microscopic graphene lattice.

Let $\mathbf R=m\mathbf a_1+n\mathbf a_2$ denote a Bravais-lattice vector and
let the positions of the two atoms in the unit cell be
\begin{equation}
\boldsymbol{\tau}_A=0,
\qquad
\boldsymbol{\tau}_B=a(1,0).
\end{equation}
The atomic positions in the two rotated layers are therefore
\begin{equation}
\mathbf r_{1s}(\mathbf R)=
R_{\theta/2}
\left(
\mathbf R+\boldsymbol{\tau}_s
\right),
\qquad
\mathbf r_{2s}(\mathbf R)=
R_{-\theta/2}
\left(
\mathbf R+\boldsymbol{\tau}_s
\right),
\qquad
s=A,B .
\end{equation}

The microscopic interlayer tunneling Hamiltonian can be written as
\begin{equation}
H_{\perp}=
\sum_{\mathbf R,\mathbf R'}
\sum_{s,s'=A,B}
t_{\perp}
\left[
\mathbf r_{1s}(\mathbf R)-
\mathbf r_{2s'}(\mathbf R')
\right]
c^{\dagger}_{1s}(\mathbf R)
c_{2s'}(\mathbf R')
+
{\rm h.c.},
\end{equation}
where $t_{\perp}(\mathbf r)$ is the hopping amplitude between two carbon
atoms separated by the in-plane vector $\mathbf r$.

Upon Fourier transforming the lattice operators, the lattice sums impose
momentum conservation modulo reciprocal-lattice vectors,
\begin{equation}
\mathbf k_1+\mathbf G_1=
\mathbf k_2+\mathbf G_2 ,
\end{equation}
where $\mathbf G_1$ and $\mathbf G_2$ are reciprocal-lattice vectors of
layers 1 and 2, respectively.  Close to a graphene Dirac point, the
dominant tunneling processes are those involving the three
reciprocal-lattice-equivalent valley momenta
\begin{equation}
\mathbf K_1=\mathbf K_A,\qquad
\mathbf K_2=\mathbf K_C=\mathbf K_A-\mathbf b_1,\qquad
\mathbf K_3=\mathbf K_B=\mathbf K_A-\mathbf b_1-\mathbf b_2 .
\end{equation}

In the coordinate convention used below, the corresponding momentum
mismatches are
\begin{equation}
\mathbf q_j=(R_\theta-I)\mathbf K_j,\qquad
|\mathbf q_j|=q=2|\mathbf K_A|\sin(\theta/2),\qquad j=1,2,3.
\label{eq:S2-first-star-q}
\end{equation}
This form is written in the frame of layer~2, with layer~1 rotated by
$\theta$.
Figure~\ref{fig:si-corner-layers} shows the momentum mismatches in the
symmetric laboratory frame, where they take the form
$R_{-\theta/2}\mathbf{q}_j=(R_{\theta/2}-R_{-\theta/2})\mathbf{K}_j$.
The Dirac blocks used below are written in the symmetric
laboratory frame (layers rotated by $\pm\theta/2$). A consistent finite-angle
treatment rotates all momenta and tunneling matrices together, or uses
layer-2 blocks with rotations $-\theta$ and $0$; the difference first appears
beyond the leading small-angle order. All numerical results use the
small-angle convention, in which the kinetic terms are not rotated.

The tunneling amplitudes also contain phase factors associated with the
positions of the $A$ and $B$ atoms inside the graphene unit cell.  After
the sublattice gauge choice used throughout this work, the three
first-star tunneling matrices in the graphene valley $\eta=+1$ can be
written as

\begin{equation}
T_j^+
=
\begin{pmatrix}
1 & e^{-i\varphi_j} \\
e^{i\varphi_j} & 1 
\end{pmatrix},
\end{equation}
with
\begin{equation}
\varphi_1=\frac{\pi}{6},
\qquad
\varphi_2=-\frac{\pi}{2},
\qquad
\varphi_3=\frac{5\pi}{6}.
\end{equation}
Explicitly,
\begin{equation}
T_1^+
=
\begin{pmatrix}
1 & e^{-i\pi/6}\\
e^{i\pi/6} & 1
\end{pmatrix},
\qquad
T_2^+
=
\begin{pmatrix}
1 & i\\
-i & 1
\end{pmatrix},
\qquad
T_3^+
=
\begin{pmatrix}
1 & e^{-5i\pi/6}\\
e^{5i\pi/6} & 1
\end{pmatrix}.
\end{equation}
The matrices in the time-reversed graphene valley are obtained by complex
conjugation,
\begin{equation}
T_j^-=(T_j^+)^* .
\end{equation}

Keeping only these three dominant momentum transfers, the interlayer
tunneling operator in graphene valley $\eta=\pm1$ is
\begin{equation}
\hat T^\eta(\mathbf r)=
t\sum_{j=1}^{3}
T_j^\eta
e^{-i\eta\mathbf q_j\cdot\mathbf r},
\end{equation}
where {$t$ is the effective first-star interlayer tunneling amplitude}.

Thus the same graphene momenta $\mathbf K_j$ that determine the
first-star tunneling matrices also determine how a smooth lattice
displacement enters the tunneling phases.

Let us start with the graphene \(K\) valley (\(\eta=+1\)) and select the
\(\mathbf K_A\) point.  Assuming \(\theta\ll1\), we neglect the rotation of
the small momentum deviation,

\begin{equation}
{R_\theta\delta\mathbf k\simeq\delta\mathbf k,}
\label{eq:S2-small-angle-momentum}
\end{equation}

The minimal first-star basis can be constructed with either layer as the
central state.  For the moiré corner \(\xi=+1\), the star is centered on
layer 1:
\begin{equation}
\Psi_{\eta=+1,\xi=+1}(\delta\mathbf{k})
=
\begin{pmatrix}
\psi_1(\mathbf{K}_A+\delta\mathbf{k})\, ,
\psi_2(\mathbf{K}_A+\mathbf{q}_1+\delta\mathbf{k})\, , 
\psi_2(\mathbf{K}_A+\mathbf{q}_2+\delta\mathbf{k})\, , 
\psi_2(\mathbf{K}_A+\mathbf{q}_3+\delta\mathbf{k})
\end{pmatrix}.
\end{equation}
For the opposite moiré corner, \(\xi=-1\), the star is centered on
layer 2:
\begin{equation}
\Psi_{\eta=+1,\xi=-1}(\delta\mathbf{k})=
\begin{pmatrix}
\psi_2(\mathbf{K}_A+\delta\mathbf{k})\, ,
\psi_1(\mathbf{K}_A-\mathbf{q}_1+\delta\mathbf{k})\, , 
\psi_1(\mathbf{K}_A-\mathbf{q}_2+\delta\mathbf{k})\, , 
\psi_1(\mathbf{K}_A-\mathbf{q}_3+\delta\mathbf{k})
\end{pmatrix}.
\end{equation}

We now repeat the construction for the time-reversed graphene valley
\(K'\), corresponding to \(\eta=-1\).  Choosing the time-reversed set of
equivalent Dirac points gives

\begin{equation}
{\mathbf q'_j=-\mathbf q_j .}
\label{eq:S2-q-time-reversal}
\end{equation}

For the global moir\'e corner $\xi=+1$ in the $K'$ valley, the star
is centered on layer~2. The layer-1 satellites have momentum offsets
$-\mathbf q'_j=+\mathbf q_j$ relative to the central state.
\begin{equation}
\Psi_{\eta=-1,\xi=+1}(\delta\mathbf{k})
=
\begin{pmatrix}
\psi_2(\mathbf{K}'_A+\delta\mathbf{k})\, , 
\psi_1(\mathbf{K}'_A+\mathbf{q}_1+\delta\mathbf{k})\, , 
\psi_1(\mathbf{K}'_A+\mathbf{q}_2+\delta\mathbf{k})\, , 
\psi_1(\mathbf{K}'_A+\mathbf{q}_3+\delta\mathbf{k})
\end{pmatrix}.
\end{equation}
Finally, for \(\xi=-1\), the star is centered on layer 1:
\begin{equation}
\Psi_{\eta=-1,\xi=-1}(\delta\mathbf{k})=
\begin{pmatrix}
\psi_1(\mathbf{K}'_A+\delta\mathbf{k}) , 
\psi_2(\mathbf{K}'_A-\mathbf{q}_1+\delta\mathbf{k})\ , 
\psi_2(\mathbf{K}'_A-\mathbf{q}_2+\delta\mathbf{k})\ , 
\psi_2(\mathbf{K}'_A-\mathbf{q}_3+\delta\mathbf{k})
\end{pmatrix}.
\end{equation}

For later use we define the Dirac Hamiltonian in graphene valley $\eta=\pm1$,
\begin{equation}
h_D^\eta(\mathbf k)
=
\hbar v_F
\left(
\eta k_x\sigma_x+k_y\sigma_y
\right),
\end{equation}
and its rotated versions
\begin{equation}
h_1^\eta(\mathbf k)
=
h_D^\eta\!\left(R_{-\theta/2}\mathbf k\right),
\qquad
h_2^\eta(\mathbf k)
=
h_D^\eta\!\left(R_{+\theta/2}\mathbf k\right).
\end{equation}

\subsection{Low-energy momentum shells}
In this subsection we group the plane waves into four low-energy shells, one per valley $\eta$ and moir\'e corner $\xi$.

We now construct the first-star Hamiltonians acting on the four
spinors $\Psi_{\eta,\xi}(\delta\mathbf{k})$ defined above.
Each entry of $\Psi_{\eta,\xi}$ is a two-component spinor in
sublattice space, so that the Hamiltonians below are $4\times4$
matrices of $2\times2$ blocks.
For $(\eta,\xi)=(+,+)$ the first-star Hamiltonian is
\begin{equation}
\mathcal H_{+,+}(\delta\mathbf{k})=
\begin{pmatrix}
h_1^+(\delta\mathbf{k})
    & tT_1^+ & tT_2^+ & tT_3^+\\
tT_1^{+\dagger}
    & h_2^+(\delta\mathbf{k}+\mathbf q_1) & 0 & 0\\
tT_2^{+\dagger}
    & 0 & h_2^+(\delta\mathbf{k}+\mathbf q_2) & 0\\
tT_3^{+\dagger}
    & 0 & 0 & h_2^+(\delta\mathbf{k}+\mathbf q_3)
\end{pmatrix}.
\end{equation}

For $(\eta,\xi)=(+,-)$,
\begin{equation}
\mathcal H_{+,-}(\delta\mathbf{k})=
\begin{pmatrix}
h_2^+(\delta\mathbf{k})
    & tT_1^{+\dagger} & tT_2^{+\dagger} & tT_3^{+\dagger}\\
tT_1^+
    & h_1^+(\delta\mathbf{k}-\mathbf q_1) & 0 & 0\\
tT_2^+
    & 0 & h_1^+(\delta\mathbf{k}-\mathbf q_2) & 0\\
tT_3^+
    & 0 & 0 & h_1^+(\delta\mathbf{k}-\mathbf q_3)
\end{pmatrix}.
\end{equation}

For $(\eta,\xi)=(-,+)$,
\begin{equation}
\mathcal H_{-,+}(\delta\mathbf{k})=
\begin{pmatrix}
h_2^-(\delta\mathbf{k})
    & tT_1^{-\dagger} & tT_2^{-\dagger} & tT_3^{-\dagger}\\
tT_1^-
    & h_1^-(\delta\mathbf{k}+\mathbf q_1) & 0 & 0\\
tT_2^-
    & 0 & h_1^-(\delta\mathbf{k}+\mathbf q_2) & 0\\
tT_3^-
    & 0 & 0 & h_1^-(\delta\mathbf{k}+\mathbf q_3)
\end{pmatrix}.
\end{equation}

Finally, for $(\eta,\xi)=(-,-)$,
\begin{equation}
\mathcal H_{-,-}(\delta\mathbf{k})=
\begin{pmatrix}
h_1^-(\delta\mathbf{k})
    & tT_1^- & tT_2^- & tT_3^-\\
tT_1^{-\dagger}
    & h_2^-(\delta\mathbf{k}-\mathbf q_1) & 0 & 0\\
tT_2^{-\dagger}
    & 0 & h_2^-(\delta\mathbf{k}-\mathbf q_2) & 0\\
tT_3^{-\dagger}
    & 0 & 0 & h_2^-(\delta\mathbf{k}-\mathbf q_3)
\end{pmatrix}.
\end{equation}

\subsection{Projection onto the central Dirac cone}
In this subsection we project each shell onto its central Dirac cone, which gives the renormalized velocity $v_*$.

We now eliminate the three satellite spinors.  It is sufficient to
show the projection explicitly for the $(\eta,\xi)=(+,+)$ sector.
The eigenvalue equation
\begin{equation}
\mathcal H_{+,+}(\delta\mathbf{k})
\Psi_{+,+}(\delta\mathbf{k})
=
E\Psi_{+,+}(\delta\mathbf{k})
\end{equation}
gives, for each of the three satellite spinors,
\begin{equation}
\psi_2(\mathbf K_A+\mathbf q_j+\delta\mathbf{k})
=
-t
\left[
h_2^+(\delta\mathbf{k}+\mathbf q_j)-E
\right]^{-1}
T_j^{+\dagger}
\psi_1(\mathbf K_A+\delta\mathbf{k}).
\end{equation}
Substitution into the equation for the central spinor gives
\begin{equation}
H_{+,+}(E,\delta\mathbf{k})
=
h_1^+(\delta\mathbf{k})
-
t^2\sum_{j=1}^{3}
T_j^+
\left[
h_2^+(\delta\mathbf{k}+\mathbf q_j)-E
\right]^{-1}
T_j^{+\dagger}.
\end{equation}

The remaining three sectors are obtained in exactly the same way:
\begin{equation}
H_{+,-}(E,\delta\mathbf{k})
=
h_2^+(\delta\mathbf{k})
-
t^2\sum_{j=1}^{3}
T_j^{+\dagger}
\left[
h_1^+(\delta\mathbf{k}-\mathbf q_j)-E
\right]^{-1}
T_j^+,
\end{equation}
\begin{equation}
H_{-,+}(E,\delta\mathbf{k})
=
h_2^-(\delta\mathbf{k})
-
t^2\sum_{j=1}^{3}
T_j^{-\dagger}
\left[
h_1^-(\delta\mathbf{k}+\mathbf q_j)-E
\right]^{-1}
T_j^-,
\end{equation}
and
\begin{equation}
H_{-,-}(E,\delta\mathbf{k})
=
h_1^-(\delta\mathbf{k})
-
t^2\sum_{j=1}^{3}
T_j^-
\left[
h_2^-(\delta\mathbf{k}-\mathbf q_j)-E
\right]^{-1}
T_j^{-\dagger}.
\end{equation}

\subsection{Expansion around the moir\'e Dirac points}
In this subsection we expand around the moir\'e Dirac points; the result is the pristine part of Eq.~\eqref{eq:main-H} of the main text.

The projected Hamiltonians obtained above are still energy dependent.
{We write $\sigma_0$ for the $2\times2$ identity matrix in
sublattice space.}
To obtain the low-energy moir\'e Hamiltonian, we expand them for
\begin{equation}
|\delta\mathbf{k}|\ll q,
\qquad
|E|\ll \hbar v_F q .
\end{equation}
We first consider the $(\eta,\xi)=(+,+)$ sector,
\begin{equation}
H_{+,+}(E,\delta\mathbf{k})
=
h_1^+(\delta\mathbf{k})
-
t^2\sum_{j=1}^{3}
T_j^+
\left[
h_2^+(\mathbf q_j+\delta\mathbf{k})-E
\right]^{-1}
T_j^{+\dagger}.
\end{equation}

Since the Dirac Hamiltonian is linear in momentum,
\begin{equation}
h_2^+(\mathbf q_j+\delta\mathbf{k})
=
h_2^+(\mathbf q_j)+h_2^+(\delta\mathbf{k}),
\end{equation}
and, to first order in $\delta\mathbf{k}$ and $E$,
\begin{align}
&
\left[
h_2^+(\mathbf q_j+\delta\mathbf{k})-E
\right]^{-1}
\nonumber\\
&\qquad =
\left[h_2^+(\mathbf q_j)\right]^{-1}
-
\left[h_2^+(\mathbf q_j)\right]^{-1}
\left[
h_2^+(\delta\mathbf{k})-E
\right]
\left[h_2^+(\mathbf q_j)\right]^{-1}
+
O(\delta k^2,E\delta k,E^2).
\end{align}

Substituting this expansion into $H_{+,+}$ gives
\begin{align}
H_{+,+}(E,\delta\mathbf{k})
={}&
h_1^+(\delta\mathbf{k})
-
t^2\sum_{j=1}^{3}
T_j^+
\left[h_2^+(\mathbf q_j)\right]^{-1}
T_j^{+\dagger}
\nonumber\\
&+
t^2\sum_{j=1}^{3}
T_j^+
\left[h_2^+(\mathbf q_j)\right]^{-1}
h_2^+(\delta\mathbf{k})
\left[h_2^+(\mathbf q_j)\right]^{-1}
T_j^{+\dagger}
\nonumber\\
&-
E t^2\sum_{j=1}^{3}
T_j^+
\left[h_2^+(\mathbf q_j)\right]^{-2}
T_j^{+\dagger}
+
O(\delta k^2,E\delta k,E^2).
\end{align}

The first sum is independent of $\delta\mathbf{k}$ and vanishes after
summing over the three first-star momenta.  The second sum gives the
renormalization of the Dirac Hamiltonian, while the last term gives
the energy-dependent normalization.

The eigenvalue equation
\begin{equation}
H_{+,+}(E,\delta\mathbf{k})\,
\psi_1(\mathbf K_A+\delta\mathbf{k})
=
E\,
\psi_1(\mathbf K_A+\delta\mathbf{k})
\end{equation}
can therefore be written, to linear order, as
\begin{align}
\Bigg[
h_1^+(\delta\mathbf{k})
+
t^2\sum_{j=1}^{3}
T_j^+
\left[h_2^+(\mathbf q_j)\right]^{-1}
h_2^+(\delta\mathbf{k})
\left[h_2^+(\mathbf q_j)\right]^{-1}
T_j^{+\dagger}
\Bigg]
\psi_1
\nonumber\\
=
E
\Bigg[
{\sigma_0}+
t^2\sum_{j=1}^{3}
T_j^+
\left[h_2^+(\mathbf q_j)\right]^{-2}
T_j^{+\dagger}
\Bigg]
\psi_1 .
\end{align}

For the choice of $\mathbf K_j$ made above, the small-angle limit of
$\mathbf q_j=(R_\theta-I)\mathbf K_j$ gives
\begin{equation}
\frac{\mathbf q_1}{q}
=
\left(-\frac12,\frac{\sqrt3}{2}\right),
\qquad
\frac{\mathbf q_2}{q}
=
(1,0),
\qquad
\frac{\mathbf q_3}{q}
=
\left(-\frac12,-\frac{\sqrt3}{2}\right).
\end{equation}
Since
\begin{equation}
h_2^+(\mathbf q_j)
=
\hbar v_F
\left(q_{jx}\sigma_x+q_{jy}\sigma_y\right),
\end{equation}
we have
\begin{equation}
\left[h_2^+(\mathbf q_j)\right]^{-1}
=
\frac{
q_{jx}\sigma_x+q_{jy}\sigma_y
}{
\hbar v_F q^2
},
\qquad
\left[h_2^+(\mathbf q_j)\right]^{-2}
=
{\frac{\sigma_0}{(\hbar v_Fq)^2}}.
\end{equation}

Direct multiplication using the three matrices $T_j^+$ gives
\begin{equation}
\sum_{j=1}^{3}
T_j^+
\left[h_2^+(\mathbf q_j)\right]^{-1}
T_j^{+\dagger}
=
0,
\end{equation}
and
\begin{equation}
\sum_{j=1}^{3}
T_j^+T_j^{+\dagger}
=
{6\sigma_0}.
\end{equation}
Therefore, with
\begin{equation}
\alpha=\frac{t}{\hbar v_Fq},
\end{equation}
the term proportional to $E$ gives
\begin{equation}
t^2\sum_{j=1}^{3}
T_j^+
\left[h_2^+(\mathbf q_j)\right]^{-2}
T_j^{+\dagger}
=
{6\alpha^2\sigma_0}.
\end{equation}

The term linear in $\delta\mathbf k$ is obtained from
\begin{align}
&t^2\sum_{j=1}^{3}
T_j^+
\left[h_2^+(\mathbf q_j)\right]^{-1}
h_2^+(\delta\mathbf k)
\left[h_2^+(\mathbf q_j)\right]^{-1}
T_j^{+\dagger}
\nonumber\\
&\qquad =
-3\alpha^2
h_1^+(\delta\mathbf k).
\end{align}
Thus the projected eigenvalue equation becomes
\begin{equation}
(1-3\alpha^2)
h_1^+(\delta\mathbf k)\,
\psi_1(\mathbf K_A+\delta\mathbf k)
=
(1+6\alpha^2)E\,
\psi_1(\mathbf K_A+\delta\mathbf k).
\end{equation}

The effective Hamiltonian in the $(\eta,\xi)=(+,+)$ sector is
therefore
\begin{equation}
H_{+,+}(\delta\mathbf k)
=
\hbar v_*
\left(
\delta k_x\sigma_x+\delta k_y\sigma_y
\right),
\end{equation}
where
\begin{equation}
\frac{v_*}{v_F}
=
\frac{1-3\alpha^2}{1+6\alpha^2}
.
\end{equation}

{
Repeating the projection in the displayed first-star bases gives the
unnormalized, momentum-linear Hamiltonian
\begin{equation}
\bar H_{\eta,\xi}^{(0)}(\delta\mathbf k)
=\hbar v_F d\left(\eta\,\delta k_x\sigma_x+\delta k_y\sigma_y\right),
\qquad d=1-3\alpha^2.
\label{eq:raw-sector-velocity}
\end{equation}
Dividing by $Z=1+6\alpha^2$ gives the effective Hamiltonian.
To express it in the sublattice basis used in Sec.~\ref{sec:S-fields},
we apply the transformation
\begin{equation}
\mathcal U_\xi=
\begin{cases}\sigma_0,&\xi=+1,\\ \sigma_z,&\xi=-1,\end{cases}
\qquad
\mathcal U_\xi\sigma_{x,y}\mathcal U_\xi^\dagger=\xi\sigma_{x,y}.
\label{eq:sector-basis}
\end{equation}
Consequently,
\begin{equation}
H_{\eta,\xi}(\delta\mathbf k)
=Z^{-1}\mathcal U_\xi\bar H_{\eta,\xi}^{(0)}
\mathcal U_\xi^\dagger
=
\xi\hbar v_*
\left(
\eta\,\delta k_x\sigma_x
+
\delta k_y\sigma_y
\right)
.
\end{equation}
The index $\xi$ labels the two distinct moir\'e corners.
Its appearance as an overall prefactor of the kinetic term
reflects our choice of sublattice basis in each valley. 
Here $\delta\mathbf k$ is measured from the corresponding
undeformed moir\'e Dirac point and is denoted by
$\mathbf k$ in Sec.~\ref{sec:S-fields}.
Time reversal maps
$(\eta,\xi,\delta\mathbf k)$ to
$(-\eta,-\xi,-\delta\mathbf k)$.
}

\section{Dislocation-induced pseudomagnetic field}
In this section we derive the pseudomagnetic field of a dislocation, Eq.~\eqref{eq:main-B} of the main text, show that
its smooth part encloses no flux, and show that the core nevertheless carries a quantized flux on one cone,
Eq.~\eqref{eq:main-W}. These are the two parts of the geometry of the main text.

An elastic displacement field in layer 1 affects the low-energy moir\'e Hamiltonian
through two distinct mechanisms. First, it changes the relative stacking and
therefore the interlayer tunneling. Second, it changes the nearest-neighbor
hoppings within layer 1. We denote the corresponding pseudomagnetic fields by
$B_{\rm inter}$ and $B_{\rm intra}$, respectively, exactly as in Sec.~\ref{sec:S-fields}.

\subsection{{Dislocation displacement and branch convention}}
Here we fix the elastic displacement field of an edge dislocation and the branch cut used in both mechanisms below.

{
We use one and the same elastic displacement field in both mechanisms.  For an edge
dislocation in layer~1 with Burgers vector
$\mathbf b=(b_x,b_y)$, the isotropic two-dimensional elastic solution outside
the core takes the form~\cite{Bonilla2015}
\begin{equation}
\mathbf u(\mathbf r)=\mathbf u_{\rm top}(\mathbf r)
+\mathbf u_{\rm el}(\mathbf r),
\qquad
\mathbf u_{\rm top}=\frac{\varphi}{2\pi}\mathbf b,
\label{eq:displacement-split}
\end{equation}
where $r=(x^2+y^2)^{1/2}$ and
$\varphi=\operatorname{Arg}(x+iy)\in(-\pi,\pi]$.  This choice places the
branch cut on the negative $x$ axis.  The complete components are
\begin{align}
u_x
&=\frac{1}{2\pi}\Bigg\{
b_x\left(\varphi+B_{\rm el}\sin2\varphi\right)
{{}+b_y A_{\rm el}\ln\frac{r}{a}}
-b_y B_{\rm el}(\cos2\varphi+1)
\Bigg\},
\label{eq:displacement-ux}
\\
u_y
&=\frac{1}{2\pi}\Bigg\{
-b_x\left[
A_{\rm el}\ln\frac{r}{a}
+B_{\rm el}(\cos2\varphi+1)
\right]
+b_y\left(\varphi-B_{\rm el}\sin2\varphi\right)
\Bigg\},
\label{eq:displacement-uy}
\end{align}
with
\begin{equation}
A_{\rm el}=\frac{\mu_{\rm el}}
{\lambda_{\rm el}+2\mu_{\rm el}},
\qquad
B_{\rm el}=\frac{\lambda_{\rm el}+\mu_{\rm el}}
{2(\lambda_{\rm el}+2\mu_{\rm el})}.
\label{eq:displacement-elastic-coefficients}
\end{equation}
The sign of the $b_yA_{\rm el}\ln(r/a)$ term in $u_x$ follows by rotating the $b_x$ edge-dislocation solution and can
also be checked directly from elastic equilibrium.  Away from the core
and the branch cut, Eqs.~\eqref{eq:displacement-ux}--\eqref{eq:displacement-uy}
satisfy
\begin{equation}
\mu_{\rm el}\nabla^2\mathbf u+
(\lambda_{\rm el}+\mu_{\rm el})
\boldsymbol\nabla(\boldsymbol\nabla\cdot\mathbf u)=0,
\label{eq:displacement-equilibrium}
\end{equation}
using $A_{\rm el}+2B_{\rm el}=1$ and
$2\mu_{\rm el}B_{\rm el}=(\lambda_{\rm el}+\mu_{\rm el})A_{\rm el}$.
Here $\lambda_{\rm el}$ and $\mu_{\rm el}$ are the two-dimensional Lam\'e
coefficients, with $\mu_{\rm el}$ the shear modulus.  The multivalued term
carries the Burgers vector,
\begin{equation}
\oint_C du_i=b_i,
\label{eq:Burgers-circulation}
\end{equation}
for a positively oriented contour $C$ encircling the core once, with
$\varphi$ continued continuously along the contour.  Additive constants in
$\mathbf u$ do not affect the strain or the tunneling momentum shifts.
Equations~\eqref{eq:displacement-ux}--\eqref{eq:displacement-uy} are the
continuum far-field solution; the phenomenological smooth continuation
of the resulting magnetic field used in transport is specified below.
In particular, the tunneling
phase uses $\mathbf K_j\!\cdot\!\mathbf u$, while the intralayer hopping uses
$u_{ij}=(\partial_i u_j+\partial_j u_i)/2$ derived from this same
$\mathbf u$.
}

\subsection{Interlayer contribution}\label{sec:S-inter}

We derive the pseudomagnetic field arising from the displacement-induced change in interlayer tunneling.
We take the elastic displacement field $\mathbf u(\mathbf R)$ to be defined in the
coordinate frame of the unrotated graphene layer.  If the displacement is
present in layer 1, the atomic positions are therefore
\begin{equation}
\mathbf r_{1s}(\mathbf R)=
R_{\theta/2}
\left[
\mathbf R+\boldsymbol{\tau}_s+\mathbf u(\mathbf R)
\right],
\qquad
\mathbf r_{2s'}(\mathbf R')=
R_{-\theta/2}
\left[
\mathbf R'+\boldsymbol{\tau}_{s'}
\right].
\label{eq:deformed-atomic-positions}
\end{equation}
Thus the displacement is applied in the graphene reference frame before
the layer rotation.  The corresponding physical displacement in the
laboratory frame is $R_{\theta/2}\mathbf u(\mathbf R)$.

The three local momentum-mismatch vectors are therefore
\begin{equation}
\mathbf q_j(\mathbf r)=
\left[
R_\theta B(\mathbf r)-I
\right]\mathbf K_j,
\qquad j=1,2,3,
\label{eq:local-qj}
\end{equation}
where we defined the deformation matrix 
\begin{equation}
B_{\alpha\beta}(\mathbf r)
=
\delta_{\alpha\beta}
-
\partial_\alpha u_\beta(\mathbf r).
\label{eq:deformation-matrix}
\end{equation}

Equivalently, one can write
\begin{equation}
\mathbf q_j(\mathbf r)
=
\mathbf q_j+\delta\mathbf q_j(\mathbf r).
\end{equation}
To first order in the displacement gradient, retaining $R_\theta$ gives
\begin{equation}
\delta\mathbf q_j(\mathbf r)
=-R_\theta\boldsymbol\nabla
\left[\mathbf K_j\cdot\mathbf u(\mathbf r)\right].
\label{eq:deltaq-exact-linear}
\end{equation}
Here the gradient acts in the reference frame of layer~1. In the frame of layer~2, with position $\mathbf r_2$, let
$\mathbf X=R_{-\theta}\mathbf r_2$ and $f_j(\mathbf X)=\mathbf K_j\cdot\mathbf u(\mathbf X)$. The chain rule gives
$\delta\mathbf q_j=-\boldsymbol\nabla_{\mathbf r_2}f_j(R_{-\theta}\mathbf r_2)=-R_\theta(\boldsymbol\nabla_{\mathbf X}f_j)(\mathbf X)$,
so $\delta\mathbf q_j$ is a gradient in $\mathbf r_2$ and the rotation appears once.
In the small-angle approximation used in the first-star continuum
theory, we neglect terms of order $\theta\boldsymbol\nabla\mathbf u$.
This gives
\begin{equation}
\delta\mathbf q_j(\mathbf r)
\simeq-\boldsymbol\nabla
\left[\mathbf K_j\cdot\mathbf u(\mathbf r)\right].
\label{eq:deltaq-small-angle}
\end{equation}
At this order, the position-dependent tunneling phase is defined by
\begin{equation}
\boldsymbol\nabla\phi_j(\mathbf r)=
\mathbf q_j+\delta\mathbf q_j(\mathbf r).
\end{equation}
Using Eq.~\eqref{eq:deltaq-small-angle}, one obtains
\begin{equation}
\phi_j(\mathbf r)
=
\mathbf q_j\cdot\mathbf r
-
\mathbf K_j\cdot\mathbf u(\mathbf r)
=
(R_\theta\mathbf K_j-\mathbf K_j)\cdot\mathbf r
-
\mathbf K_j\cdot\mathbf u(\mathbf r),
\label{eq:deformed-tunneling-phase}
\end{equation}
up to an irrelevant position-independent constant.

For the $(\eta,\xi)=(+,+)$ sector, the first-star tunneling operator in the presence of a slowly varying elastic displacement field $\mathbf u(\mathbf r)$ is
\begin{equation}
\hat T^{(+)}(\mathbf r)
=
t\sum_{j=1}^{3}
T_j^{(+)}
\exp\!\left[
-i\,\mathbf q_j\cdot\mathbf r
+i\,\mathbf K_j\cdot\mathbf u(\mathbf r)
\right],
\label{eq:S3-T-deformed}
\end{equation}
where $\mathbf q_j$ and $\mathbf K_j$ are the same first-star vectors used in
Sec.~\ref{sec:S-fields}. The dependence on the relative layer displacement also
appears in the continuum formulation of Ref.~\cite{Balents2019}.

{
We first evaluate the Schur-complement correction in the
first-star basis used in Sec.~S2. A bar denotes quantities
before division by $Z$.
Expanding to first order in $\delta\mathbf q_j$ gives
\begin{equation}
\delta\bar H_{\rm inter}^{+,+}=
-\frac{t^2}{\hbar^2v_F^2}
\sum_{j=1}^{3}
T_j^{(+)}
\left[
\frac{h^+_2(\delta\mathbf q_j)}{q^2}-
\frac{
2\mathbf q_j\cdot\delta\mathbf q_j
}{
q^4
}
h^+_2(\mathbf q_j)
\right]
(T_j^{(+)})^\dagger .
\label{eq:delta-Heff-interlayer}
\end{equation}
The first term originates from the change of the Dirac Hamiltonian
under
$\mathbf q_j\rightarrow\mathbf q_j+\delta\mathbf q_j$.
The second term originates from the deformation dependence of the
satellite-state energy denominator in the Schur complement.

The result extends to an arbitrary sector $(\eta,\xi)$ in the corresponding first-star bases.  The satellite momentum changes as
$\xi\mathbf q_j\to\xi(\mathbf q_j+\delta\mathbf q_j)$, with the
tunneling order fixed by the central layer.  The resulting correction is
\begin{equation}
\delta\bar H_{\rm inter}^{\eta,\xi}
=
\begin{cases}
\displaystyle
-\xi\frac{t^2}{\hbar^2v_F^2}
\sum_{j=1}^{3}
T_j^{(\eta)}
\left[
\frac{h_2^\eta(\delta\mathbf q_j)}{q^2}
-
\frac{2\,\mathbf q_j\cdot\delta\mathbf q_j}{q^4}
h_2^\eta(\mathbf q_j)
\right]
\bigl(T_j^{(\eta)}\bigr)^\dagger,
& \eta\xi=+1,
\\[4mm]
\displaystyle
-\xi\frac{t^2}{\hbar^2v_F^2}
\sum_{j=1}^{3}
\bigl(T_j^{(\eta)}\bigr)^\dagger
\left[
\frac{h_1^\eta(\delta\mathbf q_j)}{q^2}
-
\frac{2\,\mathbf q_j\cdot\delta\mathbf q_j}{q^4}
h_1^\eta(\mathbf q_j)
\right]
T_j^{(\eta)},
& \eta\xi=-1.
\end{cases}
\label{eq:delta-Heff-general}
\end{equation}
Applying the same normalization and basis transformation
as in Sec.~S2 to the deformation correction gives
\begin{equation}
\delta H_{\rm eff}^{\eta,\xi}
=\frac{1}{Z}\mathcal U_\xi\,
\delta\bar H_{\rm inter}^{\eta,\xi}\,\mathcal U_\xi^\dagger.
\label{eq:deformation-canonical-normalization}
\end{equation}
If $\delta\bar h_i^{\eta,\xi}$ are the Pauli coefficients of the raw
matrix, this means
\begin{equation}
\delta h_0^{\eta,\xi}=\frac{\delta\bar h_0^{\eta,\xi}}{Z},
\qquad
\delta h_{x,y}^{\eta,\xi}=\frac{\xi}{Z}
\delta\bar h_{x,y}^{\eta,\xi}.
\label{eq:canonical-Pauli-coefficients}
\end{equation}
Writing the resulting correction in terms of Pauli matrices,
}
\begin{equation}
\delta H_{\rm eff}^{\eta,\xi}
=
\delta h_0^{\eta,\xi}\sigma_0
+
\delta h_x^{\eta,\xi}\sigma_x
+
\delta h_y^{\eta,\xi}\sigma_y .
\label{eq:delta-Heff-decomposition}
\end{equation}
Comparing with the low-energy moir\'e Dirac Hamiltonian,
\begin{equation}
H_{\eta,\xi}
=
\xi\hbar v_*
\left[
\eta
\left(
k_x-A_{x,\rm inter}^{\eta,\xi}
\right)\sigma_x
+
\left(
k_y-A_{y,\rm inter}^{\eta,\xi}
\right)\sigma_y
\right]
+
{U_{\eta,\xi}}\sigma_0 ,
\label{eq:Heff-interlayer-gauge}
\end{equation}
gives
\begin{equation}
A_{x,\rm inter}^{\eta,\xi}
=
-\frac{\eta\xi}{\hbar v_*}
\delta h_x^{\eta,\xi},
\qquad
A_{y,\rm inter}^{\eta,\xi}
=
-\frac{\xi}{\hbar v_*}
\delta h_y^{\eta,\xi}.
\label{eq:Ainter-from-deltaH}
\end{equation}
{
The scalar deformation potential is
$U_{\eta,\xi}=\delta h_0^{\eta,\xi}$.
It shifts the local Dirac-point energy, whereas
$\mathbf A_{\rm inter}^{\eta,\xi}$ describes the
displacement of the Dirac point in momentum space.
}
{
The corresponding interlayer pseudomagnetic field in tesla is
\begin{equation}
{B_{\rm inter}^{\eta,\xi}
=\frac{\hbar}{e}\left(
\partial_x A_{y,\rm inter}^{\eta,\xi}
-
\partial_y A_{x,\rm inter}^{\eta,\xi}\right).}
\label{eq:Binter-definition}
\end{equation}

Evaluating Eq.~\eqref{eq:Binter-definition} for the isolated
dislocation considered in Sec.~\ref{sec:S-fields} gives
\begin{equation}
B_{\rm inter}^{\eta,\xi}(r,\varphi)
=
\xi\,B_{\rm inter}(r,\varphi).
\label{eq:S3-Binter-sector}
\end{equation}
Here
\begin{equation}
B_{\rm inter}(r,\varphi)
=
-\frac{3\alpha^2}{1-3\alpha^2}\,
B_0(r,\varphi),
\label{eq:S3-Binter}
\end{equation}
and
\begin{equation}
B_0(r,\varphi)
=
\frac{\hbar}{e r^2}
\left(
c_2\cos2\varphi+s_2\sin2\varphi
+c_4\cos4\varphi+s_4\sin4\varphi
\right).
\label{eq:S3-B0}
\end{equation}
}
{
with
\begin{align}
{c_2}&{=
\frac{2b_y(\lambda_{\rm el}+\mu_{\rm el})}
{3\sqrt3\,a(\lambda_{\rm el}+2\mu_{\rm el})}},
&
s_2&=
\frac{2b_x(\lambda_{\rm el}+\mu_{\rm el})}
{3\sqrt3\,a(\lambda_{\rm el}+2\mu_{\rm el})},
\label{eq:c2-corrected}
\\
c_4&=
-\frac{4b_y(\lambda_{\rm el}+\mu_{\rm el})}
{3\sqrt3\,a(\lambda_{\rm el}+2\mu_{\rm el})},
&
s_4&=
\frac{4b_x(\lambda_{\rm el}+\mu_{\rm el})}
{3\sqrt3\,a(\lambda_{\rm el}+2\mu_{\rm el})}.
\label{c_and_s}
\end{align}
The coefficients above satisfy
\begin{equation}
c_4=-2c_2,\qquad s_4=2s_2.
\label{eq:s2-s4-identity}
\end{equation}
}

Thus the interlayer contribution changes sign between the two
moir\'e corners $\xi=\pm1$ and is independent of the microscopic
graphene valley index $\eta$.
This contribution originates from the displacement dependence of the
interlayer tunneling and contains no graphene hopping Gr\"uneisen parameter.

\subsection{Intralayer contribution}
In this subsection we derive the pseudomagnetic field from the change of the hoppings within layer~1.

The same displacement changes the three nearest-neighbor hoppings in layer 1.
{Here we briefly outline the standard procedure
\cite{Katsnelson2010}, adapted to our notation.}
For a smooth deformation, the nearest-neighbor bond vector transforms as

\begin{equation}
{\boldsymbol{\delta}_j
\rightarrow
\boldsymbol{\delta}'_j
=
\boldsymbol{\delta}_j
+
(\boldsymbol{\delta}_j\cdot\nabla)\mathbf u .}
\label{eq:S3-bond-deformation}
\end{equation}

To linear order in the displacement gradients, the corresponding change of its length is

\begin{equation}
{\frac{|\boldsymbol{\delta}'_j|-a}{a}
=
\frac{\delta_j^m u_{mn}\delta_j^n}{a^2},}
\label{eq:S3-bond-length}
\end{equation}

where

\begin{equation}
{u_{ij}
=
\frac{1}{2}
(\partial_i u_j+\partial_j u_i).}
\label{eq:S3-strain-tensor}
\end{equation}

Using

\begin{equation}
{\beta
=
-\frac{\partial\ln t_{\rm gr}}{\partial\ln a},}
\label{eq:S3-gruneisen}
\end{equation}

the change of the nearest-neighbor hopping is therefore
\begin{equation}
\delta t_j=
-\beta t_{\rm gr}
\frac{\delta_j^m u_{mn}\delta_j^n}{a^2}.
\label{eq:S3-dtj}
\end{equation}

Using the bond vectors of Sec.~S1, Eq.(\ref{deltas})
the strain-induced hopping corrections are
\begin{align}
\delta t_1
&=
-\beta t_{\rm gr}u_{xx},
\\
\delta t_2
&=
-\beta t_{\rm gr}
\left(
\frac14 u_{xx}
+\frac34 u_{yy}
+\frac{\sqrt3}{2}u_{xy}
\right),
\\
\delta t_3
&=
-\beta t_{\rm gr}
\left(
\frac14 u_{xx}
+\frac34 u_{yy}
-\frac{\sqrt3}{2}u_{xy}
\right).
\end{align}

The strain-induced off-diagonal matrix element is therefore
\begin{equation}
(\delta h_{\mathrm G}^+)_{AB}
=
-e^{-i \pi/6}\sum_{j=1}^{3}
\delta t_j
e^{i\mathbf K_A\cdot\boldsymbol\delta_j},
\end{equation}
where the valley is represented by Eq.~(\ref{KA}) and the $\boldsymbol{\delta}_j$ are defined in
Eq.~(\ref{deltas}).
This gives
\begin{equation}
(\delta h_{\mathrm G}^+)_{AB}
=
\frac{3\beta t_{\rm gr}}{4}
\left[
-2u_{xy}
+i(u_{xx}-u_{yy})
\right].
\end{equation}
The  monolayer strain perturbation can be written as
\begin{equation}
\delta h_{\mathrm G}^+=
-\hbar v_F
\boldsymbol\sigma\cdot\mathbf A_G,
\end{equation}
with
\begin{equation}
\mathbf A_{\mathrm G}=
\frac{\beta}{2a}
\begin{pmatrix}
2u_{xy}\\
u_{xx}-u_{yy}
\end{pmatrix}.
\label{eq:S3-AG}
\end{equation}

{
The corresponding monolayer graphene pseudomagnetic field in tesla is
\begin{equation}
{B_{\mathrm G}=
\frac{\hbar}{e}\left(\boldsymbol\nabla\times\mathbf A_{\mathrm G}\right)_z.}
\label{eq:S3-BG}
\end{equation}
For the isolated dislocation considered above, this gives
\begin{equation}
B_{\mathrm G}(r,\varphi)=
\frac{3\sqrt3\beta}{4\pi}
B_0(r,\varphi).
\label{eq:S3-BG-dislocation}
\end{equation}
}

Up to this point we have considered the graphene $K$ valley,
$\eta=+1$. We now project the intralayer perturbation onto the two
moir\'e corners. {For $\xi=+1$, the central spinor belongs
to layer~1, but the field must be extracted after the same canonical
normalization that defines the projected velocity.  With
\begin{equation}
Z=1+6\alpha^2,
\qquad
d=1-3\alpha^2,
\qquad
v_*=v_F\frac{d}{Z},
\end{equation}
the normalized direct perturbation is
$\delta h_G^+/Z=-\hbar(v_F/Z)\boldsymbol\sigma\cdot\mathbf A_G$.
Matching it to
$-\hbar v_*\boldsymbol\sigma\cdot\mathbf A_{\rm intra}^{+,+}$ gives
\begin{equation}
\mathbf A_{\rm intra}^{+,+}
=\frac{\mathbf A_{\mathrm G}}{1-3\alpha^2},
\end{equation}
and hence
\begin{equation}
B_{\rm intra}^{+,+}=
\frac{B_{\mathrm G}}{1-3\alpha^2}.
\end{equation}
The common factor $Z^{-1}$ divides both the perturbation and the projected
velocity and therefore cancels from the effective momentum shift.}
For $\xi=-1$, the central spinor belongs to layer~2, and the
perturbation enters through the virtual layer-1 satellite states.
{
Applying the same $Z^{-1}$ normalization and the $\mathcal U_-$
sublattice transformation to the satellite correction gives
\begin{equation}
B_{\rm intra}^{+,-}=
-\frac{3\alpha^2}{1-3\alpha^2}
B_{\mathrm G}.
\end{equation}
The two sectors at the opposite graphene valley follow from time reversal,
\begin{equation}
B_{\rm intra}^{-\eta,-\xi}=
-B_{\rm intra}^{\eta,\xi}.
\end{equation}
Combining the four sectors gives
\begin{equation}
B_{\rm intra}^{\eta,\xi}=
\frac{
(1-3\alpha^2)\eta+(1+3\alpha^2)\xi
}{
2(1-3\alpha^2)
}
B_{\mathrm G}.
\label{eq:S3-Bintra}
\end{equation}
}

{
\subsection{Total pseudomagnetic field and valley symmetry}\label{sec:S-totalB}
In this subsection we add the two contributions. The total field is Eq.~\eqref{eq:main-B} of the main text; we also derive how it transforms between valleys and cones, which underlies the symmetry arguments of the main text.

Adding the intralayer and interlayer fields in each sector and using
$B_{\mathrm G}=(\beta/\beta_c)B_0$, we obtain
\begin{equation}
B^{\eta,\xi}
=B_{\rm intra}^{\eta,\xi}+B_{\rm inter}^{\eta,\xi}
=C_{\eta\xi}B_{\mathrm G},
\qquad
C_{\eta\xi}=\frac{\eta}{2}+\xi Q(\theta),
\end{equation}
where $Q(\theta)$ is given by
Eq.~\eqref{eq:monolayer-field-comparison} of Sec.~\ref{sec:S-fields}.
Table~\ref{tab:four-sector-fields} lists the two contributions and
their sum for each sector, with $d=1-3\alpha^2$.

\begin{table}[H]
\centering
\caption{Intralayer, interlayer, and total pseudomagnetic fields
in the small-angle first-star approximation. The ratios use the
signed out-of-plane components and are normalized to the monolayer
field $B_{\mathrm G}$. The central layer is the layer retained as
the low-energy block in the projection.}
\label{tab:four-sector-fields}
\begin{tabular}{cccccc}
\hline\hline
$\eta$ & $\xi$ & Central layer
& $B_{\rm intra}/B_{\mathrm G}$
& $B_{\rm inter}/B_{\mathrm G}$
& $C_{\eta\xi}$ \\
\hline
$+$ & $+$ & 1 & $1/d$
& $-3\alpha^2\beta_c/(\beta d)$ & $1/2+Q$ \\
$+$ & $-$ & 2 & $-3\alpha^2/d$
& $+3\alpha^2\beta_c/(\beta d)$ & $1/2-Q$ \\
$-$ & $+$ & 2 & $+3\alpha^2/d$
& $-3\alpha^2\beta_c/(\beta d)$ & $-1/2+Q$ \\
$-$ & $-$ & 1 & $-1/d$
& $+3\alpha^2\beta_c/(\beta d)$ & $-1/2-Q$ \\
\hline\hline
\end{tabular}
\end{table}

Time reversal reverses both valley indices and the pseudomagnetic field,
\begin{equation}
B^{-\eta,-\xi}(\mathbf r)=-B^{\eta,\xi}(\mathbf r).
\label{eq:S3-field-time-reversal}
\end{equation}
At fixed graphene valley $\eta$, the terms proportional to $Q(\theta)$
cancel in the equal-weight average over the two moir\'e corners,
\begin{equation}
\frac{B^{\eta,+}+B^{\eta,-}}{2}
=\frac{\eta}{2}B_{\mathrm G}.
\label{eq:S3-corner-average}
\end{equation}
The mean-square field at fixed $\eta$ is
\begin{equation}
\frac{(B^{\eta,+})^2+(B^{\eta,-})^2}{2}
=\left[\frac14+Q(\theta)^2\right]B_{\mathrm G}^{\,2}.
\label{eq:S3-corner-mean-square}
\end{equation}
In a state polarized in one graphene valley both corners carry current. To linear order in the field their transverse
responses add. If the two corners contribute with equal weights, the response is set by the corner average, Eq.~\eqref{eq:S3-corner-average}: the
twist-dependent parts cancel and half the monolayer field of the dislocated layer remains (the sum over the corners is $\eta B_{\rm G}$). With unequal weights, for example
in a displacement field, the terms with $Q(\theta)$ do not cancel. The mean square,
Eq.~\eqref{eq:S3-corner-mean-square}, enters at second order and does not cancel. Without valley polarization the time-reversed valley contributes the opposite field and the
linear response cancels altogether. The ballistic calculation (Sec.~\ref{sec:S-scattering}) treats each corner with its own
field and keeps all orders; Fig.~\ref{fig:flow}(b,c) shows the result.

\subsection{Vanishing continuum pseudomagnetic flux}\label{sec:S-zeroflux}
In this subsection we show that the smooth pseudomagnetic field encloses no flux on any annulus, the statement below Eq.~\eqref{eq:main-B} of the main text. It is why this field cannot produce an Aharonov--Bohm effect.

For $r>0$, every sector field is a sector-dependent constant multiplying
$B_0$.  On an annulus $\epsilon<r<R$ its flux is
\begin{align}
\int_{\epsilon<r<R}d^2r\,B^{\eta,\xi}
&\propto
\int_\epsilon^R\frac{dr}{r}
\int_0^{2\pi}d\varphi\,
\bigl(
c_2\cos2\varphi+s_2\sin2\varphi
\nonumber\\[-1mm]
&\hspace{42mm}
+c_4\cos4\varphi+s_4\sin4\varphi
\bigr)=0,
\label{eq:S3-zero-flux-annulus}
\end{align}
because every nonzero angular harmonic integrates to zero.  This statement
alone does not specify the singular point at $r=0$.  To make the flux of the smooth field well defined through the core, we regularize each $r^{-2}$
harmonic as
\begin{equation}
f_m(r)=\frac{r^m}{(r^2+r_s^2)^{(m+2)/2}},
\qquad m=2,4,
\label{eq:S3-smooth-harmonic}
\end{equation}
where $m$ is the order of the angular harmonic. This radial
regularization preserves the $m=2,4$ angular dependence, so that
\begin{equation}
B_0^{\rm reg}(r,\varphi)
=\frac{\hbar}{e}\sum_{m=2,4}f_m(r)
\left(c_m\cos m\varphi+s_m\sin m\varphi\right).
\label{eq:S3-regularized-field}
\end{equation}
Its angular average vanishes separately at every $r$, including through the
core, and hence
\begin{equation}
\Phi_{\rm ps}^{\eta,\xi}
\equiv\lim_{R\to\infty}
\int_{|\mathbf r|<R}d^2r\,B^{\eta,\xi,\rm reg}(\mathbf r)=0.
\label{eq:S3-zero-flux-regularized}
\end{equation}
Every disk in this limit is centered on the dislocation.  For any nonzero
far-field angular function $G(\varphi)$ in
$B\sim G(\varphi)/r^2$, the absolute integral at large radius contains
$\int^R dr/r\int_0^{2\pi}|G(\varphi)|\,d\varphi$ and diverges
logarithmically.  

The zero flux in Eq.~\eqref{eq:S3-zero-flux-regularized} refers to the
smooth, regularized field with a dislocation-centered circular cutoff.
A $1/r$ gauge potential could still carry a net circulation
$\oint\mathbf A\cdot d\mathbf l$ that is invisible in $B$ away from the core.
Evaluating the far-field gauge potential of both mechanisms for the full
displacement, Eqs.~\eqref{eq:displacement-ux}--\eqref{eq:displacement-uy}, we find
$\oint\mathbf A^{\eta,\xi}\cdot d\mathbf l=0$ on every circle around the dislocation, in every sector. That the regularized field has no
additional $\delta$ function at $r=0$ is part of the definition of the smooth model. The winding of the displacement by $\mathbf b$ gives a separate,
translational phase, equivalent to the singular flux derived next.

\subsection{Singular pseudoflux of the moir\'e Dirac cones}
\label{sec:S-core-flux}
In this subsection we compute the holonomy of the moir\'e Dirac states around the core and show that its Abelian phase is quantized, Eq.~\eqref{eq:main-W} of the main text: hybridization cannot dilute the flux. The remaining SU(2) rotation of the Dirac doublet is not quantized.

On a circuit around the dislocation the displacement of layer~1 advances
by $\mathbf b$, Eq.~\eqref{eq:displacement-split}. In monolayer graphene
a lattice translation by $\mathbf b$ gives the Bloch phase
$e^{i\eta\mathbf K\cdot\mathbf b}$, equivalent to a singular pseudoflux at
the core~\cite{Mesaros2009}. Here we determine the corresponding phase
of the moir\'e Dirac states, which hybridize the dislocated and the
pristine layer.

\paragraph{Far field as a rigid shift.}
At distances $r\gg L_M$ the bilayer is locally uniform TBG with layer~1
rigidly shifted by $\mathbf d=\mathbf u_{\rm top}(\varphi)=(\varphi/2\pi)\mathbf b$;
the gradients of $\mathbf u$ produce the smooth fields treated above.
By Eq.~\eqref{eq:S3-T-deformed}, a rigid shift changes only the tunneling,
$T_j\to T_j\,e^{i\eta\mathbf K_j\cdot\mathbf d}$. Going once around the
dislocation takes $\mathbf d$ from $0$ to $\mathbf b$. Since the three
$\mathbf K_j$ are equivalent, $\mathbf K_j\cdot\mathbf b=\mathbf K\cdot\mathbf b$
mod $2\pi$, so that $H(\mathbf b)=G\,H(0)\,G^\dagger$ with $G=e^{i\eta\mathbf K\cdot\mathbf b}$
on layer~1 and $1$ on layer~2. The operator $G$ relabels the layer-1 sites by one
Burgers vector; layer~2 is untouched. The phase acquired around the
dislocation is the Berry phase along $\mathbf d=\lambda\mathbf b$,
$\lambda:0\to1$, closed with $G$; at the Dirac point it is a $2\times2$ Wilson
loop $W$.

\paragraph{Exact reduction.}
A rigid shift of layer~1 translates the moir\'e pattern:
$H(\mathbf d)=D(\mathbf s)H(0)D(\mathbf s)^\dagger$ with
$D(\mathbf s)=e^{-i\hat{\mathbf p}\cdot\mathbf s}$ and
$\mathbf q_j\cdot\mathbf s=\mathbf K_j\cdot\mathbf d$, which is solvable because
$(\mathbf q_i-\mathbf q_j)\cdot\mathbf s=(\mathbf K_i-\mathbf K_j)\cdot\mathbf d$
is the magnifying-glass relation between the moir\'e and graphene
reciprocal lattices~\cite{Cosma2014}. At $\mathbf d=\mathbf b$,
$\mathbf s=\mathbf b_M$ is the Burgers vector of the moir\'e dislocation.
The spectrum does not depend on $\mathbf d$, and
\begin{equation}
W=\exp\!\left(-i\,\mathbf P\cdot\mathbf b_M\right)\,
V^\dagger D(\mathbf b_M)^\dagger G\,V,
\qquad \mathbf P=V^\dagger\hat{\mathbf p}V,
\label{eq:S3-wilson}
\end{equation}
where $V$ contains the two Dirac-point states. Read from right to left: $V$ holds the two Dirac-point states at
$\mathbf d=0$ as columns; along the path the states are the translated ones, $D(\mathbf s)V$, whose Berry connection
$V^\dagger\hat{\mathbf p}V=\mathbf P$ is constant, so the path contributes the factor $\exp(-i\mathbf P\cdot\mathbf b_M)$; at the
end $G$ multiplies the layer-1 components by $e^{i\eta\mathbf K\cdot\mathbf b}$ (the atomic Bloch phase of the dislocated
layer), $D(\mathbf b_M)^\dagger$ undoes the translation of the moir\'e pattern, and $V^\dagger$ compares the result with
the starting states. 

\emph{Closing the loop.}
Let $z_\eta=e^{i\eta\mathbf K\cdot\mathbf b}$ and
let $\Lambda_M$ denote the moir\'e reciprocal lattice.
The atomic translation $G$ contributes $z_\eta$ on
layer~1 and unity on layer~2. The inverse moir\'e
translation $D^\dagger(\mathbf b_M)$ contributes
$e^{i\mathbf p\cdot\mathbf b_M}$ to a plane wave
with momentum offset $\mathbf p$.
Since $\mathbf q_j\cdot\mathbf b_M
=\mathbf K_j\cdot\mathbf b$, we have
\[
e^{i(\mathbf g\pm\eta\mathbf q_j)\cdot\mathbf b_M}
=z_\eta^{\pm1},
\qquad \mathbf g\in\Lambda_M.
\]
The momentum offsets in Eqs.~(S26)--(S30) are
unchanged modulo $\Lambda_M$ by successive pairs
of interlayer tunneling processes. The following
translation factors therefore hold for all momentum
shells.

\begin{center}
\setlength{\tabcolsep}{7pt}
\renewcommand{\arraystretch}{1.2}
\begin{tabular}{cccccc}
\hline\hline
Corner & Layer & $\mathbf p\bmod\Lambda_M$
& Atomic $G$ & Moir\'e $D^\dagger$
& Product $D^\dagger G$ \\
\hline
$\xi=\eta$ & 1 & $\mathbf 0$
& $z_\eta$ & $1$ & $z_\eta$ \\
$\xi=\eta$ & 2 & $+\eta\mathbf q_j$
& $1$ & $z_\eta$ & $z_\eta$ \\
\hline
$\xi=-\eta$ & 1 & $-\eta\mathbf q_j$
& $z_\eta$ & $z_\eta^{-1}$ & $1$ \\
$\xi=-\eta$ & 2 & $\mathbf 0$
& $1$ & $1$ & $1$ \\
\hline\hline
\end{tabular}
\end{center}

At $\xi=\eta$, both layer components acquire
the same phase factor $z_\eta$. At $\xi=-\eta$,
the two phases cancel on layer~1, while layer~2
acquires neither. The closing factor is therefore
a scalar common to the entire hybridized state,
independent of the layer weights.

\emph{Rotation of the doublet.}
At each corner, the Dirac doublet of the uniform
reference bilayer is invariant under $C_3$.
Since $\hat{\mathbf p}$ transforms as an in-plane
vector, $\operatorname{tr}\mathbf P$ is a
$C_3$-invariant in-plane vector and must vanish.
Consequently,
\[
R_{\eta\xi}=e^{-i\mathbf P\cdot\mathbf b_M},
\qquad
\det R_{\eta\xi}
=e^{-i\mathbf b_M\cdot\operatorname{tr}\mathbf P}=1.
\]
Combining the two factors gives
\[
W_{\eta\xi}=
\begin{cases}
z_\eta R_{\eta\xi}, & \xi=\eta,\\
R_{\eta\xi}, & \xi=-\eta,
\end{cases}
\qquad R_{\eta\xi}\in SU(2),
\]
which is Eq.~(3) of the main text.
The determinant alone would fix the
Abelian phase only modulo $\pi$; here the phase is obtained directly, as a scalar common to both layers, and
$R_{\eta\xi}\to\openone$ continuously for decoupled layers. In particular,
\begin{equation}
\det W=e^{2i\eta\mathbf K\cdot\mathbf b}\ (\eta\xi=+1),\qquad
\det W=1\ (\eta\xi=-1),
\label{eq:S3-detW}
\end{equation}
the form used in the numerical check below. The Abelian part of the holonomy is
$e^{i\eta\mathbf K\cdot\mathbf b}$ or $1$, which gives Eq.~\eqref{eq:core-flux}
of Sec.~\ref{sec:S-fields}. It does not imply that each Dirac-point state acquires
this phase: $W$ is the scalar factor times $\exp(-i\mathbf P\cdot\mathbf b_M)$,
whose generator is traceless and rotates the doublet, so the two eigenphases differ by a
twist-dependent amount, and at $\eta\xi=-1$ the condition $\det W=1$ still
allows a nontrivial SU(2) rotation. In a
single-valued gauge the twisted boundary condition $e^{i\eta\mathbf K\cdot\mathbf b}$ is
equivalent to an Aharonov--Bohm vector potential
$-(\eta\mathbf K\cdot\mathbf b/2\pi)\nabla\varphi$ in the convention
$\mathbf k\to\mathbf k-\mathbf A$.

\paragraph{What is and is not quantized.}
The traceless matrix $\mathbf P\cdot\mathbf b_M$ generates a rotation inside
the Dirac doublet with continuous, twist-dependent angle; it vanishes for
decoupled layers. For band states at the Fermi energy the far-field phase
likewise contains a direction-dependent part; its average over the Fermi
contour equals the quantized value. This average does not by itself justify
a scalar Aharonov--Bohm cross section, since scattering probabilities are
nonlinear in the phase and depend on the incident direction. The
direction-dependent part corresponds to one contribution to the pseudo-electric dipole, its geometric part
(Sec.~\ref{sec:S-rectification}). The cross sections of
Sec.~\ref{sec:S-scattering} use the full dipole, so adding the SU(2) rotation separately would
count it twice. The
displacement on a large circle also has finite angular excursions, so the
path-ordered rotation of the doublet is not tested by the determinant
along deformed paths. Breaking $C_3$ moves the Dirac points
away from the moir\'e corners and makes the Abelian phase drift continuously.

\paragraph{Numerical check.}
We evaluated $W$ in the multishell continuum model, both directly from the
eigenvectors along the path and from Eq.~\eqref{eq:S3-wilson}; the two agree to
four digits. For $1.05^\circ\le\theta\le5^\circ$, $w_0/w_1=1$ and $0.8$, momentum
cutoffs between $2q$ and $7q$, $\arg\det W/2\pi$ from Eq.~\eqref{eq:S3-wilson} equals the value of Eq.~\eqref{eq:S3-detW} to $10^{-14}$. The direct
product of overlaps along a discretized path approaches the same value: at $\alpha=0.4$ and cutoff $4q$ the error is $1.4\times10^{-7}$ for a
straight path of $1600$ steps and at most $8.3\times10^{-6}$ for two deformed paths of $800$ steps. The phase
vanishes for $\mathbf b=\mathbf a_1+\mathbf a_2$, for which $\mathbf K\cdot\mathbf b=2\pi$.
A uniaxial deformation of the moir\'e by $5\%$ shifts it by about
$0.008\times2\pi$.

\paragraph{Transport.}
The singular flux enters the transport calculation as an
Aharonov--Bohm scatterer localized at the core, acting only on carriers
in the cone from the dislocated layer (Sec.~\ref{sec:S-scattering}).
For a primitive Burgers vector it carries $\pm\Phi_0/3$ in the sectors
$(\pm,\pm)$ and none in $(+,-)$ and $(-,+)$.
}

\section{Pseudo-electric potential and local twist texture}
In this section we derive the two smooth fields that preserve the time reversal $\sigma_y\mathcal K$ of one cone, the scalar $U$ of Eq.~\eqref{eq:main-H} and the texture, the change of the Dirac velocity by the local twist and heterostrain. Their effect on scattering is discussed in Sec.~\ref{sec:S-scattering}.
\subsection{Pseudo-electric potential}\label{sec:S-pseudoelectric}
\label{sec:S-dh0}
Here we compute the strength of the pseudo-electric dipole and show why Coulomb screening does not act on it.

\begin{figure*}[t]
\centering
\includegraphics[width=\textwidth]{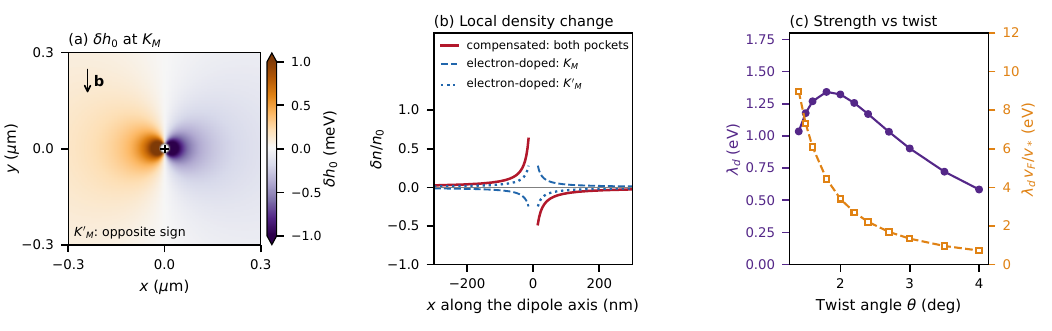}
\caption{The pseudo-electric potential of the dislocation is long ranged
and layer odd. (a) $\delta h_0$ at $K_M$ for $\theta=2^\circ$, drawn with the Burgers vector along $-y$ (arrow; in Fig.~\ref{fig:tbg_dislocation_schematic} it points at $30^\circ$ to the $x$ axis); it has the
opposite sign at $K'_M$.
(b) Relative equilibrium density change along the axis of the dipole, perpendicular to the Burgers vector. At charge compensation
the hole pocket at $K_M$ and the electron pocket at $K'_M$ change
identically (solid). In the electron-doped state the two
pockets change oppositely (dashed, dotted). The compensated pockets are produced by a potential difference of $100\,$meV between the layers, which shifts the two cones by $\pm11\,$meV; the doped curves are at zero bias with $E_F=23\,$meV. $n_0$ is the unperturbed density of the pocket at each corner, $7.9\times10^{10}$ and $3.4\times10^{11}\,$cm$^{-2}$, including spin and graphene valley. The net charge vanishes to linear order in both cases, because the two pockets have equal densities of states.
(c) Coupling $\lambda_d$ (circles) and its strength relative to the Fermi
energy at fixed density, $\lambda_d v_F/v_*$ (squares), versus twist angle.}
\label{fig:S-pseudoelectric}
\end{figure*}

\paragraph{Coefficient.}
We obtain $\lambda_d$ in Eq.~\eqref{eq:dh0} from the multishell continuum
model by applying a uniform dilatation of layer~1 through the tunneling
phases of Eq.~\eqref{eq:S3-T-deformed} and following the energy of the
Dirac point at each corner. At $\theta=2^\circ$,
$\lambda_d=3.89\,\hbar v_Fq=1.32\,\mathrm{eV}$ ($v_F=0.87\times10^6\,$m/s, as throughout), with opposite signs at the
two corners of a graphene valley. Time reversal, which maps
$(\eta,\xi)\to(-\eta,-\xi)$, then fixes the factor $\eta\xi$.
$\lambda_d$ peaks near $1.8^\circ$
[Fig.~\ref{fig:S-pseudoelectric}(c)], because the factor $\hbar v_Fq$
decreases with the twist angle while hybridization grows. The relevant
ratio to the Fermi energy at fixed density, $\lambda_d v_F/v_*$, increases
monotonically from $0.7\,\mathrm{eV}$ at $4^\circ$ to $9\,\mathrm{eV}$ at
$1.4^\circ$.
For the displacement of Eqs.~\eqref{eq:displacement-ux}
and~\eqref{eq:displacement-uy},
$\boldsymbol\nabla\!\cdot\mathbf u=-(A_{\rm el}/\pi)
(b_x\sin\varphi-b_y\cos\varphi)/r$. The intralayer deformation potential
$g\,\boldsymbol\nabla\!\cdot\mathbf u$ of layer~1 also contributes a
corner-odd part, weighted by the layer polarization of the Dirac states,
$g(w_1^{+}-w_1^{-})/2\simeq0.1\,g$. For $g\approx3\,\mathrm{eV}$ this
changes $\lambda_d$ by about $20\%$. We omit it because $g$ is uncertain. The corner-even part of the deformation potential changes the net charge and is screened, but only partially at wavevectors $q\sim k$ ($q_{\rm TF}/k\approx10$ for $g=8$, $\epsilon=4$), so a residual of order $10\%$ of its bare value remains. It does not affect the skew scattering of the flux cone, but it adds to the weak scattering of the cone without flux and to the time-reversal-even fields that enter the rectification; we do not include it.

\paragraph{Screening.}
The corner-odd potential changes the densities of the two cones by equal and
opposite amounts whenever the two cones have equal densities of states: without a displacement field at any
doping, and at charge compensation also with one. The local charge then vanishes
at linear order and Coulomb screening does not act. Away from compensation a displacement field makes the densities of states unequal and the cancellation incomplete, even when both cones are filled (Sec.~\ref{sec:S-current-flux-removed}). The Dirac states are partially layer
polarized, with layer-1 weights $w_1\simeq0.62$ and $0.38$ at the two
corners ($\alpha=0.308$, converged in the momentum cutoff). The redistribution therefore creates an interlayer dipole. Its
feedback on $\delta h_0$ is set by
$(e^2d/\epsilon_0)\,(g\nu/2)\,(w_1^+-w_1^-)^2$, with
$d=0.34\,\mathrm{nm}$, $\nu$ the density of states of one pocket and $g=4$ for spin and graphene valley. This is below $1\%$ at
$10^{10}\,$cm$^{-2}$, the density of Figs.~\ref{fig:main-flow} and~\ref{fig:main-switch}, and about $2\%$ and $5\%$ for the compensated and the doped example of
Fig.~\ref{fig:S-pseudoelectric}(b); the dielectric response of the bilayer reduces it further. We neglect it.

\paragraph{Role in the ballistic calculation.}
In the scattering calculation the pseudo-electric potential is included unscreened, with the profile $w(\varphi)$ obtained from $\lambda_d$ and $\boldsymbol\nabla\!\cdot\mathbf u$. Switching it off changes the cross sections of the flux cone by less than $5\%$ (Sec.~\ref{sec:S-scattering}), but it dominates the weak scattering of the cone without flux; removing it lowers the rectified field of a valley-polarized state by about $20\%$ (Sec.~\ref{sec:S-rectification}).

\subsection{Local twist angle and heterostrain}
\label{sec:S-twist}
Here we compute how the local rotation and shear around the dislocation change the Dirac velocity, the texture.

The rotation of layer~1 around the dislocation follows from
Eqs.~\eqref{eq:displacement-ux}--\eqref{eq:displacement-uy},
$\omega=\tfrac12(\partial_xu_y-\partial_yu_x)
=-(1+A_{\rm el}+2B_{\rm el})\,\mathbf b\cdot\hat{\mathbf r}/(4\pi r)
=-\mathbf b\cdot\hat{\mathbf r}/(2\pi r)$, about $0.045^\circ$ at
$r=50\,\mathrm{nm}$. Since layer~2 is pristine, the local twist angle is
$\theta+\omega$. In the multishell model a uniform rotation shifts neither
the Dirac momentum nor the Dirac energy at zero bias, so it adds nothing to
$\mathbf A$ or $\delta h_0$. It changes the Dirac velocity,
$\delta v_*/v_*=(d\ln v_*/d\theta)\,\omega$, with
$d\ln v_*/d\theta=0.57$, $1.04$, and $3.82$ per degree at $2.4^\circ$,
$2^\circ$, and $1.4^\circ$.

\paragraph{Heterostrain.}
The symmetric part of the displacement gradient also changes the moir\'e
geometry, through $\mathbf q_j\to\mathbf q_j-G\mathbf K_j$ with
$G_{ik}=\partial_iu_k$. We apply a uniform gradient $G$ of layer~1 in the
multishell model, locate the Dirac point, and fit the cone
$E_\pm(\mathbf k_D+\mathbf k)=E_D+\mathbf w\cdot\mathbf k
\pm(\mathbf k\cdot g\,\mathbf k)^{1/2}$ on a small circle. The relative
velocity tensor is $\delta=\partial g/(2v_*^2)$. The rotation channel
reproduces $d\ln v_*/d\theta$ above to $0.5\%$. In the small-angle
convention a dilation leaves the cone unchanged, since it only rotates the
moir\'e pattern; at finite angle the exact mismatch changes $|\mathbf q|$ by
$-\epsilon|\mathbf q|/2$ for a uniform layer-1 dilation $\epsilon$, which is
smaller by a factor of order $\theta$ than the change $\omega|\mathbf q|/\theta$
produced by a rotation $\omega$. A shear strain
$s=(u_{xx}-u_{yy})/2+iu_{xy}$ gives a traceless anisotropy,
$\delta^{\rm tl}_{xx}+i\delta^{\rm tl}_{xy}=i\,c_{\rm sh}(\theta)\,s$, with
axes at $45^\circ$ to the strain axes, the same at both corners, and no
isotropic part at linear order. Table~\ref{tab:shear} lists $c_{\rm sh}$
together with the rotation coefficient
$c_{\rm rot}=d\ln v_*/d\omega$. The shear also tilts the cone; this term is
included in the scattering problem (Sec.~\ref{sec:S-scattering}, ``Two further terms''). At
$1.4^\circ$ the anisotropy reaches $2|\delta^{\rm tl}|\approx0.36$ at
$50\,\mathrm{nm}$, beyond linear response. How the texture is included in the scattering problem, including a positive-definite form valid at small angles, is described in Sec.~\ref{sec:S-texture}.

\begin{table}[h]
\caption{Velocity response of the moir\'e Dirac cone to a uniform
deformation of layer~1 (multishell): isotropic response to rotation
(per radian) and traceless response to shear strain.}
\label{tab:shear}
\begin{ruledtabular}
\begin{tabular}{ccccccc}
$\theta$ (deg) & 1.4 & 1.6 & 1.8 & 2.0 & 2.2 & 2.4\\
\hline
$c_{\rm rot}$ & 219 & 131 & 86.0 & 59.8 & 43.4 & 32.6\\
$c_{\rm sh}$ & 402 & 144 & 70.2 & 40.8 & 26.4 & 18.3\\
\end{tabular}
\end{ruledtabular}
\end{table}

\section{Smooth fields and core flux of the dislocation}\label{sec:S-fields}
In this section we collect the smooth fields and the core flux into the form used in the scattering problem. Each enters Eq.~\eqref{eq:main-H} of the main text as $1/r$, which makes the problem scale free. Throughout we consider a single defect in the ballistic regime; the fields derived in this section do not depend on the transport regime.

{At small twist angles, each graphene valley $\eta=\pm$
($K,K'$) hosts two low-energy Dirac cones, one at each of the
moir\'e Brillouin-zone corners $K_M$ ($\xi=+$) and $K'_M$
($\xi=-$). 
With this labeling, the cones at $\xi=\eta$ and $\xi=-\eta$
belong to layers~1 and~2, respectively, in the decoupled limit.
As throughout, ``valley'' refers to the graphene valley $\eta$ and the two moir\'e corners $\xi$ are its two cones. With $\mathbf k$ measured
from the corresponding moir\'e corner, the undeformed Hamiltonian
in the sublattice basis of Eq.~\eqref{eq:sector-basis} is
\begin{equation}
\mathcal H_{\eta\xi}(\mathbf k)
=\xi\hbar v_*
\left(\eta k_x\sigma_x+k_y\sigma_y\right).
\label{eq:moire-dirac}
\end{equation}
In the first-star approximation~\cite{BistritzerMacDonald2011},
the renormalized Dirac velocity is
\begin{equation}
v_*=v_F\frac{1-3\alpha^2}{1+6\alpha^2},
\qquad
\alpha=\frac{t}{\hbar v_Fq}.
\end{equation}
Here $v_F$ is the monolayer Dirac velocity, $t$ is the effective
interlayer tunneling amplitude, and $q=4\pi/(3L_M)$ is the
first-star momentum-transfer magnitude. The moir\'e period is
$L_M=\sqrt3a/[2\sin(\theta/2)]$, with $a$ the C--C bond length.

A smooth deformation produces a local perturbation that, when
projected onto the Dirac cone in sector $(\eta,\xi)$, takes the form
\begin{equation}
\delta\mathcal H_{\eta\xi}(\mathbf r)
=\delta h_0^{\eta,\xi}\sigma_0
+\delta h_x^{\eta,\xi}\sigma_x
+\delta h_y^{\eta,\xi}\sigma_y .
\end{equation}
The scalar term $\delta h_0^{\eta,\xi}$ shifts the local Dirac-point energy. 
The other two terms displace the Dirac point in wave-vector space.
Matching their coefficients to Eq.~\eqref{eq:moire-dirac} with
$\mathbf k\to\mathbf k-\mathbf A^{\eta,\xi}(\mathbf r)$ gives
\begin{equation}
\mathbf A^{\eta,\xi}
=-\frac{\xi}{\hbar v_*}
\left(\eta\,\delta h_x^{\eta,\xi},\,\delta h_y^{\eta,\xi}\right).
\label{eq:gauge-field}
\end{equation}
The real-space curl of this local wave-vector shift gives the
pseudomagnetic field,
\begin{equation}
\mathbf B^{\eta,\xi}(\mathbf r)
=\frac{\hbar}{e}\,
\boldsymbol\nabla\times\mathbf A^{\eta,\xi}(\mathbf r),
\end{equation}
where $e>0$ is the elementary charge.
}

The scalar term $\delta h_0^{\eta,\xi}$ acts as a pseudo-electric
potential. Unlike $\mathbf B^{\eta,\xi}$, it produces no Hall deflection by
itself; in the ballistic problem studied here it acts as a scalar scattering
potential. For the
dislocation, the dominant contribution comes from the stacking
modulation of the interlayer tunneling,
\begin{equation}
\delta h_0^{\eta,\xi}=\eta\xi\,\lambda_d\,\boldsymbol\nabla\!\cdot\mathbf u,
\label{eq:dh0}
\end{equation}
with $\lambda_d\simeq1.3\,\mathrm{eV}$ at $\theta=2^\circ$
(Sec.~\ref{sec:S-dh0} and
Fig.~\ref{fig:S-pseudoelectric}). Since
$\boldsymbol\nabla\!\cdot\mathbf u\propto r^{-1}$, this potential is
long ranged, about $1\,\mathrm{meV}$ at $r=50\,\mathrm{nm}$. It has
opposite signs for the cones originating from the two layers, so it is
opposite at the two moir\'e corners of a graphene valley and equal for
time-reversed partners. It thus acts as a local interlayer bias rather
than a local chemical potential.
Because it is opposite on the two cones, it moves carriers between the corners without changing the net
charge whenever the two cones have equal densities of states: without a displacement field at any doping, and at charge
compensation also with one. Coulomb screening then does not act on it at linear order, apart from an interlayer-dipole
correction below $1\%$ at $10^{10}\,$cm$^{-2}$ (Sec.~\ref{sec:S-dh0}). Away from compensation a displacement field makes the densities of
states unequal, and the potential is partly screened (Sec.~\ref{sec:S-current-flux-removed}). One contribution to it, of the
opposite sign, is geometric and corresponds to the non-Abelian part of the core holonomy (Sec.~\ref{sec:S-rectification}). At fixed density, its strength relative to the
Fermi energy, $\lambda_d v_F/v_*$, grows by an order of magnitude as the
twist angle decreases from $4^\circ$ to $1.4^\circ$.

The dislocation also deforms layer~1 relative to the pristine layer~2,
and the moir\'e pattern magnifies this relative deformation by a factor
of order $1/\theta$. The local rotation
$\omega=-(\mathbf b\cdot\hat{\mathbf r})/(2\pi r)$, independent of the
elastic constants, changes the local twist angle to $\theta+\omega$. It
produces neither a pseudomagnetic field nor a shift of the Dirac point,
but it changes the moir\'e Dirac velocity $v_*$, which is very sensitive
to $\theta$ near the magic angle: $d\ln v_*/d\theta$ grows from $0.6$ to
$3.8$ per degree between $2.4^\circ$ and $1.4^\circ$. The shear strain,
besides generating the gauge field above, acts as a local heterostrain.
It distorts the moir\'e lattice anisotropically and makes the Dirac cone
elliptic. Per unit shear strain, the relative velocity anisotropy grows
from $18$ at $2.4^\circ$ to $400$ at $1.4^\circ$, comparable to or larger
than the effect of the rotation (Sec.~\ref{sec:S-twist}). To leading order a dilation only rotates the
moir\'e pattern; at finite angle it also changes $|\mathbf q|$ by
$-\epsilon|\mathbf q|/2$, a factor of order $\theta$ smaller than the
effect of a rotation of the same size. At $50\,\mathrm{nm}$ from the core, the rotation
and the heterostrain each change the velocity by about $5\%$ at
$2^\circ$ and by tens of percent at $1.4^\circ$. These geometric effects are the same at both moir\'e corners.

{For a dislocation in layer~1, two mechanisms contribute to this
field. Strain within the dislocated layer generates the gauge field
familiar from monolayer graphene. The displacement of layer~1
relative to layer~2 also changes the local stacking around the
dislocation, modulating the interlayer tunneling.

Writing the total field as
$\mathbf B^{\eta,\xi}=\mathbf B_{\rm intra}^{\eta,\xi}
+\mathbf B_{\rm inter}^{\eta,\xi}$, we obtain in the small-angle
first-star approximation
\begin{equation}
\begin{aligned}
\mathbf B_{\rm intra}^{\eta,\xi}
&=\left[\eta\frac{1+\eta\xi}{2}
+\xi\mathcal F(\theta)\right]\mathbf B_{\mathrm G},\\
\mathbf B_{\rm inter}^{\eta,\xi}
&=-\xi\mathcal F(\theta)\,\mathbf B_0 ,
\end{aligned}
\label{eq:field-contributions}
\end{equation}
where $\mathbf B_0(\mathbf r)$ is the spatial field profile set by
the dislocation displacement [Eq.~\eqref{eq:multipolar-field}],
and the common twist-dependent factor is
\[
\mathcal F(\theta)\equiv\frac{3\alpha^2}{1-3\alpha^2}
=\frac{1}{3}\left(\frac{v_F}{v_*}-1\right).
\]
It vanishes for decoupled layers and grows as the twist angle
is reduced on the $v_*>0$ branch.

The monolayer field for the same deformation is
$\mathbf B_{\mathrm G}=(\beta/\beta_c)\mathbf B_0$, with
$\beta_c=4\pi/(3\sqrt3)\simeq2.42$.
The parameter $\beta=-\partial\ln t_{\rm gr}/\partial\ln a$
measures the strain sensitivity of the intralayer hopping
$t_{\rm gr}$. The stacking-induced interlayer contribution
is independent of $\beta$.

Only the $\xi=\eta$ cone inherits the monolayer field
$\eta\mathbf B_{\mathrm G}$ of the dislocated layer.
At $\xi=-\eta$, both field contributions arise through
interlayer hybridization. The two terms proportional to $\mathcal F$ each
reverse sign between the moir\'e corners at fixed $\eta$.
}

{Writing the total field as
$\mathbf B^{\eta,\xi}=C_{\eta\xi}\mathbf B_{\mathrm G}$ gives
$C_{\eta\xi}=\eta/2+\xi Q(\theta)$, where
\begin{equation}
Q(\theta)=\frac12+
\left(1-\frac{\beta_c}{\beta}\right)\mathcal F(\theta).
\label{eq:monolayer-field-comparison}
\end{equation}
}
{At larger twist angles, the cone originating from the dislocated
layer experiences nearly the same pseudomagnetic field as in a
monolayer under the same deformation. As $\theta$ decreases toward the magic angle, interlayer hybridization strengthens and
$\mathcal F(\theta)$ grows.
For
$\beta>\beta_c$, the twist-dependent intralayer strain term
outweighs the opposing contribution from spatial variations in
stacking. The net pseudomagnetic field at the cone originating
from the dislocated layer ($\eta\xi=+1$) therefore exceeds the
monolayer field in magnitude for the same deformation. The excess
field, in turn, appears with the opposite sign at the other
moir\'e corner ($\eta\xi=-1$) of the same graphene valley.

For $0<\beta<\beta_c$, the interlayer term dominates the
twist-dependent correction. As the twist angle decreases, this
correction initially weakens the field at the cone originating
from the dislocated layer. The first-star model then predicts
that the field at the cone originating from layer~2 is the first
to exceed the monolayer value in magnitude. Time reversal relates
the two graphene valleys through $C_{-\eta,-\xi}=-C_{\eta\xi}$.
The numerical results below use $\beta=3$, a representative value
for strained graphene~\cite{Ribeiro2009,Georgi2017}. The net factor is a
small difference of larger terms: in the first-star model at $2^\circ$,
$|C_{\eta\eta}|=0.92$ and $1.08$ for $\beta=2$ and $3$, so the field at the cone
of the dislocated layer is close to the monolayer field; the enhancement becomes
substantial only toward the magic angle. Relative to the Fermi energy at fixed
density, the field grows mainly because $v_*$ decreases.
}

For a single dislocation in layer~1, both contributions are
evaluated from the same isotropic-elastic displacement
$\mathbf u(\mathbf r)$, giving
\begin{equation}
\mathbf B_0(r,\varphi)=
\frac{\hbar\hat{\mathbf z}}{er^2}
\sum_{m=2,4}
\left[c_m\cos(m\varphi)+s_m\sin(m\varphi)\right].
\label{eq:multipolar-field}
\end{equation}
The dimensionless coefficients $c_m,s_m$, determined by the
Burgers vector $\mathbf b=(b_x,b_y)$ and Lam\'e coefficients
$\lambda_{\rm el},\mu_{\rm el}$, are given in Sec.~\ref{sec:S-inter}.

\begin{figure}[t]
  \centering
  \includegraphics[width=0.7\textwidth]{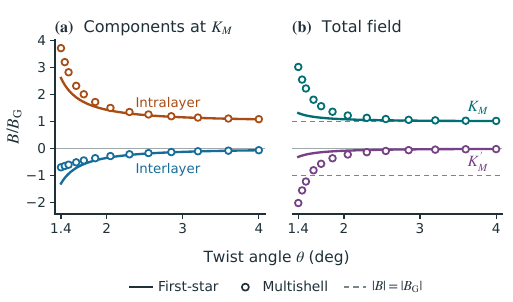}
 \caption{Twist-angle dependence of the signed pseudomagnetic fields
in the graphene $K$ valley ($\eta=+$), in units of the monolayer
field $B_{\mathrm G}$ for the same deformation.
(a) Intralayer and interlayer contributions at $K_M$.
(b) Total fields at $K_M$ and $K'_M$. The dashed lines at $\pm1$
mark the monolayer field magnitude.
Solid curves show the first-star results, and open circles show
the multishell linear-response results.
We use $ta/(\hbar v_F)=0.0268$ and $\beta=3$. At $2^\circ$ this gives $\alpha=0.3175$. The continuum scattering calculations use $\alpha=0.6153/\theta[^\circ]$, i.e.\ $ta/\hbar v_F=0.0260$ and $\alpha=0.308$ at $2^\circ$; the scaled lattice calculations keep $\alpha=0.308$ as the twist angle changes. Only the continuum fits to the density of states in Fig.~\ref{fig:S-core} take the smooth fields at the coupling of this figure.}
  \label{fig:twist-enhancement}
\end{figure}

{For the dislocation described above, we hold the deformation of
layer~1 fixed and vary the twist angle. Both the first-star and
multishell calculations find that reducing the twist angle strengthens
the pseudomagnetic fields at both moir\'e corners of the graphene
$K$ valley over the range shown in Fig.~\ref{fig:twist-enhancement}.
At $K_M$, interlayer hybridization enhances the field generated by
intralayer strain. The interlayer field generated by spatial variations in stacking
has the opposite sign [Fig.~\ref{fig:twist-enhancement}(a)].
Their sum remains larger in magnitude than the monolayer field
for the same deformation [Fig.~\ref{fig:twist-enhancement}(b)].
At $K'_M$, the Dirac cone originating from layer~2 acquires a field
equal in magnitude and opposite in sign to the excess field at $K_M$,
$B^{+,-}=-(B^{+,+}-B_{\mathrm G})$
[Fig.~\ref{fig:twist-enhancement}(b)]. This corner sum rule holds in both
the first-star and the multishell continuum model with symmetric Dirac
blocks; we have not tested it with particle--hole asymmetry or relaxed
tunneling, and time reversal alone does not imply it.
}

The smooth multipolar pseudomagnetic field considered here has
zero net flux in each $(\eta,\xi)$ sector,
\begin{equation}
\Phi_{\rm ps}^{\eta,\xi}
=
\lim_{R\to\infty}\int_{|\mathbf r|<R} d^2r\,
B^{\eta,\xi}(\mathbf r)
=0,
\label{eq:zero-flux}
\end{equation}
where the disks are centered on the dislocation. Because the far field
falls off as $r^{-2}$ with a nonzero angular profile, the plane integral
depends on how it is taken; for noncircular cutoffs it acquires a finite,
shape-dependent term (Sec.~\ref{sec:S-zeroflux}).
Equation~\eqref{eq:zero-flux} does not exhaust the flux seen by the
moir\'e Dirac electrons. On a circuit around the dislocation the
displacement of layer~1 advances by $\mathbf b$. In monolayer graphene
this produces the Bloch phase $e^{i\eta\mathbf K\cdot\mathbf b}$, with
$\mathbf K\cdot\mathbf b\in\{0,\pm2\pi/3\}$ mod $2\pi$, equivalent to a
singular pseudoflux $0$ or $\pm\Phi_0/3$ at the core,
$\Phi_0=h/e$~\cite{Mesaros2009}. In TBG the moir\'e Dirac states
hybridize the two layers, while only layer~1 is dislocated.
Nevertheless, the Abelian part of the core holonomy, the scalar phase factor of
the Wilson loop $W_{\eta\xi}$ over the Dirac doublet, Eq.~\eqref{eq:main-W}, is not renormalized by interlayer
tunneling. In each sector it corresponds to the singular flux
\begin{equation}
\Phi_{\rm core}^{\eta,\xi}
=-\frac{1+\eta\xi}{2}\,\eta\,\frac{\mathbf K\cdot\mathbf b}{2\pi}\,\Phi_0
\pmod{\Phi_0},
\label{eq:core-flux}
\end{equation}
carried entirely by the cone originating from the dislocated layer.
Its magnitude is $\Phi_0/3$ when $\mathbf K\cdot\mathbf b\equiv\pm2\pi/3$ and
zero otherwise. The holonomy also contains a twist-dependent SU(2)
rotation inside the Dirac doublet, which vanishes for decoupled layers and
is not quantized (Sec.~\ref{sec:S-core-flux}). It corresponds to
the geometric contribution to the pseudo-electric dipole introduced above, and is
therefore already contained in the smooth fields of the scattering problem;
its consequences are discussed in Sec.~\ref{sec:S-rectification}. The sign refers to the $\mathbf k-\mathbf A$ convention of
Eq.~\eqref{eq:gauge-field}; for $\mathbf b=\mathbf a_1$,
$\Phi_{\rm core}^{\pm,\pm}=\pm\Phi_0/3$, as required by time reversal.
The flux is independent of the twist angle and of the tunneling
parameters, and it is protected by the $C_3$ symmetry that pins the
Dirac points to the moir\'e corners.

The reason is that, far from the core, the dislocation shifts layer~1 rigidly,
which translates the moir\'e pattern by one moir\'e lattice vector $\mathbf b_M$
per circuit. Following the two Dirac-point states along this translation gives
the Wilson loop $W=e^{-i\mathbf P\cdot\mathbf b_M}\,V^\dagger D(\mathbf b_M)^\dagger G\,V$,
where $V$ contains the two states, $\mathbf P=V^\dagger\hat{\mathbf p}V$ is the
momentum projected on them, $D$ is the moir\'e translation and $G$ the atomic
Bloch phase of layer~1. For the cone from layer~1 the closing factor
$D^\dagger G$ is the scalar $e^{i\eta\mathbf K\cdot\mathbf b}$: the layer-1
components acquire the atomic phase, and the layer-2 components acquire the same
phase from the translation of the moir\'e pattern. For the cone from layer~2 it is
the identity. Because the Dirac-point states are $C_3$ eigenstates about the moir\'e
corner, $\mathbf P$ is traceless and $R_{\eta\xi}=e^{-i\mathbf P\cdot\mathbf b_M}\in SU(2)$
only rotates the doublet. Hence $W=e^{i\eta\mathbf K\cdot\mathbf b}R_{\eta\xi}$ for the cone
from layer~1 and $W=R_{\eta\xi}$ for the cone from layer~2, and the scalar factor does not
depend on the twist angle or on the tunneling (Sec.~\ref{sec:S-core-flux}). The total flux in sector
$(\eta,\xi)$ is therefore $\Phi_{\rm core}^{\eta,\xi}$: the twist-enhanced
smooth field adds none. In the transport analysis below, the singular
flux acts as an additional Aharonov--Bohm scatterer localized at the core.

\section{Ballistic scattering by one dislocation: method}
\label{sec:S-scattering}
In this section we solve the scattering problem of one dislocation exactly in angular-momentum channels and derive the symmetry relations of the main text: which fields can skew, the Onsager relation between the valleys, and the inversion asymmetry behind rectification. The results are used in the main text and in Sec.~\ref{sec:one-dislocation}. All lengths in the scattering problem are measured in units of $1/k$, with $k$ the carrier wavenumber measured from the moir\'e Dirac point.

\subsection{Sector Hamiltonian and partial waves}
Here we write the radial equations in each sector.
We solve valley $K$ ($\eta=+$) explicitly and obtain the other valley by time reversal (below). In sector $(+,\xi)$ the electrons obey
\begin{equation}
H=\xi\,\hbar v_*\,\boldsymbol\sigma\cdot(\mathbf p-\mathbf A)+U_\xi(\mathbf r),\qquad
\mathbf A=\mathbf A_{\rm core}+\frac{\mathbf a(\varphi)}r,\quad U=\hbar v_*\frac{w(\varphi)}r,
\label{eq:S-sector}
\end{equation}
where $\mathbf p=-i\boldsymbol\nabla$ is a wavevector, $\mathbf A_{\rm core}$ carries the flux $\Phi$ of Eq.~\eqref{eq:core-flux} and $\mathbf a$, $w$ are the far-field profiles of Sec.~\ref{sec:S-fields}, with Fourier harmonics $m=\pm2,\pm4$ for the radial and azimuthal components of $\mathbf a$ and $m=\pm1$ for the dipole $w$.

\emph{Partial waves.} The spinor is expanded as $\psi=\sum_m\big[f_m(r)e^{im\varphi},\,g_m(r)e^{i(m+1)\varphi}\big]^T$. The core flux replaces $m\to m-\Phi/\Phi_0$ in the centrifugal terms, and the smooth fields couple channels that differ by their harmonics. The radial equations form a first-order system $Y'=Q(r)Y$ for the $2N$ functions of $N=2M+1$ channels.

\emph{Integration.} The system is integrated outward from the core with QR re-orthonormalization after each segment, which keeps the many channels numerically independent. The smooth fields are switched off smoothly between the radii $R_c$ and $2R_c$, i.e.\ between $kr=X_c$ and $2X_c$ with $X_c=kR_c$ ($X_c=60$--$120$), and results are extrapolated in $1/X_c$. Outside, the solution is matched to free Bessel and Hankel waves of order $|m-\Phi/\Phi_0|$.

\emph{Accuracy.} The $S$ matrix is unitary to $10^{-6}$ or better. Because the $1/r$ fields scatter at every impact parameter up to $R_c$, the number of channels must grow with the cutoff, $M\gtrsim2.5\,X_c$ (Sec.~\ref{sec:S-onsager}). Isotropic cross sections and Hall angles at $2^\circ$ are insensitive to this (production settings $M=18$, $X_c=60$ agree with converged ones, $X_c=10$--$40$ with $M=30$--$100$, to $0.7^\circ$); quantities resolved in the direction of incidence need the converged settings.

\emph{Core.} The core is a disk of small radius $r_c$, at which we impose the one-parameter family of current-conserving boundary conditions $g/f=i\tan(\gamma/2)$, the same in every channel. It is not the most general condition: that allows a different phase in each channel and mixing of channels, which Sec.~\ref{sec:S-phases} treats. Scattering between the two cones at the core is not part of this boundary condition; it fades at low density faster than the core scattering within a cone (Sec.~\ref{sec:S-core}).

\emph{The other valley.} The time-reversed sector $(-\eta,-\xi)$ is obtained with incoming instead of outgoing boundary conditions. This reproduces $\sigma_\perp^{-\eta,-\xi}=-\sigma_\perp^{\eta\xi}$ to machine precision.

\subsection{Cross sections}
Here we define the cross sections and the Hall angle used throughout.
From the $S$ matrix in the channel basis, averaged over the direction of incidence,
\begin{equation}
k\sigma_\parallel=\tfrac12\sum_m\big|T_{m,m'}-T_{m+1,m'+1}\big|^2,\qquad
k\sigma_\perp={\rm Im}\sum_m S^*_{m,m'}S_{m+1,m'+1},\qquad T=S-1,
\label{eq:S-sigma}
\end{equation}
summed over $m'$ as well. These are the momentum-relaxation and transverse cross sections, defined by the rate of momentum transfer to a beam, $\dot{\mathbf k}\propto-(\sigma_\parallel\hat{\mathbf k}+\sigma_\perp\hat{\mathbf z}\times\hat{\mathbf k})$. The difference form for $\sigma_\parallel$ converges even though the Aharonov--Bohm partial-wave amplitudes do not decay: for the bare tube $T_m\to e^{\pm i\pi\Phi/\Phi_0}-1$ as $m\to\pm\infty$, and only the difference between neighbouring amplitudes vanishes.
The transverse cross section is a forward-interference effect~\cite{Shelankov2000}: away from the forward direction the
Aharonov--Bohm intensity is even in the scattering angle, and the skew comes from the interference of incident and
scattered waves at small angles. The scattering-matrix form captures it directly. For a diagonal $S$ the first harmonic of
the collision kernel is $L_{11}=\sum_m(S_m^*S_{m+1}-1)=-k\sigma_\parallel+ik\sigma_\perp$; for the bare tube the phases
jump only between $m=-1$ and $m=0$, which gives $e^{2\pi i/3}-1=-3/2+i\sqrt3/2$ and hence Eq.~\eqref{eq:main-ab} of the
main text, without products of the singular forward amplitude.

\subsection{The bare flux tube}
Here we solve the flux tube alone exactly; the result is Eq.~\eqref{eq:main-ab} of the main text.
\emph{Exact solution.} Without smooth fields the channels decouple. In channel $m$ the two spinor components are Bessel functions of orders $\nu_f=|m-\Phi/\Phi_0|$ and $\nu_g=|m+1-\Phi/\Phi_0|$. For every channel except the critical one, regularity at the origin fixes the solution and gives the phase shift
\begin{equation}
\delta_j=\frac\pi2\big(|j|-|j-\Phi/\Phi_0|\big),\qquad j=m+\tfrac12 .
\end{equation}
Inserting these into Eq.~\eqref{eq:S-sigma} gives Eq.~\eqref{eq:main-ab} of the main text: $k\sigma_\parallel=2\sin^2(\pi\Phi/\Phi_0)$ and $k\sigma_\perp=\sin(2\pi\Phi/\Phi_0)$.

\emph{The critical channel.} For $0<\Phi/\Phi_0<1/2$ the channel $j=1/2$ is critical: both solutions, behaving near the origin as $r^{-\Phi/\Phi_0}$ (in $f$) and $r^{\Phi/\Phi_0-1}$ (in $g$), are square integrable at the origin. Its phase is therefore set by the boundary condition at the core~\cite{Gerbert1989}.
\begin{itemize}
\item \emph{Scale-invariant conditions.} The two conditions $\gamma=0,\pi$ select one of the two power laws. They give exactly Eq.~\eqref{eq:main-ab} of the main text.
\item \emph{Any other condition} imposed at $r_c$ mixes the two power laws. The relative weight of the subleading one scales as $(kr_c)^{2\nu_{\min}}$ with $2\nu_{\min}=1-2\Phi/\Phi_0$. The cross sections approach Eq.~\eqref{eq:main-ab} of the main text as
\[
\delta(k\sigma)\propto(kr_c)^{1-2\Phi/\Phi_0}.
\]
\item \emph{Numerical check.} With a generic boundary condition, the logarithmic slopes of the deviation over four decades of $kr_c$ are $0.600$, $0.333$ and $0.208$ for $\Phi/\Phi_0=0.2$, $1/3$ and $0.4$. The predicted values are $0.6$, $1/3$ and $0.2$.
\end{itemize}
In the solver the pure tube reproduces Eq.~\eqref{eq:main-ab} of the main text to $10^{-3}$, and the phase shifts in all non-critical channels to machine precision.

\subsection{Smooth fields: cross sections}
Here we add the smooth fields and identify which of them skew; the symmetry argument is given in Sec.~\ref{sec:S-current-flux-removed}.
\emph{Flux cone at $2^\circ$, scale-invariant core, low density:} $k\sigma_\parallel=2.53$ and $k\sigma_\perp=1.02$.
\begin{itemize}
\item With the core flux set to zero and all smooth fields kept: $1.55$ and $-0.04$. The dipole alone gives exactly zero, as $\sigma_y\mathcal K$ requires; the gauge field alone $+0.005$.
\item The cone without flux: $0.24$ and $0.01$.
\item With the pseudo-electric potential switched off: $2.51$ and $1.06$.
\end{itemize}
For a point core ($kr_c=10^{-5}$) the Hall angle varies by less than $16\%$ for $\gamma\le0.75\pi$, but it changes sign close to $\gamma=\pi$, where the critical channel is resonant (Table~\ref{tab:S-gamma}).

\subsection{Local twist and heterostrain in the scattering problem}
\label{sec:S-texture}
Here we include the texture, which changes the local Dirac velocity but preserves $\sigma_y\mathcal K$.
\emph{The velocity tensor.} The local twist and heterostrain of Sec.~\ref{sec:S-twist} change the Dirac velocity. Written as a velocity tensor, the sector Hamiltonian becomes
\begin{equation}
H=\frac\hbar2\sum_b\Big\{\xi\sum_aV_{ab}(\mathbf r)\,\sigma_a,\;\Pi_b\Big\}+U,\qquad \boldsymbol\Pi=\mathbf p-\mathbf A,
\label{eq:S-texture}
\end{equation}
with $V=v_*(1+\varepsilon)\openone +v_*\tau$ to linear order. Here $\varepsilon=c_{\rm rot}\,\omega$, and $\tau$ is traceless symmetric with $\tau_{xx}+i\tau_{xy}=i\,c_{\rm sh}\,s$. The coefficients are those of Table~\ref{tab:shear}, and $\omega$ and $s$ come from the elastic displacement field of Eqs.~\eqref{eq:displacement-ux}--\eqref{eq:displacement-uy}. The anticommutator keeps $H$ Hermitian when $V$ varies in space.

\emph{Not scale free.} Both $\varepsilon$ and $\tau$ fall off as $\ell/r$ with $\ell\sim c\,|\mathbf b|$. Unlike the gauge field and the flux, which enter as pure numbers over $r$, the texture enters with the strength $k\ell$. The results therefore depend on $k/q$.

\emph{Positive-definite form.} Near the core the linear form can make the velocity negative: at $r=\Lm$ the smallest eigenvalue of $V/v_*$ is $0.71$, $0.54$ and $0.37$ at $2.4^\circ$, $2.0^\circ$ and $1.8^\circ$, but only $0.05$ at $1.6^\circ$ and $-0.75$ at $1.4^\circ$. We therefore use $V=v_*e^{\varepsilon}\big(\cosh|\tau|\,\openone +\sinh|\tau|\,\hat\tau\big)$. It agrees with the linear form to first order and is positive definite.
\begin{itemize}
\item At $2^\circ$ the two forms give Hall angles that differ by about $1^\circ$.
\item At $1.4^\circ$ even this form fails: the $S$ matrix is not unitary. We report results only down to $1.6^\circ$.
\end{itemize}

\emph{Inner cutoff.} The texture is switched on smoothly between $r=\Lm/2$ and $\Lm$, inside of which the continuum description does not hold, and switched off with the smooth fields at large $r$.

\emph{Checks.}
\begin{itemize}
\item With the texture set to zero the solver reproduces the $S$ matrix of the problem without texture exactly.
\item The $S$ matrix is unitary to $10^{-8}$--$10^{-7}$, also for the finite cores of Sec.~\ref{sec:S-core} ($r_c=L_M/2$ and $L_M$, both cones). For $r_c=L_M$ the core boundary lies where the texture is fully on, and a sheared velocity tensor could in principle let current through the boundary condition; switching the texture on only outside $r_c$ instead changes the Hall angles by at most $0.4^\circ$ and $|c|$ by at most $1.3\%$.
\item For the texture alone, $k\sigma_\parallel\propto(k/q)^2$ at small $k/q$, as expected for a Born term. The coefficient is $9.1$--$9.4$ at $2^\circ$.
\item A general implementation, which builds the matrices on an angular grid at every radius, agrees with the separable one to $10^{-13}$.
\item The results are converged in the number of channels: $M=18$ and $20$ agree to $0.1^\circ$.
\end{itemize}

\emph{Sensitivity to the inner cutoff.} Changing the switch-on radius by a factor of two either way changes the Hall angle:
\begin{itemize}
\item at $2^\circ$, $k/q=0.1$: $20.5^\circ$--$21.1^\circ$ around $20.7^\circ$;
\item at $1.8^\circ$, $k/q=0.1$: $19.1^\circ$--$20.0^\circ$ around $19.5^\circ$;
\item at $2^\circ$, $k/q=0.3$: $13.2^\circ$--$19.0^\circ$;
\item at $1.8^\circ$, $k/q=0.3$: $8.5^\circ$--$17.2^\circ$.
\end{itemize}
Results at $k/q\gtrsim0.2$ therefore depend on the core, as indicated in Fig.~\ref{fig:hall}(a). Table~\ref{tab:S-texture} lists the values plotted there.

\begin{table}[h]
\caption{Hall angle $\arctan(\sigma_\perp/\sigma_\parallel)$ (degrees) of one dislocation on the flux-carrying cone, twist and heterostrain texture included, point core at $kr_c=10^{-5}$. The column $k/q=0$ is the value at this core radius; the limit $kr_c\to0$ is approached only slowly and is $23.2^\circ$ at $2^\circ$ (Sec.~\ref{sec:S-phases}).}
\label{tab:S-texture}
\begin{ruledtabular}
\begin{tabular}{cccccc}
$\theta$ & $k/q=0$ & $0.05$ & $0.10$ & $0.20$ & $0.30$\\ \hline
$2.4^\circ$ & 22.6 & 22.5 & 22.1 & 21.1 & 20.1\\
$2.2^\circ$ & 22.4 & 22.1 & 21.5 & 20.2 & 18.7\\
$2.0^\circ$ & 21.9 & 21.5 & 20.7 & 18.7 & 16.6\\
$1.8^\circ$ & 21.1 & 20.6 & 19.5 & 16.5 & 13.7\\
$1.6^\circ$ & 19.7 & 18.8 & 17.4 & 13.2 & 10.3\\
\end{tabular}
\end{ruledtabular}
\end{table}

\subsection{Current patterns and the Hall angle of the pattern}
\label{sec:S-current-flux-removed}Here we compute the current pattern around one dislocation, the flower of Fig.~\ref{fig:flow}, and separate the part fixed by symmetry from the part that is not.
\emph{The current pattern.} A uniform current $j_0$ along the direction $\varphi_d$ is carried by states at the Fermi surface whose incidence directions $\alpha$ are weighted by $\cos(\alpha-\varphi_d)$. We define the current in the presence of the dislocation as $\mathbf j=\langle\cos(\alpha-\varphi_d)\,\mathbf j_\alpha\rangle_\alpha$, with $\mathbf j_\alpha$ the current density of the scattering state incident along $\alpha$. The disturbance is $\delta\mathbf j=\mathbf j-\mathbf j_0$, shown in Fig.~\ref{fig:flow}.

\emph{The response tensor.} At large distance $\delta\mathbf j$ is dipolar, with a dipole $\mathbf p=\mathsf T\,\mathbf j_0$ that is exactly linear in the drive (checked to $10^{-14}$). We split $\mathsf T$ into three parts:
\begin{itemize}
\item an isotropic drag part, $T_{\rm drag}\openone $;
\item an antisymmetric Hall part, $T_{\rm Hall}\,\epsilon$;
\item a symmetric traceless shape part, which reflects the anisotropy of the defect.
\end{itemize}
The Hall angle of the pattern is $\theta_H=\arctan(T_{\rm Hall}/|T_{\rm drag}|)$, with $\epsilon\mathbf j_0=\hat{\mathbf z}\times\mathbf j_0$; it is negative when the extra current is turned clockwise, to the right of the drive. At $2^\circ$ it is $-19.6^\circ$ for one valley on the flux cone, against $\arctan(\sigma_\perp/\sigma_\parallel)=21.9^\circ$ (the opposite signs are only a difference of convention: $\sigma_\perp>0$ is defined as deflection in the sense of the flux, which on this cone is to the right; $T_{\rm drag}=-0.86$, $T_{\rm Hall}=-0.30$ describe the same deflection) from the cross sections.

\emph{Drive direction in Fig.~\ref{fig:flow}.} Because of the shape part, the direction of the net extra current depends on the direction of the drive relative to the Burgers vector. Figure~\ref{fig:flow} shows the total current of both cones with equal populations, $\delta\mathbf j=(\delta\mathbf j^F+\delta\mathbf j^O)/2$, for a drive along an eigen-axis of the symmetric part of the total $\mathsf T$ ($\varphi_d=118.7^\circ$ in the frame where $\mathbf b=\mathbf a_1$ points along $30^\circ$). There the unpolarized net extra current is antiparallel to the drive (to $0.1^\circ$), and the two valleys tilt it by $+18.7^\circ$ and $-18.2^\circ$; the Hall angle of the total tensor is $-17.5^\circ$. For the flux cone alone ($\varphi_d=116.5^\circ$) the tilts are $+22^\circ$ and $-21^\circ$. The figure is rotated so that the current points up.

\emph{The flux removed.} Figure~\ref{fig:flow}(b,c) repeats the calculation with $\Phi=0$ and all smooth fields kept.
Enclosing no flux does not forbid a field to skew. Skew scattering needs two ingredients: broken time reversal and an
interference beyond the Born approximation, since the first Born amplitude is symmetric. Within one linearized cone the
scalar dipole and the texture preserve the effective time reversal $\sigma_y\mathcal K$ of the Dirac equation and cannot
skew by themselves; the gauge field breaks it, but because it encloses no flux its own skew is very weak. The leading
transverse cross section without the flux therefore comes from the interference of the gauge field with the dipole. It
is scale free, like the flux term, but an order of magnitude smaller: at $2^\circ$ the Hall angle of the flux cone is
$-1.7^\circ$ without the flux, against $+26.5^\circ$ for the flux alone (with the point core used here, $\gamma=\pi/2$ at
$kr_c=10^{-5}$; the bare tube gives $30^\circ$, but the critical channel approaches it only as $(kr_c)^{1/3}$), and the other cone, which has no flux, has
$+3.3^\circ$ (low density, without the texture; with the texture at $k/q=0.1$ it is $1.4^\circ$, and at the limit of Fig.~\ref{fig:main-switch} with the bias-induced terms $3.4^\circ$: a few degrees in all cases, set by the smooth fields). The dipole alone gives exactly zero, as the symmetry requires.

The local pattern nevertheless differs strongly between the valleys [Fig.~\ref{fig:flow}(b,c)]. This valley-odd part
sits in the symmetric part of the window tensor $\mathsf T$, which is a local quantity, not the force on the defect, and is
not constrained by reciprocity. Removing the gauge field as well, so that only the time-reversal-even dipole and texture
remain, makes the two valleys identical, as it must. Rotating the drive, the tilt of the net extra current swings by about
$\pm27^\circ$ without the flux, through the symmetric, anisotropic part of the response, and averages to only about $1^\circ$,
because the weak skews of the two cones partly cancel; with the flux it averages to about $\pm19.5^\circ$ in the two valleys
[Fig.~\ref{fig:flow}(f), computed from the far-field momentum transfer at $k/q\to0$]. The drive-averaged tilt thus isolates
the skew, and the skew is dominated by the flux.

\emph{Texture and convergence of the maps.} The maps of Figs.~\ref{fig:flow} and~\ref{fig:hall} include the texture at $k/q=0.1$. The current operator then carries the local velocity tensor, $j_b=\xi\sum_aV_{ab}\,\psi^\dagger\sigma_a\psi$; with it the net radial current through every circle vanishes to $10^{-8}$. With $M=18$ channels the maps are accurate for $kr\lesssim14$: in the window $kr=6$--$12$ the tensor agrees with the $M=36$ result to $0.01^\circ$. With the texture, the Hall angle of the pattern at $2^\circ$ is $19.6^\circ$, $19.0^\circ$, $17.9^\circ$ and $16.8^\circ$ at $k/q=0$, $0.1$, $0.2$ and $0.3$, consistent with the cross sections of Table~\ref{tab:S-texture}. The figures were checked against converged settings ($M\gtrsim2.5\,X_c$): the maps and the tilt of Fig.~\ref{fig:flow}
and the stray fields of Fig.~\ref{fig:hall} change by less than $1\%$, and the rectified fields of Fig.~\ref{fig:diode}
by $2$--$4\%$; Fig.~\ref{fig:flow}(f) is computed at converged settings directly.

\emph{Figures~\ref{fig:main-flow} and~\ref{fig:main-switch} of the main text: carriers and field.} $2^\circ$, twist texture included, fixed total
density $10^{10}\,$cm$^{-2}$ with both valleys and spins filled (eight pockets, $k_0/q=0.021$, $k_0$ the Fermi
wavenumber of each cone without field). An interlayer potential $U$, with the dislocated layer~1 at $+U/2$, shifts the
Dirac points of the two cones by $\pm E_D$. In the multishell model ($\alpha=0.308$, converged in the momentum cutoff)
$E_D=0.1175\,U$ at small $U$, by the Hellmann--Feynman theorem the layer-1 weight $0.6175$ minus $\tfrac12$; exact
diagonalization gives $E_D=2.0\,$meV at $|U|=17\,$meV. These numbers are for equal tunneling in the AA and AB regions. Lattice relaxation weakens the AA tunneling~\cite{NamKoshino2017}: for $w_0/w_1=0.8$ the layer-1 weight is $0.67$ and the
cone empties at $|U|\approx13\,$meV. The scalar phase, and with it the flux, does not change. At fixed density the field moves carriers between the cones,
$k_{1,2}=k_0(\sqrt{1-d^2}\pm d)$ with $d=E_D/\hbar v_*k_0$ ($\hbar v_*=0.387\,\hbar v_F$, $v_F=0.87\times10^6\,$m/s), and one
cone empties at $|U|\approx17\,$meV, an internal field of about $0.05\,$V/nm across the layers; the applied electric displacement
field is larger by the out-of-plane dielectric screening of the bilayer, $D/\varepsilon_0\approx0.13\,$V/nm for
$\varepsilon_\perp=2.5$~\cite{Slizovskiy2021}. The carriers moved between the cones, at most $5\times10^9\,$cm$^{-2}$, change this field by less than $1\%$. Beyond this point the emptied cone reopens as a hole pocket, so the limit of
one filled cone is reached at one value of the field, near which the wavelength of the emptying cone exceeds the distances
of the maps and density inhomogeneity matters. If only one valley were filled (polarization by occupation, four pockets),
the same limit would need a $\sqrt2$ times larger field. The maps of one valley are computed at this unpolarized
density: they are the response of that valley's carriers, as for a valley-selective drive that leaves the equilibrium
densities unchanged, not of a sample polarized by occupation.

\emph{The field also changes the scatterer.} The bias that empties one cone scales as $k_0$. The numbers in this and the next paragraph are
for $2\times10^{11}\,$cm$^{-2}$, where it is $78\,$meV; at the density of Fig.~\ref{fig:main-flow} the bias, and with it the terms linear in it, are $4.5$ times smaller. At $U\neq0$ the local rotation $\omega(\mathbf r)=-\mathbf b\cdot\hat{\mathbf
r}/2\pi r$ of the dislocated layer changes the local twist and with it the Dirac energy, $\delta U_{\rm
rot}=(\partial E_D/\partial\theta)_U\,\omega$. This term vanishes at $U=0$ (Sec.~\ref{sec:S-pseudoelectric}) and is linear in
$U$; at the limits $\partial E_D/\partial\theta=-1.01\,$eV/rad for the filled cone, for either sign of the field, i.e.\
$0.8\,$meV at $50\,$nm. We obtained it in two ways that agree: by varying the twist angle at fixed $U$, and by a uniform
rotation of layer~1 in the strained multishell model of Sec.~\ref{sec:S-fields}. It is a $1/r$ potential with harmonics
$m=\pm1$, like the dipole of the dilatation and of comparable strength ($0.087$ against $0.099$ in units of $\hbar v_*$), but
oriented along $\mathbf b$ rather than perpendicular to it. All results of Figs.~\ref{fig:main-flow} and~\ref{fig:main-switch} include it, and the
small change of the dilatation dipole with bias ($-1.5\%$ at the higher density). For a point core it raises the Hall angle of the flux cone at the
limit from $20.1^\circ$ to $21.5^\circ$ (before the two further terms below, which bring it to $21.1^\circ$) and lowers $|c|$ of the pristine layer's cone from $0.39$ to $0.23$.

\emph{Two further terms: the bias-induced gauge field and the tilt of the cone.} The field also changes the strain gauge
field. In the multishell model the bias adds to it a term $\mathbf A'=c'(u_{xx}-u_{yy},-2u_{xy})$, the zero-field
form rotated by $90^\circ$ in the space of shears. It is odd in $U$ and, at fixed $U$, opposite on the two cones. At the two limits both $U$ and the
filled cone change, so the filled cone has the same sign of $\mathbf A'$ in both, with $c'=0.216$ times the
zero-field coefficient of the dislocated layer's cone; on the pristine layer's cone, whose zero-field gauge field is
weak, it is the larger of the two. Second, a shear tilts the cone, $H_{\rm tilt}=\tfrac\hbar2\sum_b\{w_b,\Pi_b\}$, a term scalar in
the pseudospin with $(w_x+iw_y)/v_*=t_w[(u_{xx}-u_{yy})-2iu_{xy}]$; $t_w=34.3$ at zero field and $37.0\pm9.1i$ at the two
limits, the same on both cones, and comparable to the texture coefficients at $2^\circ$ (Table~\ref{tab:shear}); toward the
magic angle it grows more slowly than the shear texture ($t_w=65$ and $89$ at $1.6^\circ$ and $1.4^\circ$). We include both
terms in the solver, the tilt as a Hermitian first-order term (the $S$ matrix stays unitary to $10^{-9}$; omitting the
divergence part of the anticommutator violates unitarity by $5$--$8\%$, so the check is sensitive). The table below, at $10^{10}\,$cm$^{-2}$,
includes both. They change the Hall angles at the limits by at most $1.5^\circ$. All curves and maps of Figs.~\ref{fig:main-flow} and~\ref{fig:main-switch}
include both; in the maps the current is $j_b=\xi\sum_aV_{ab}\,\psi^\dagger\sigma_a\psi+w_b\,\psi^\dagger\psi$, with which the net radial current through
every circle vanishes to $10^{-8}$ (without it, to only $10^{-4}$--$10^{-3}$). The $S$ matrices with the tilt also obey the Onsager
relation between the valleys, $M^-=M^{+T}$, to $10^{-4}$ at converged settings ($M\gtrsim2.5\,X_c$), with the tilt reversed in
the other valley as time reversal requires; with the wrong sign it is violated by $7$--$12\%$. The core is a point core ($\gamma=\pi/2$). Each cone is taken at its own $k_i$, with $c=k\sigma_\parallel+ik\sigma_\perp$; cone $i$ carries a share of the
current $\propto k_i$ by carriers of momentum $\hbar k_i$ with cross section $c_i/k_i$, so the momentum taken per unit current is
$\propto\sum_ik_ic_i/\sum_ik_i$. Its argument is the Hall deflection of Fig.~\ref{fig:main-switch}(a); its real part, the part that does work, is the
resistance of the defect in Fig.~\ref{fig:main-switch}(b), relative to its value at zero displacement field. Hall angles for valley $K$, sign of the flux positive:
\begin{center}
\begin{tabular}{lcccc}
\hline
core & pristine layer's cone only & no field & dislocated layer's cone only & resistance ratio\\
\hline
point & $+3.4^\circ$ & $+20.3^\circ$ & $+21.8^\circ$ & $10.7$\\
point, flux removed & $+3.4^\circ$ & $+0.2^\circ$ & $-0.3^\circ$ & $6.6$\\
weak point defect in layer~1 & $0$ & $0$ & $0$ & $2.5$\\
lattice core at $2^\circ$, average & $+2.7^\circ$ & $+12.6^\circ$ & $+21.1^\circ$ & $9.3$\\
\quad single positions & $1.5^\circ$ to $3.5^\circ$ & $2^\circ$ to $20^\circ$ & $10^\circ$ to $32^\circ$ & $7.5$--$11.4$\\
\hline
\end{tabular}
\end{center}
(resistance ratio: dislocated layer's cone only over pristine layer's cone only; lattice core: Sec.~\ref{sec:S-lattice}, without texture and tilt, no-field entry at $9\times10^9\,$cm$^{-2}$). With the carriers in the dislocated layer's cone the deflection is made by the flux: removing it, with the same smooth fields and core,
leaves $-0.3^\circ$. The point core somewhat overestimates the resistance ratio, which for the lattice core is $9.3$. This ratio is less specific than the angle: without the flux it is still $6.6$, because the strain gauge field is about five times stronger on the dislocated
layer's cone: without tunneling it acts on that cone only, and tunneling adds a small correction of opposite sign on the two cones (Table~\ref{tab:four-sector-fields}; in the
first-star formula $C_{++}=1.08$ and $C_{+-}=-0.08$ at $2^\circ$, in the multishell model $1.22$ and $-0.22$). The pseudo-electric potential has the same magnitude on both. Figure~\ref{fig:main-switch}(b) thus shows that the dislocation couples to one cone; the evidence for the flux is the Hall angle in (a). The weak point defect in layer~1 couples to the cones with their layer-1 weights (Born approximation,
$c_i\propto w_i^2k_i^2$, with $w_i$ computed at each $U$); at the limits its resistance differs by a factor $2.5$. For the lattice core
without field the momentum relaxation of the two cones differs by a factor of about $6$ at this density, against $10$ for a point core, and by a factor of about $2$ at
$2\times10^{11}\,$cm$^{-2}$ (Sec.~\ref{sec:S-lattice}): the contrast between the cones is a low-density property. The ordinary charged impurity (below) has the same $c$ on both cones, so neither its
deflection nor its resistance depends on the field.

\emph{Conditions at $10^{10}\,$cm$^{-2}$.} Without field each of the eight pockets holds $1.3\times10^9\,$cm$^{-2}$, with $E_F-E_D=2.8\,$meV; with one cone empty
the four filled pockets hold $2.5\times10^9\,$cm$^{-2}$ each, with $3.9\,$meV and a Fermi wavelength of $350\,$nm. A cone is empty only at one value of the field: beyond it the cone fills with carriers of the opposite sign. Temperature
and inhomogeneity therefore round the limits. Holes are deflected opposite to electrons. The states at $-E$ are $\sigma_z\psi(E;-U,-\gamma)$, and at negative energy the current is opposite to $\mathbf k$, so incoming and
outgoing waves exchange roles and $\sigma_\perp$ changes sign, while $\sigma_\parallel$ does not. (Reversing the dipole has no effect on the average over directions, because the rotation by $\pi$ about the core
reverses it as well.) A direct solution at negative energy, with all fields, gives for the cone with flux
$c=2.46-1.11i$ for holes against $2.54+1.01i$ for electrons at the same momentum, $k/q=0.006$, i.e.\ $-24.3^\circ$ against $+21.7^\circ$, and for the other cone $0.250-0.011i$ against $0.2417+0.0125i$, $-2.6^\circ$ against $+2.95^\circ$; without the flux both angles of the former stay below $0.5^\circ$. The table below uses these hole values and, for electrons, the values without field at $10^{10}\,$cm$^{-2}$, $2.53+1.01i$ and $0.240+0.013i$, all taken independent of $k$ and of the field (hence $3.2^\circ$ instead of $3.4^\circ$ at $T=0$). At fixed total density,
\begin{center}
\begin{tabular}{lccc}
\hline
 & pristine layer's cone only & dislocated layer's cone only & resistance ratio\\
\hline
$T=0$ & $3.2^\circ$ & $21.8^\circ$ & $10.5$\\
$T=1\,$K & $2.0^\circ$ & $21.7^\circ$ & $8.0$\\
$T=4\,$K & $-0.5^\circ$ & $21.6^\circ$ & $4.7$\\
$T=0.3\,$K, density fluctuations $10\%$ & $1.4^\circ$ & $21.7^\circ$ & $7.6$\\
$T=0.3\,$K, density fluctuations $30\%$ & $-1.7^\circ$ & $21.6^\circ$ & $5.2$\\
\hline
\end{tabular}
\end{center}
On average both limits of the deflection are robust: in the pristine-layer limit the electrons and the holes left in the cone with flux deflect oppositely and nearly cancel. For thermal carriers this
cancellation is local. For static density fluctuations it holds only on average, over density puddles smaller than the current pattern or over many dislocations: a single dislocation inside a larger puddle sees only
electrons or only holes in the cone with flux, and a local density $30\%$ above or below the mean then gives a deflection of about $+14^\circ$ or $-15^\circ$ in this limit. The resistance is
less robust, because electrons and holes add in it: the ratio falls to about half at $4\,$K or at density fluctuations of $30\%$. Beyond the pristine-layer limit the cone with flux fills with holes and the deflection
changes sign: with the field $20\%$ and $50\%$ beyond the limit it is $-15^\circ$ and $-19^\circ$, against $+1.5^\circ$ and $+1^\circ$ without the flux. On the other side it stays at $21^\circ$. For a point core this reversal comes from the
flux. For the lattice core the hole side has not been computed, so we do not count the reversal as a signature of the flux.
The estimates of this paragraph leave out the conversion between the cones, which reopens once both have carriers.

Strain has to be homogeneous as well. A relative dilatation $\epsilon$ of the layers shifts the two cones by $\pm\lambda_d\epsilon$, $\lambda_d=1.32\,$eV (Sec.~\ref{sec:S-pseudoelectric}), as the displacement field does. A uniform $\epsilon$ only moves the zero of the field;
$\epsilon=0.15\%$ is equivalent to the field that empties one cone, and a variation of $0.015\%$ over the map changes the density of the filled cone by $10\%$. A variation of the twist angle by $0.05^\circ$ shifts the Dirac points by a similar energy at the limits, but it also changes the velocity: at fixed chemical potential $\delta n/n=-2\,\delta E_D/(\mu-E_D)-2\,\delta v_*/v_*$, and the two terms are of comparable size.
A mean free path of $1\,\mu$m corresponds to a mobility of
$9\times10^5\,$cm$^2$/Vs. A current of $1\,\mu$A/$\mu$m would mean a drift velocity of $0.19\,v_*$; linear response needs about $0.1\,\mu$A/$\mu$m
($2\%$ of $v_*$), for which the peak stray field is about $35\,$nT if one valley carries the whole current, the valley populations are those of equilibrium and only the cone with flux is filled. At the same drift velocity the field at $2\times10^{11}\,$cm$^{-2}$ is about ten times larger: per unit
current the signal grows toward low density, but the usable current falls faster.

\emph{Screening.} When the two cones have equal densities of states, as without field, the scalar potential, opposite on them, induces no net charge at linear order; the field makes the densities of states unequal, and with one cone empty the cancellation
is lost and the potential is screened. We multiplied it by $z=1$, $0.5$, $0.25$ (point core, $10^{10}\,$cm$^{-2}$). The Hall angle of the flux cone goes from $21.8^\circ$ to $22.4^\circ$ and
$22.5^\circ$; without the flux it stays at $2^\circ$ or below. The drag of the pristine layer's cone falls from $0.24$ to $0.10$ and $0.07$. Screening thus leaves the deflection
unchanged and increases the contrast between the cones.

\emph{Maps.} Figure~\ref{fig:main-flow} shows the two limits in which one cone is empty, the other at $\sqrt2\,k_0$ ($k/q=0.030$), averaged
over twelve directions of the current, each rotated into the frame of the current; the arrows give the net extra current
over an annulus $268.3$--$670.8\,$nm ($kr\approx5$--$12$). For one direction the pattern contains, besides the Hall part, an
anisotropic part that can differ between the valleys through the pseudomagnetic field. The angle depends on the annulus, because the pattern contains
oscillations $\propto\cos2kr$: an annulus narrower than their period, $\pi$ in $kr$, gives $11^\circ$ to $28^\circ$ for the cone with flux. An annulus one period wide
($\pi/k\approx180\,$nm) already gives $18^\circ$ to $20^\circ$, and $2^\circ$ to $4^\circ$ for the other cone, wherever it is placed at $kr\ge4$. The average over directions equals the two-drive
estimate an experiment can use: with $T_{ij}$ the annulus-integrated extra current along $i$ for a drive along $j$, for two fixed orthogonal axes,
$H=(T_{yx}-T_{xy})/2$ and $D=-(T_{xx}+T_{yy})/2$, the angle is
\[
\theta_{\rm map}=\arctan\Big(-\frac{H_{\rm odd}}{D_{\rm even}}\Big),\qquad H_{\rm odd}=\frac{H(K)-H(K')}2,\qquad D_{\rm even}=\frac{D(K)+D(K')}2 .
\]
The minus sign makes the angle positive for a deflection in the sense of the flux, to the right of the current in valley $K$, as in Fig.~\ref{fig:main-switch}. This angle, taken at a finite distance, is an estimate of the
scattering angle $\arctan(\sigma_\perp/\sigma_\parallel)$ and not the same quantity. Integrated on a polar grid over the annulus
$kr=6$--$12$ it is $20.0^\circ$ for the dislocated and $2.6^\circ$ for the pristine layer's cone, against $21.8^\circ$ and $3.4^\circ$ from
the cross sections; over the annulus of the arrows in Fig.~\ref{fig:main-flow} it is $17.2^\circ$ and $1.5^\circ$. The stray fields peak at about $350$ and $90\,$nT per $\mu$A/$\mu$m for the dislocated and the pristine layer's cone; the
valley-odd part peaks at $260\,$nT in the dislocated layer's cone. With both valleys driven equally only the valley-even part remains; it peaks at $90\,$nT in the pristine and $170\,$nT in the dislocated layer's cone. The map for both valleys is the mean of the current vectors of the two valleys. The pattern extends over several $1/k\approx56\,$nm, so the far-field
picture requires a mean free path longer than a few hundred nanometres; this is the price of the low density. At finite bias the two cones have unequal densities of states, so the corner-odd
potentials, the dipole and $\delta U_{\rm rot}$, are no longer exactly unscreened (Sec.~\ref{sec:S-pseudoelectric}). At the
limits only the filled cone screens, with $q_{\rm TF}/k=g\,e^2/(4\pi\varepsilon_0\varepsilon\hbar v_*)\approx6.5$ ($g=4$,
$\varepsilon=4$), which leaves a fraction $0.13$--$0.24$ of these $1/r$ potentials at the momentum transfers $k$ to $2k$
that dominate the scattering. At $2\times10^{11}\,$cm$^{-2}$, scaling them by these factors changes the Hall angle of the flux cone
by less than $0.6^\circ$, but turns the small skew of the pristine layer's cone for a point core from $+2.4^\circ$
to $-1^\circ$ to $-2^\circ$: its sign is not determined, only its smallness, which raises the resistance ratio of the point
core from $10$ to $14$--$16$ at that density. The flux is unaffected.

A share $\propto k_i^2$
(scattering time $\propto k$) changes these curves only near the limits. The ordinary impurity is an isotropic potential
$U=u_0\,\hbar v_*/r$ with $u_0=0.45$, cut off like the dislocation fields, with no flux and no other field; its strength is chosen to give
a backflow comparable to that of the dislocation. Its Hall deflection vanishes and its maps are the same in both valleys to
numerical precision, as the time reversal of one cone requires; being the same on both cones, its resistance does not depend on the displacement field.

\subsection{Stray field}
\label{sec:S-strayfield}
Here we compute the stray magnetic field of the current pattern, Fig.~\ref{fig:hall}(b,c).
\emph{The stream function.} The disturbance is divergence free, so it can be written as $\delta\mathbf j=\boldsymbol\nabla\times(\psi\hat{\mathbf z})$. The stream function is
\[
\psi(r,\varphi)=\int_0^\varphi r\,\delta j_r\,d\varphi'\;-\;\Big\langle\int_0^\varphi r\,\delta j_r\,d\varphi'\Big\rangle_\varphi\;-\;\int^{r}\langle\delta j_\varphi\rangle_\varphi\,dr'.
\]
The last term is the circulating part of the current: $\langle\delta j_\varphi\rangle$ is not fixed by $\delta j_r$, falls as $1/r$, and is $10$--$45\%$ of the rms current. It is odd in the drive, so it belongs to the linear response, and it is the same for both valleys.
It acts as a sheet magnetization. It comes from the smooth fields, not from the flux: for the flux alone the azimuthal current is only the oscillating interference term of Sec.~\ref{sec:S-kinetic}, whose average over a period is $0.8\%$ of the radial flow, whereas with all fields its period average stays at about $17\%$ of the radial flow from $kr=10$ to $40$. The $1/r$ fields keep turning the outgoing flow over their whole range, so the circulation persists as far as they do; the statement of Sec.~\ref{sec:S-kinetic} that the far field is radial holds outside the field region. Because the circulation falls only as $1/r$, the total moment it carries grows as the square of the length over which it survives, here the mean free path $\ell$: the far field and the total moment depend on $\ell$, the field $20\,$nm above the defect does not (below).

\emph{Long-distance continuation.} The ballistic disturbance decays as $1/r$, so $\psi$ does not decay. Beyond the computed region ($r_0=14/k=236\,$nm for $k=0.06\,$nm$^{-1}$) we continue it as $\psi(r_0,\varphi)\,e^{-(r-r_0)/\ell}$, with $\ell=250\,$nm. This represents the relaxation of the ballistic disturbance into the diffusive background on the mean free path, and it conserves current by construction.

\emph{The field.} The field at height $z$ is $B_z(\mathbf q)=\frac{\mu_0}2|\mathbf q|e^{-|\mathbf q|z}\psi(\mathbf q)$. For a sheet current of $1\,$A/m at $z=20\,$nm, $2^\circ$ and $k/q=0.1$ ($k=0.06\,$nm$^{-1}$), the pattern of the total current peaks at $154\,$nT per A/m for valley $+$ and $138$ for valley $-$; because of the circulating part the pattern is lopsided, with a minimum of about $-80\,$nT per A/m. The axis through its maximum and minimum is at $21^\circ$ for valley $+$ and $-24^\circ$ for valley $-$, a rotation of $45^\circ$ (Fig.~\ref{fig:hall}b,c). For the flux cone alone the values are $250\,$nT per A/m and $50^\circ$. With
the flux removed the peak is $89\,$nT per A/m and the axis rotates by $46^\circ$: the rotation of the stray-field pattern
comes from the pseudomagnetic field, while the flux raises the field by a factor of about $1.7$. The valley-odd part of the field ($\approx50\,$nT per A/m) does not depend on the circulating part. Continuing the $1/r$ circulation beyond $r_0$ up to $\ell$ changes the field by $3\%$. The values depend on how the pattern is completed: omitting the circulating part lowers the peak field by about $30\%$ and the field without the flux by a factor of two. The peak field grows at lower density, since the pattern scales with $1/k$.

\subsection{Dislocations in layer 2}
Here we check that a dislocation in layer~2 threads the flux through the other cone.
\emph{Method.} To check the assignment of the core flux to one cone, we repeat the Wilson-loop calculation of Sec.~\ref{sec:S-core-flux} with the dislocation in layer~2. A shift $\mathbf d$ of layer~2 multiplies the tunneling matrices by $e^{-i\mathbf K_j\cdot\mathbf d}$, and the sewing phase $e^{i\mathbf K\cdot\mathbf b}$ acts on layer~2.

\emph{Results.}
\begin{itemize}
\item A layer-2 dislocation threads $\pm\Phi_0/3$ only through the cone inherited from layer~2: $K'_M$ in graphene valley $K$ and $K_M$ in valley $K'$. For a layer-1 dislocation the two corners are exchanged. $\mathbf b=\mathbf a_1$ and $\mathbf a_2$ give opposite signs, and $\mathbf a_1+\mathbf a_2$ gives zero flux.
\item With dislocations in both layers, each cone carries the flux of its own layer.
\end{itemize}
\emph{Accuracy.} The values are exact to $10^{-4}$ at $\alpha=0.2$ and $0.4$, provided the momentum truncation is centred on the corner being tested; an off-centre truncation gives errors up to $0.03$.

\subsection{Onsager relations: what is the Hall response}
\label{sec:S-onsager}
In this subsection we derive the Onsager relation between the valleys. It makes the Hall response exactly opposite in the two valleys and the anisotropic resistance equal in both, so the vanishing of the net Hall current without valley polarization is a symmetry statement, not an accident of the model.
For a drift of the incoming electrons along $\hat{\mathbf e}$ the mean change of the electron momentum is $F_i=M_{ij}e_j$ (the defect absorbs $-F_i$), with
$M_{ij}=\int\!d\alpha\,d\varphi\,W(\varphi\leftarrow\alpha)(\hat k_\varphi-\hat k_\alpha)_i\hat k_{\alpha,j}$ and $W$ the
scattering kernel. Time reversal maps valley $\eta$ onto $-\eta$, so
$W^{(-\eta)}(\varphi\leftarrow\alpha)=W^{(\eta)}(\alpha+\pi\leftarrow\varphi+\pi)$. Substituting and using unitarity,
$\int d\varphi\,W(\varphi\leftarrow\alpha)=\int d\varphi\,W(\alpha\leftarrow\varphi)$, gives
\[
M^{(-\eta)}=\big(M^{(\eta)}\big)^{\rm T}.
\]
This holds valley by valley when the defect does not scatter electrons between the valleys. With such scattering, time reversal maps the
process $\eta\to\eta'$ onto $-\eta'\to-\eta$, and only the sum over all channels is constrained: with both valleys driven equally the total $M$ is
symmetric, so the net charge Hall response still vanishes, whereas equal resistances of the two valleys taken separately no longer follow. Without intervalley scattering,
writing $M=S+a\,\epsilon$ with $S$ symmetric and $\epsilon$ the antisymmetric unit tensor: the trace and $S$ are the same in
the two valleys, and $a$ reverses. The traceless part of $S$ gives a transverse response $\propto\sin2(\phi_E-\phi_0)$, an
anisotropic resistance oriented by the Burgers vector; it is valley even, survives without valley polarization and averages
to zero over drive directions. Only $a$ is a Hall response. It is valley odd, and within one valley it requires the
antiunitary symmetry of a single cone to be broken: by the flux, by the boundary condition of a finite core
(Sec.~\ref{sec:S-core}), or by the pseudomagnetic field. The last contributes only beyond the eikonal limit, in which the net
deflection is proportional to $\int B\,d^2r=0$. Throughout, the Hall angle is $\arctan[a/(\tfrac12{\rm tr}M)]$, obtained from
$\sigma_\perp/\sigma_\parallel$ or from averages over drive directions; a deflection measured for one drive direction
contains $S$ as well. These relations constrain the net response of the defect, not the local current pattern (whose
valley-odd rotation, Fig.~\ref{fig:flow}, is allowed), and not the second-order response.

\emph{Numerical check.} Solving the other valley directly from its own Hamiltonian (rather than by the time-reversal
construction) reproduces the current maps to $3\times10^{-3}$. In $M$, the antisymmetric part reverses between the valleys
to $2$--$8\%$ and the traces agree. Without the smooth gauge field (flux, dipole, texture)
$M^{(-)}=M^{(+){\rm T}}$ holds to $10^{-3}$ or better. With it, the relation holds as well, but only once the number of
angular-momentum channels is large enough. The $1/r$ fields scatter at every impact parameter up to the radius $R_c$ at
which they are switched off, so the channels must reach $|m|\gtrsim2.5\,X_c$, $X_c=kR_c$; with $|m|\le16$ at $X_c=10$ the anisotropic
part of $M$ violates the relation by $16\%$, with $|m|\le30$ and $|m|\le55$ at $X_c=10$ and $20$ the violation is below
$10^{-4}$ (with the core and all fields: $10^{-8}$ to $10^{-10}$). The variation of $\sigma_{\rm tr}$ with the direction of incidence converges as $1/X_c$; with the gauge field the
asymmetry between opposite directions of Fig.~\ref{fig:diode}(a) grows from $2.2$ (no flux) to $2.7$ (with flux), at a mean
$k\sigma_{\rm tr}=2.5$.

\emph{Gapped cones.} These statements about one cone assume that it is gapless. In the valley-polarized states known in TBG, which are
orbital magnets, $C_2\mathcal T$ is broken by alignment with hBN or spontaneously~\cite{Tseng2022} and the cones are gapped. A mass term is odd under
$\sigma_y\mathcal K$, so a gapped cone has no time reversal of its own: an ordinary impurity then skews the current as well, oppositely in the two valleys, and
the tilt of the pattern alone no longer singles out a dislocation.

\emph{Which source can produce which effect.} Two symmetries of the single-cone effective theory decide this, independently of
magnitudes. The first is the effective time reversal $\sigma_y\mathcal K$, whose breaking is needed for any valley-odd effect.
The second is the rotation by $\pi$ about the defect (in-plane inversion), whose breaking is needed for any difference between
opposite directions. This rotation acts on the envelope spinor within a fixed cone, whereas the crystalline $C_2$ exchanges
the two graphene valleys. The flux breaks the
first and keeps the second; the pseudomagnetic field, which has only even harmonics ($m=2,4$), does the same; the
pseudo-electric dipole (harmonics $m=\pm1$ only) and the texture, both polar, keep the first and break the second. The tilt of
the cones and the bias-induced gauge field $\mathbf A'$ (Sec.~\ref{sec:S-scattering}) belong with the pseudomagnetic field:
the tilt is odd in the momentum and so breaks $\sigma_y\mathcal K$, and both are built from the shears, whose harmonics are
odd, so they keep the rotation by $\pi$. Numerically, the $S$ matrix with the tilt alone couples only channels of equal parity
(to $10^{-9}$, against order one for the dipole and the texture), and the tilt alone gives no measurable skew. Rotation symmetry as a whole is
broken by all smooth fields but not by the flux. Hence (Table~\ref{tab:S-sources}):
\begin{table}[h]
\caption{Which part of the dislocation can produce which feature of the response, by symmetry.}
\label{tab:S-sources}
\begin{tabular}{p{0.36\textwidth}p{0.23\textwidth}p{0.33\textwidth}}
\hline\hline
effect & needs & produced by\\
\hline
Hall tilt of fixed sign (valley odd) & $\sigma_y\mathcal K$ broken & flux; core; pseudomagnetic field and tilt only weakly\\
anisotropic resistance, swing of the tilt (valley even) & rotation symmetry broken & smooth fields, not the flux\\
valley-dependent shape of the local pattern & $\sigma_y\mathcal K$ and rotation broken & pseudomagnetic field, tilt\\
rectification, valley-even part & rotation by $\pi$ broken & dipole, texture\\
rectification, valley-odd part & both & (flux or pseudomagnetic field) $\times$ (dipole or texture)\\
\hline\hline
\end{tabular}
\end{table}

\subsection{SU(2) holonomy, forward--backward asymmetry and rectification}
\label{sec:S-rectification}
In this subsection we show how the polar fields break inversion and make the defect rectify current, and which part of it needs the time reversal of one cone to be broken.

The symmetry involved is inversion about the defect, which the polar fields break: the texture follows the Burgers vector, $\omega\propto\mathbf b\cdot\hat{\mathbf r}$, and the dipole of the pseudo-electric potential is perpendicular to it. Breaking inversion does not allow skew, but it allows the defect to scatter electrons
moving in opposite directions differently. Time reversal does not forbid this: it relates each scattering event to the same event run
backwards, not to one with the electron arriving from the opposite side. A defect without inversion symmetry can therefore rectify an ac current,
acting as a geometric ratchet.
\begin{figure*}[t]
\centering
\includegraphics[width=\textwidth]{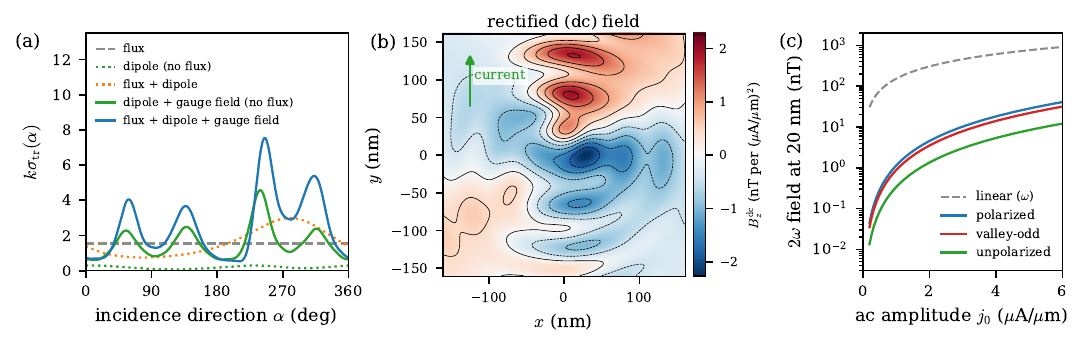}
\caption{Rectification by a single dislocation ($2^\circ$, point-like core; an illustration of the symmetry argument, not a prediction for a real core).
(a) Transport cross section of the flux cone versus the direction of the incident electrons, Burgers vector at $\alpha=30^\circ$ as in Fig.~\ref{fig:tbg_dislocation_schematic}
($k/q\to0$, point-like core). The flux alone gives an isotropic cross section. The pseudo-electric dipole, even under time
reversal, already scatters electrons moving in opposite directions differently without any flux (dotted green); the gauge
field adds a strong anisotropy (solid green), and with the flux the asymmetry between opposite directions grows (blue).
(b) Rectified (dc) stray field $20\,$nm above the sample for a dc current, computed from the second-order extra current of
both cones in a valley-polarized state ($k/q=0.1$, twist texture included, background scattering time $\tau\propto k$),
per $(\mu$A/$\mu$m$)^2$; green arrow: current; the Burgers vector points to the right ($+x$).
(c) Amplitude of the second-harmonic field against the amplitude $j_0$ of an ac current, for a valley-polarized state, its
valley-odd part, and an unpolarized state, compared with the linear field.}
\label{fig:diode}
\end{figure*}

\emph{SU(2) part and the dipole.} By $C_3$ the projected momentum is traceless and
in-plane in the pseudospin, $P_b=\sum_{c=x,y}Q_{bc}\,\sigma_c$; symmetry alone does not fix the orientation of $Q$. The SU(2)
factor of Eq.~\eqref{eq:S3-wilson} therefore rotates the doublet with eigenphases $\pm\gamma$,
$\gamma=|Q^{\rm T}\mathbf b_M|$.

\emph{Single-band holonomy.} At $k\neq0$ the upper-band state is separated from the
lower band by $2\hbar v_*k$. In the far field the local Hamiltonian changes on the scale
$r$, so interband mixing is suppressed by $1/(kr)$, and the state is transported within
its band. Its holonomy is then $\exp(-i\oint\langle u_{\mathbf k}|\mathbf P|u_{\mathbf k}\rangle\cdot d\mathbf s)
=\exp[-i\gamma_{\mathbf k}\cos(\alpha-\alpha_0)]$, the exponential of the band-projected generator,
not $\langle u_{\mathbf k}|e^{-i\gamma\boldsymbol\sigma\cdot\mathbf n}|u_{\mathbf k}\rangle=\cos\gamma-i\sin\gamma\cos(\alpha-\alpha_0)$,
which applies only at the degenerate point. Because a translation leaves
$\langle u_{\mathbf k}|\hat{\mathbf p}|u_{\mathbf k}\rangle$ unchanged, the single-band holonomy is also
independent of the path, unlike the doublet rotation. The numerical Wilson loop of a
single band state at fixed $\mathbf k$, evaluated directly from the eigenvectors, is a pure
phase. After the core phase $\eta\mathbf K\cdot\mathbf b$ of the closing factor is subtracted, the continuous phase has zero angular mean. Its angular dependence is mainly a first harmonic, of amplitude
$0.170$--$0.196\times2\pi$ for $E_F=0.02$--$0.1\,\hbar v_Fq$ at $2^\circ$ ($\gamma=0.169\times2\pi$ at the
Dirac point). Threefold covariance of the projected offset allows the harmonics $1,2,4,5,\dots$ of its
projection on $\mathbf b_M$; trigonal warping of the contour gives a second harmonic of
$0.0095$--$0.057\times2\pi$ over the same range, and the third vanishes by symmetry ($<10^{-15}$). The cosine form
above therefore holds in the linear Dirac limit; only the zero mean enters Eq.~\eqref{eq:S3-wilson}.

\emph{Geometric part of the pseudo-electric potential: derivation.} Far from the core the local
Hamiltonian is a translated copy of the uniform one, $H(\mathbf r)=D(\mathbf s(\mathbf r))\,H_0\,D(\mathbf s(\mathbf r))^\dagger$, with
$D(\mathbf s)=e^{-i\hat{\mathbf p}\cdot\mathbf s}$ and $\mathbf s$ the local moir\'e translation,
$\mathbf q_j\cdot\mathbf s=\mathbf K_j\cdot\mathbf u_1$. Its Dirac doublet is $V(\mathbf s)=D(\mathbf s)V$, with Berry connection
$iV^\dagger\partial_{s_b}V=V^\dagger\hat p_bV=P_b$, independent of $\mathbf s$. In the adiabatic frame
$\psi=V(\mathbf s(\mathbf r))\phi$ the envelope Hamiltonian is $h(\mathbf k-\boldsymbol{\mathcal A})$ with
$\mathcal A_\nu=\sum_bP_b\,\partial_\nu s_b$. With $h(\mathbf k)=\xi\hbar v_*\sum_{\nu a}D_{\nu a}k_\nu\sigma_a$,
$D={\rm diag}(\eta,1)$ [Eq.~\eqref{eq:moire-dirac}], and symmetrizing the product of non-commuting matrices,
\[
\delta H_{\rm geom}=-\frac{\xi\hbar v_*}{2}\sum_{\nu,a,b}D_{\nu a}\,\{\sigma_a,P_b\}\,\partial_\nu s_b .
\]
With $P_b=\sum_cQ_{bc}\sigma_c$ (the trace of $P_b$ vanishes; the Abelian flux comes from the closing factor
$V^\dagger D^\dagger GV$ and not from $P_b$) and $\{\sigma_a,\sigma_c\}=2\delta_{ac}$,
\[
\delta H_{\rm geom}=-\xi\hbar v_*\sum_{\nu,b}(DQ^{\rm T})_{\nu b}\,\partial_\nu s_b\;\openone ,
\]
a pure scalar: the antisymmetric part $\sigma_a\sigma_c-\sigma_c\sigma_a=2i\epsilon_{ac}\sigma_z$, which would open a gap,
drops out. For the multivalued part of the displacement, $\mathbf s=\mathbf b_M\varphi/2\pi$ and
$\partial_\nu s_b=b_{M,b}\,\partial_\nu\varphi/2\pi$, so
\[
\delta H_{\rm geom}=-\frac{\xi\hbar v_*}{2\pi}\,\frac{\mathbf c\cdot\hat{\boldsymbol\varphi}}{r},\qquad \mathbf c=DQ^{\rm T}\mathbf b_M .
\]
A potential $C\,(\hat{\mathbf c}\cdot\hat{\boldsymbol\varphi})/r$ gives the eikonal phase difference
$2\pi(C/\hbar v_*)\cos(\alpha-\alpha_c)$ between paths passing on either side of the core; here $C/\hbar v_*=-\xi|\mathbf c|/2\pi$,
so the amplitude is $|\mathbf c|=|Q^{\rm T}\mathbf b_M|$. The SU(2) factor
$e^{-i\mathbf P\cdot\mathbf b_M}=\exp[-i\sum_c(Q^{\rm T}\mathbf b_M)_c\sigma_c]$ has eigenphases $\pm|Q^{\rm T}\mathbf b_M|$. Hence the
eikonal amplitude of the geometric potential equals the Wilson-loop rotation $\gamma$ exactly, at the Dirac
point and for the multivalued part of the displacement. For a uniform dilatation the same formula, with
$\partial_\nu s_b=\epsilon M_{b\nu}$ and $\mathbf q_j\cdot M=\mathbf K_j$, gives the geometric coefficient $\lambda_{\rm geom}$, which we compare
with the exact $\lambda_d$ from the multishell spectrum. For the multivalued part of the dislocation field we find (multishell, $2^\circ$
kinematics):
\begin{center}
\begin{tabular}{ccccc}
\hline
$t/\hbar v_Fq$ & $\gamma/2\pi$ & amplitude of $\lambda_{\rm geom}$ & amplitude of $\lambda_d$ & $\lambda_{\rm geom}/\lambda_d$\\
\hline
0.05 & 0.0050 & 0.0050 & 0.0050 & $-0.99$\\
0.10 & 0.0198 & 0.0198 & 0.0204 & $-0.97$\\
0.20 & 0.0765 & 0.0765 & 0.0869 & $-0.88$\\
0.308 & 0.1691 & 0.1691 & 0.2337 & $-0.72$\\
\hline
\end{tabular}
\end{center}
The amplitudes are eikonal amplitudes in units of $2\pi$. The geometric part reproduces the Wilson-loop rotation exactly and opens no gap (its
traceless part vanishes to $10^{-14}$). Its sign is opposite to that of $\lambda_d$ at every coupling. At $\alpha=0.308$,
in units of $\hbar v_Fq$, $\lambda_{\rm geom}=-2.81$; the admixture of states outside the Dirac doublet by the strain contributes $+6.70$, and the sum is
$\lambda_d=+3.89$. The non-geometric contribution is thus the larger one: it sets the sign of $\lambda_d$, and at weak tunneling it is about twice $\lambda_d$. The SU(2) holonomy
corresponds to the geometric contribution alone; the scattering calculation, which uses the full
$\lambda_d$, contains it once.

\emph{Sensitivity.} Scaling the dipole by $f=0,0.5,1,1.5,2$ gives Hall angles
$21.7^\circ,21.4^\circ,20.7^\circ,19.6^\circ,17.8^\circ$ for the flux cone at $k/q=0.1$, and
$k\sigma_\parallel=0.05,0.10,0.24,0.46,0.75$ for the flux-free cone at $k/q=0$, whose scattering
is mostly due to the dipole. This robustness of the Hall angle does not rely on the
identification above.

\emph{Collision operator.} The Boltzmann collision operator of one dislocation is built in angular-harmonic
space directly from the scattering matrix, in a form in which the forward singularity of Aharonov--Bohm
scattering cancels:
\[
L_{n'n}=i^{\,n-n'}\sum_{m,m'}S^*_{mm'}\big(S_{m+n',\,m'+n}-S_{m,\,m'+n-n'}\big),
\]
with all indices inside the computed window. It reproduces the cross sections of
Sec.~\ref{sec:S-scattering} exactly ($k\sigma_\parallel=2.527$, $k\sigma_\perp=1.015$ for the flux cone at
$k/q=0$) and is converged in the number of channels and harmonics. (An operator built from
$|A(\varphi,\alpha)|^2$ on an angular grid misses the large-$m$ Aharonov--Bohm phase shifts and
underestimates both the skew scattering and the asymmetry.) The transport cross section for incidence
$\alpha$ obeys $\sigma_{\rm tr}(\alpha)=\sigma_{\rm tr}(\alpha+\pi)$ identically for the flux alone; with the
dipole it varies between $0.75/k$ and $3.00/k$, and for the dipole without flux between $0.07/k$ and $0.30/k$; at $k/q=0.1$, with the twist texture, between
$0.68/k$ and $3.45/k$ with the flux and between $0.10/k$ and $0.44/k$ without it. These
curves are converged in the number of channels, harmonics and the matching radius, and satisfy the Onsager relation of
Sec.~\ref{sec:S-onsager} to $10^{-3}$; with the smooth gauge field they satisfy it as well once the number of channels is converged (Sec.~\ref{sec:S-onsager}), as in Fig.~\ref{fig:diode}(a).

\emph{Second-order distribution.} The background (relaxation time $\tau\propto k^p$) gives an incoming
distribution whose anisotropic second-order part is $\propto\cos2(\alpha-\phi_E)$ and contains the energy
derivative of the Fermi function. The isotropic part (heating) transfers no momentum, by unitarity. With
$\mathbf j_\alpha$ the current of the scattering state incident along $\alpha$ (incident current subtracted),
the rectified current per unit $x_b=eE\ell_b/E_F$ is
\[
\delta\mathbf j^{(2)}=\big\langle\tfrac12\cos2(\alpha-\phi_E)\,\big[(2+p)\,\mathbf j_\alpha+k\,\partial_k\mathbf j_\alpha\big]\big\rangle_\alpha ,
\]
the derivative taken at fixed position, i.e.\ $k\partial_k=x\partial_x+(k/q)\partial_{k/q}$ with $x=kr$. With
$\sigma=(e^2/h)(g/2)k_F\ell_b$ for $g$ equivalent circular pockets and $n=gk_F^2/4\pi$,
$x_b=2hj/(gek_FE_F)=j/(env_*)$. For the other valley the scattering states are time-reversed incoming
states, $\mathbf j^-_\alpha=-\mathbf j^{\rm in}_{\alpha+\pi}$; for the even weight $\cos2\alpha$ this gives an
extra sign relative to the linear maps.

\emph{Checks.} (i) The far-field dipole of $\delta\mathbf j^{(2)}$ (window $kr=6$--$12$) agrees with momentum
balance, $\mathbf D_2=\langle\frac12\cos2(\alpha-\phi_E)[(1+p)\mathbf P+(k/q)\partial_{k/q}\mathbf P]\rangle$ with
$\mathbf P(\alpha)=\sum_\varphi L(\varphi\leftarrow\alpha)\hat{\mathbf k}_\varphi$, to within $15$--$35\%$ in magnitude and
$10$--$20^\circ$ in direction. (ii) The derivative acting on the interference fringes produces oscillations
at $2k$; averaging over an energy window $\delta k/k=0$--$0.1$, representing temperature or disorder,
changes the field of a valley-polarized state by less than $1\%$ and the unpolarized field by up to $15\%$. (iii) The same stream-function construction applied to the
linear maps reproduces the linear field ($153\,$nT per A/m, circulating part included; the direct calculation of Fig.~\ref{fig:hall} gives $154$) for continuation radii $10$--$14/k$.

\emph{Results} ($2^\circ$, $k/q=0.1$, texture, both cones, drive along the shape axis). Peak second-harmonic field per unit $x_b$:
$151\,$nT per A/m (polarized), $89$ (unpolarized), $117$ (valley-odd), against $153$ for the linear field. All stream functions include the circulating part of the current (see the stray-field subsection above); it leaves the unpolarized field unchanged and raises the valley-odd one (from $85$ without it). The
rectified current is concentrated closer to the core than the linear one, which makes its field larger
than its dipole alone suggests. With $x_b=0.015$ per A/m ($g=4$) and $0.0075$ ($g=8$, unpolarized at the same
$k$), the peak rectified fields for a dc current $j$ are $Cj^2$ with $C=2.3$, $1.8$ (valley-odd) and $0.7\,$nT per (A/m)$^2$. For an ac current
$j_0\cos\omega t$, $j^2=j_0^2(1+\cos2\omega t)/2$, so the dc and the $2\omega$ components each have amplitude $Cj_0^2/2$
(quasi-static, $\omega\tau\ll1$); Fig.~\ref{fig:diode}(c) shows the $2\omega$ amplitude. These numbers use $p=1$ (charged impurities). The scale-free part is proportional to $1+p$: it is halved for $p=0$ (boundary-limited mean free path) and vanishes for $p=-1$ (short-range or phonon scattering), where only the texture part remains, below $10\%$ of the $p=1$ value at $k/q=0.1$.

\emph{Core sensitivity.} For a small core the boundary condition hardly matters. For finite cores described by a boundary condition of radius $r_c\approx L_M$, the same on both cones, the peak rectified fields per unit $x_b$ are $180$, $117$ and $127\,$nT per A/m (polarized, unpolarized, valley-odd) for $(r_c,\gamma)=(0.82L_M,1.69\pi)$ and $169$, $117$ and $117$ for $(L_M,1.63\pi)$, within about $30\%$ of the point-core values; the linear field drops to $126$ and $133$. Conversion between the cones is not included in these numbers. At this density ($k/q=0.1$) the lattice core differs strongly from a point core (Sec.~\ref{sec:S-lattice}), so the magnitudes in this subsection illustrate the symmetry argument and do not describe a real dislocation; we have not computed the rectification with the lattice core.

\emph{Checks of the nonlinear response.} (i) \emph{Monolayer graphene.} The same calculation for one cone per valley with
flux $1/3$, the monolayer gauge field and the deformation-potential dipole $g\boldsymbol\nabla\!\cdot\mathbf u$ gives a rectified to
linear ratio of $0.22$ (polarized) and $0.09$ (unpolarized) per unit $x_b$ for an unscreened $g=3\,$eV, and $0.022$ and $0.009$
with the screened residual; without a dipole it vanishes. The ratios are proportional to the dipole. For the monolayer
$q_{\rm TF}/k\approx2.2$ ($g=4$, $v_F$, $\epsilon=4$), so the residual at wavevectors $k$--$2k$ is $0.3$--$0.5$ and the ratios
are $0.07$--$0.11$ and $0.03$--$0.05$. The TBG values at the same point are $0.42$ and $0.37$. These momentum-balance ratios involve the
anisotropic part of the kernel and are uncertain by a factor of order two (Sec.~\ref{sec:S-onsager}); the comparison also
depends on the assumed $g$, but the screened monolayer response is several times weaker. The monolayer dipole is equal in the two valleys and carries charge, so it is screened; the TBG dipole is opposite on
the two cones and is not. (ii) \emph{Trigonal warping.} The $\cos3\varphi$ warping of the moir\'e cone is $1.9\%$, $3.9\%$ and
$8\%$ of the energy at $k/q=0.05$, $0.1$ and $0.2$; for the smooth fields that are even under time reversal within a cone (dipole, texture), skew scattering requires it (nonreciprocity
does not, see below). The pseudomagnetic field breaks this time reversal and skews without warping, but weakly ($k\sigma_\perp=-0.04$ without the flux, Sec.~\ref{sec:one-dislocation}). A perturbative estimate, warping times smooth-field scattering, puts them at about $5\%$ of the flux contributions
at $k/q=0.1$; it is an estimate, not a bound, since the smooth fields are not weak, and it grows with density. (iii) \emph{Induced screened potential.} The current-induced
density near the core is $0.1$--$0.3\,x_b$ of the equilibrium density at $kr\lesssim2$, so the screened potential it creates
is $\delta U/E_F\approx(0.1\text{--}0.3)\,x_b$. Its direct force on the electrons cancels, being internal to the electron system,
but by changing the distribution that reaches the core it can modify the rectified response at order one; this
self-consistent correction is not computed. (iv) \emph{Joule heating.} At $4\,$K and $1\,\mu$A/$\mu$m the power dissipated at
one defect is about $10^{-11}\,$W, which raises the local temperature by about $0.05\,$K and drives a thermoelectric current
that can be comparable to the rectified current. It is the same in both valleys, so the part of the signal that reverses
with the valley polarization is free of it.

\emph{Screening of the dipole.} Scaling the pseudo-electric dipole from its full value to zero lowers the rectified field of a valley-polarized state by only about $20\%$ (from $151$ to $120\,$nT per A/m per unit $x_b$; the unpolarized field by $5\%$, while the valley-odd part does not decrease): at $k/q=0.1$ the texture also makes the scattering nonreciprocal. For $k/q\to0$, where the texture vanishes, the flux and the gauge field alone give $\sigma_{\rm tr}(\alpha)=\sigma_{\rm tr}(\alpha+\pi)$ exactly, since both are symmetric under rotation by $\pi$.

\emph{Which fields rectify.} Removing fields one at a time (point core, $k/q=0.1$, per unit $x_b$, nT per A/m):
\begin{center}
\begin{tabular}{lcccc}
\hline
fields kept & linear & polarized & unpolarized & valley-odd\\
\hline
all & 153 & 151 & 89 & 117\\
no flux & 86 & 124 & 85 & 95\\
no pseudomagnetic field & 130 & 112 & 81 & 45\\
dipole and texture (no flux, no pseudomagnetic field) & 84 & 79 & 79 & 0\\
dipole and pseudomagnetic field (no flux, no texture) & 70 & 92 & 45 & 92\\
all but texture & 104 & 153 & 53 & 120\\
dipole alone & 9 & 13 & 13 & 0\\
\hline
\end{tabular}
\end{center}
The flux is not required for rectification. The fields that are even under time reversal within a cone (dipole and
texture) rectify by themselves, a geometric ratchet; at $k/q\to0$, without texture, the dipole and the pseudomagnetic
field do so. The valley-odd part requires broken time reversal within a cone. The pseudomagnetic field supplies most of it ($95$ without the flux, against $45$ with the flux alone), and the two do not simply add ($117$ together). The dipole alone rectifies only weakly. Second-order transport by skew scattering has been observed in ensembles in moir\'e graphene~\cite{He2022NatNano,Duan2022}; here it is a property of a single defect.

\section{Single-dislocation scattering: physical picture and results}\label{sec:one-dislocation}
\label{sec:scattering}
In this section we state the physical picture of the scattering by one dislocation, with the numbers behind the qualitative statements of the main text.

\paragraph{The physical picture.}
Section~\ref{sec:S-core-flux} showed that the core of a dislocation in layer~1 carries an Aharonov--Bohm flux $\Phi_0/3$, and that this flux acts only on the moir\'e cone inherited from layer~1, at $K_M$ in graphene valley $K$ and at $K'_M$ in valley $K'$ (Fig.~\ref{fig:flow}a). Far from the core the electrons also feel the smooth multipolar fields of Fig.~\ref{fig:twist-enhancement}, but these enclose no flux. So in valley $K$ an electron on the $K_M$ cone sees a thin solenoid at the dislocation, while an electron on the $K'_M$ cone sees only the smooth fields. This section asks what the solenoid does to the current in a clean sample, where the electrons travel ballistically past a single defect.

Two consequences follow, and both can be seen in Fig.~\ref{fig:flow}. First, the flux makes the dislocation a strong scatterer for its own cone, at low density about ten times stronger than for the other cone for a point core and about six times for the lattice core (Sec.~\ref{sec:S-current-flux-removed}). Second, a flux tube produces skew scattering, the scattering analogue of a magnetic field concentrated on a line. In each graphene valley the transverse response has a definite sign, but the two valleys see opposite fluxes (time reversal maps $\eta\to-\eta$ and $\Phi\to-\Phi$), so their contributions cancel. In a valley-polarized state that keeps the cones gapless a single dislocation would act as a microscopic Hall element; the orbital ferromagnets known in TBG~\cite{Sharpe2019,Serlin2020,Grover2022} are gapped (Sec.~\ref{sec:S-onsager}).

\paragraph{Model.}
In each sector the electrons are moir\'e Dirac fermions with the core flux of Eq.~\eqref{eq:core-flux}, the smooth gauge field $\mathbf A=\mathbf a(\varphi)/r$ and the pseudo-electric potential $U=\hbar v_*w(\varphi)/r$ of Sec.~\ref{sec:S-fields}. We also include the local twist and heterostrain texture, which changes the size and anisotropy of the Dirac velocity by $\delta v/v\propto\Lm/r$, with the multishell coefficients of Table~\ref{tab:shear}. Electrons at the Fermi energy have wavevector $\mathbf k$ measured from the moir\'e Dirac point ($K_M$ or $K'_M$), with $E_F-E_D=\hbar v_*k$; $k=|\mathbf k|$ is the Fermi wavenumber of the Dirac pocket. We quote it relative to the moir\'e wavevector $q=4\pi/(3\Lm)$. At $2^\circ$, $k/q=0.1$ corresponds to $k\approx0.06\,$nm$^{-1}$, i.e.\ a carrier density of about $2\times10^{11}\,$cm$^{-2}$ measured from charge neutrality (eightfold degeneracy: spin, valley and the two moir\'e cones). We solve the scattering problem exactly in angular-momentum channels (Sec.~\ref{sec:S-scattering}). The core region $r\lesssim\Lm$ is replaced by a boundary condition; we use a one-parameter current-conserving family and report how results depend on it (general core phases: Sec.~\ref{sec:S-phases}).

\paragraph{Momentum relaxation and skew scattering.}
With all smooth fields included, the flux cone at $2^\circ$ and low density has $k\sigma_\parallel=2.5$ and $k\sigma_\perp=1.0$. Removing the flux leaves $k\sigma_\parallel=1.6$ but only $k\sigma_\perp=-0.04$, a weak skew from the smooth fields, and the cone without flux has $k\sigma_\parallel=0.2$. The smooth fields therefore account for a substantial part of the momentum relaxation, about $60\%$ of that of the flux cone, while for a point-like core the fractional flux generates nearly the entire transverse scattering. The smooth gauge field lowers the Hall angle of the flux cone from the bare $30^\circ$ to about $22^\circ$. The pseudo-electric dipole changes the cross sections of the flux cone by less than $5\%$, but it dominates the weak scattering of the cone without flux.

Figure~\ref{fig:flow}(d,e) shows the resulting extra current, carried by both moir\'e cones of one valley, each holding half of the current. A uniform current flowing past the defect is disturbed in a dipole-like pattern. In one valley the net extra current is tilted by about $18^\circ$ from the direction opposite to the current, in the other valley by the same angle the other way, and without valley polarization the two tilts cancel. Since the net extra currents of the two cones add, the Hall angle of one dislocation for the total current is $\arctan[(c_\perp^{F}+c_\perp^{O})/(c_\parallel^{F}+c_\parallel^{O})]$, where $F$ and $O$ label the flux cone and the other cone and $\sigma=c/k$. At $2^\circ$ and $k/q=0.1$ it is $19^\circ$, compared with $20.7^\circ$ for the flux cone alone.

\begin{figure*}[t]
\centering
\includegraphics[width=\textwidth]{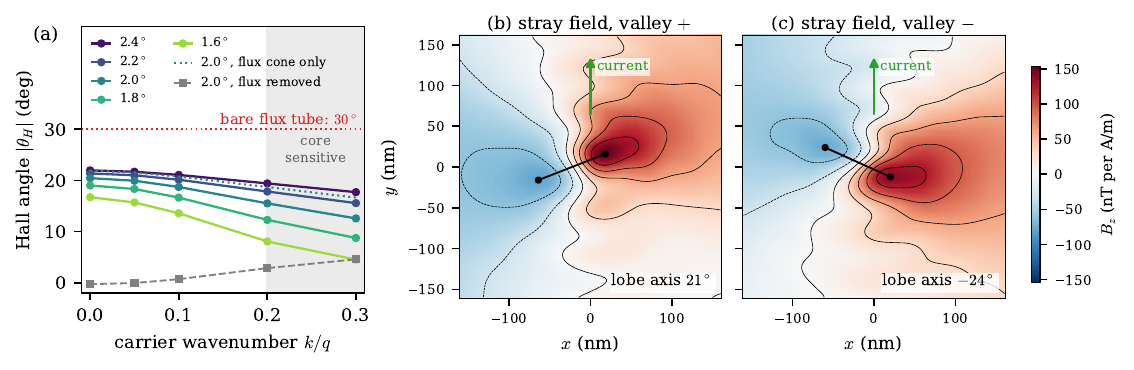}
\caption{How large the effect is, and how to see it.
(a) Hall angle of one dislocation for the total current of both moir\'e cones, against the carrier wavenumber $k$ in units of the moir\'e wavevector $q$, for twist angles $1.6^\circ$--$2.4^\circ$ (twist and heterostrain texture included). Dotted teal: flux cone alone at $2^\circ$, the $2^\circ$ row of Table~\ref{tab:S-texture}. Red dotted: the exact value $30^\circ$ for a bare flux tube. Grey squares: flux cone at $2^\circ$ with the core flux removed. Shaded: densities where the result depends on the core model.
(b), (c) Magnetic field $20\,$nm above the sample created by the extra current of Fig.~\ref{fig:flow}, for the two valley polarizations ($2^\circ$, $k/q=0.1$, i.e.\ $k=0.06\,$nm$^{-1}$; per A/m of sheet current; green arrow: current; the Burgers vector points to the right, $+x$). Reversing the valley polarization rotates the axis of the field pattern by $45^\circ$; with the flux removed it rotates by about the same angle ($46^\circ$). The stream function includes the circulating part of the current (Sec.~\ref{sec:S-scattering}).}
\label{fig:hall}
\end{figure*}

\paragraph{Dependence on twist angle and density.}
Figure~\ref{fig:hall}(a) collects the Hall angle of one dislocation for the total current, including the twist and heterostrain texture. At low density it lies between $17^\circ$ and $22^\circ$ for twist angles between $1.6^\circ$ and $2.4^\circ$. It decreases as the density grows, more strongly at smaller twist: the texture makes the electron velocity non-uniform near the core, and the cone without flux scatters more. At $k/q=0.1$ (at $2^\circ$ about $2\times10^{11}\,$cm$^{-2}$, twenty times the density of Fig.~\ref{fig:main-flow}; at fixed $k/q$ the density varies with the twist angle) the angle is $21^\circ$ at $2.4^\circ$ and $14^\circ$ at $1.6^\circ$. At higher density ($k/q\gtrsim0.2$, $kL_M\gtrsim0.8$) the electron wavelength approaches the size of the core and the cone is no longer linear; these points test the model rather than the physics (shaded region). All values here use a point core. The lattice core of Sec.~\ref{sec:S-lattice} lowers the angle, by about a third at $10^{10}\,$cm$^{-2}$ and almost to zero at $k/q=0.1$, so at the densities of this figure the point-core values describe the flux and the smooth fields, not a real dislocation.

\paragraph{What is robust.}
Some statements do not depend on any detail of the model: the flux itself, the exact cancellation of the Hall (antisymmetric) part of the transverse response without valley polarization, and its reversal with the valley; the symmetric, anisotropic part of the response survives in an unpolarized sample. Its size depends on the core and, at higher density, on the texture. For a point core the boundary condition matters little except near $\gamma\approx\pi$, where the Hall angle changes sign (Table~\ref{tab:S-gamma}); a finite core matters more, adds skew of its own and converts one cone into the other (Sec.~\ref{sec:S-core}); varying the radius where the texture is switched on changes the Hall angle by $\pm0.5^\circ$ at $k/q=0.1$.

\section{Core scattering phases and the Boltzmann equation}
\label{sec:S-phases}
In this section we describe the unknown core by a few scattering phases, show how the flux fixes their energy dependence and why the phase of a core that conserves the cone does not change the sign of the skew near the magic angle, and derive the Boltzmann equation and its consequences.

\subsection{Exponents near the core: how many core parameters}
Here we find, from the exponents of the solutions near the core, how many channels the core can reach.
In the variable $x=kr$ the radial equations of Sec.~\ref{sec:S-scattering} read $xY'=(xE+C)Y$, where $C$ contains the
centrifugal terms, the flux and the $1/r$ fields; near the core $Y\propto x^\nu v$ with $Cv=\nu v$. The exponents come in
pairs $(\nu,-1-\bar\nu)$; a solution is square integrable if ${\rm Re}\,\nu>-1$. In every channel the core enters through a
phase that, unless the core is tuned to a resonance, is suppressed by $(kr_c)^{\Delta}$, $\Delta={\rm Re}(\nu_+-\nu_-)$; the channels
that matter at low density are those with the smallest $\Delta$. For the flux cone:
\begin{center}
\begin{tabular}{lccc}
\hline
& flux only & all fields, $2^\circ$ & all fields, $1.4^\circ$\\
\hline
critical pair ($j=1/2$), $\Delta$ & $-\tfrac13,-\tfrac23$;\ $\tfrac13$ & $-0.326,-0.674$;\ $0.348$ & $-0.257,-0.743$;\ $0.486$\\
next pair ($j=-1/2$), $\Delta$ & $\tfrac13,-\tfrac43$;\ $\tfrac53$ & $0.314,-1.314$;\ $1.63$ & $0.172,-1.172$;\ $1.34$\\
\hline
\end{tabular}
\end{center}
The exponents converge in the number of channels. Varying the radius at which a boundary condition is imposed, the
change of the numerical scattering matrix follows the predicted powers ($0.349$ and $0.485$ at the smallest radii). On the cone without flux the
dipole turns the exponents $0,-1$ into $-0.005\pm0.099i$ ($2^\circ$) and $-0.035\pm0.268i$ ($1.4^\circ$): the core scatters as
an ordinary short-range impurity, $\Delta\approx0.99$ and $0.93$, with a slow log-periodic modulation in energy. Near the
magic angle the fields become strong enough to make a second channel of the flux cone critical (at about $1.31^\circ$), and
the two critical pairs then merge into complex exponents (about $1.30^\circ$); we do not consider that regime here.

\emph{Hierarchy at low density.} The exponents order the description of the dislocation in powers of $kr_c$, with
$r_c\sim L_M$. The flux, the gauge field $\mathbf a(\varphi)/r$ and the scalar $w(\varphi)/r$ are scale free: in the
variable $x=kr$ their strength does not depend on $k$, so they act at every density and together fix the limit $k\to0$.
This limit is the same for every core that is not tuned to a resonance. The smooth fields renormalize the Hall angle of the
bare flux tube (from $30^\circ$ to about $22^\circ$ at $2^\circ$, Sec.~\ref{sec:one-dislocation}) but alone give almost no
skew. The core is the first correction. It enters only through the critical channel~\cite{Gerbert1989}, as $(kr_c)^{\Delta}$ with
$\Delta\approx0.35$, so at this order one real parameter describes any core that conserves the valley. An atomic core also
connects the critical channel with its time-reversed partner in the other valley; by the same counting this probability falls only as $(kr_c)^{2\Delta}$. Time reversal does not
forbid it, but on the lattice the matrix element is small: at $k/q\le0.02$ it is about a fifth of that of the critical phase, itself small. It vanishes in the limit $k\to0$ and does not change the limit. The next corrections are the conversion between the two cones, whose
probability grows as $(kr_c)^{4/3}$ (Sec.~\ref{sec:S-lattice}), and the next channel, $(kr_c)^{1.63}$. The order of the exponents is the order
of importance only at low enough density: on the lattice the coefficient of the leading term is small and conversion is the larger correction at $k/q\le0.02$ (Sec.~\ref{sec:S-lattice}). The
velocity texture, $\delta v/v\propto L_M/r$, carries a length and is a correction of order $kL_M$. We checked this ordering
in the continuum solver. For the bare flux with a boundary condition, the deviation of the scattering matrix from its limit scales as
$(kr_c)^{0.33}$, $(kr_c)^{1.67}$ and $(kr_c)^{2.3}$ in the three lowest channels, the values $\Delta=1/3$, $5/3$, $7/3$,
and as $(kr_c)^{1.00}$ on the cone without flux; the limit is the same for every $\gamma$ tested except the resonant value
$\gamma=\pi$. Removing the velocity texture changes the Hall angle of the flux cone at $2^\circ$ by less than $0.2^\circ$ for
$k/q\le0.03$ and by $1$--$2^\circ$ at $k/q=0.1$, both for a point core and for a finite core, $(r_c,\gamma)=(0.82L_M,1.69\pi)$.
The universal value itself is reached only for $kr_c\lesssim10^{-7}$ ($23.2^\circ$ for the flux cone without the texture,
against $21.9^\circ$ for the point core at $kr_c=10^{-5}$ used elsewhere in this Supplement). With this finite core the Hall
angle approaches it with an effective exponent of $0.30$--$0.38$, consistent with $\Delta=0.35$, so slowly that it is still
about $20\%$ above it at $k/q=10^{-3}$.

\subsection{Phases}
Here we define the core phases and show how they enter the cross sections, Eq.~\eqref{eq:main-phases}.
Following Ref.~\cite{Messica2023}, we describe the core by its scattering phases relative to a reference: the scale-free
problem with the flux and all smooth fields, and the least singular solution in the critical channel. The phases are the
eigenphases of $S_0^\dagger S$, i.e.\ its eigenvalues are $e^{2i\delta_i}$ with $\delta_i$ the phase shifts relative to
the reference. Current conservation is the constancy of $x\,Y_1^\dagger JY_2$, $J=\big(\begin{smallmatrix}0&1\\1&0
\end{smallmatrix}\big)$, which makes the reaction matrix Hermitian. For any core, $\tan\delta_i=c_i(kr_c)^{\Delta_i}$ with
energy-independent constants: for an opaque mass barrier of radius $r_c$, $c_1\approx1.7$ and $c_2\approx1.1$, so that the
second phase is about $4\%$ of the first at $kr_c=0.1$ and $20\%$ at $0.3$. The fields barely change the phases; they act
through $S_0$. Because the fields and an irregular core mix the channels, the phases are in general the eigenvalues of a
Hermitian matrix in channel space, whose entries enter with the weights $(kr_c)^{(\Delta_a+\Delta_b)/2}$. At low density
only the critical entry of the flux cone survives, and it vanishes as $(kr_c)^{0.35}$: the scattering matrix tends to $S_0$
for every core that is not fine tuned, and the Hall angle to a universal value (a nearly resonant core, with a large
constant $c_1$, keeps its influence down to lower density). With both cones of a valley (the cone
without flux contributes little at low density) it is $20.3^\circ$, $16.1^\circ$ and $11.7^\circ$ at $2^\circ$, $1.6^\circ$
and $1.4^\circ$.

The approach to this limit is slow, and at realistic densities the core matters. Hall angle of both cones of one valley
(sign of the flux positive), for several core models with the same core for both cones. These finite-density values use the
low-density smooth fields and omit the velocity texture, whose positive-definite form loses unitarity at $1.4^\circ$
(Sec.~\ref{sec:S-texture}); the density enters only through $kr_c$:
\begin{center}
\begin{tabular}{lcccccc}
\hline
& \multicolumn{3}{c}{$2^\circ$} & \multicolumn{3}{c}{$1.4^\circ$}\\
$k/q$ & $0.001$ & $0.03$ & $0.1$ & $0.001$ & $0.03$ & $0.1$\\
\hline
point core ($kr_c=10^{-5}$) & $20.3$ & $20.3$ & $20.3$ & $11.7$ & $11.7$ & $11.7$\\
weak scalar disk, $r_c=L_M/2$ & $22.0$ & $25.2$ & $26.8$ & $11.7$ & $11.4$ & $11.1$\\
opaque mass barrier, $r_c=L_M/2$ & $11.5$ & $-6.8$ & $-13.3$ & $11.7$ & $9.9$ & $5.5$\\
boundary condition $(L_M/2,0.125\pi)$ & $19.4$ & $10.1$ & $9.2$ & $12.0$ & $11.9$ & $11.8$\\
boundary condition $(0.66L_M,1.625\pi)$ & $24.9$ & $30.0$ & $17.2$ & $11.6$ & $11.4$ & $4.7$\\
\hline
\end{tabular}
\end{center}
At $2^\circ$ the sign depends on the core at realistic densities; at $1.4^\circ$ it does not, for every core in the table
and every density up to $k/q=0.2$ ($+0.3^\circ$ to $+12.0^\circ$; at $k/q=0.3$ the opaque barrier gives $-1.2^\circ$); Sec.~\ref{sec:S-magic} shows why, for any core of the
one-channel form.

\begin{figure*}[t]
\centering
\includegraphics[width=0.42\textwidth]{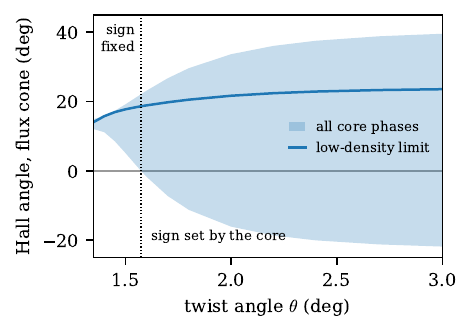}
\caption{The core phase and the twist angle. Hall angle of the flux cone versus twist angle ($k/q\to0$, all smooth fields):
range over all phases of the single channel that reaches the core (band) and the value approached at low density for any such
core (line; point core at $kr_c=10^{-5}$, within about $1.3^\circ$ of the limit, Sec.~\ref{sec:S-phases}). The density of states of
the real core is compared with the continuum model in Fig.~\ref{fig:S-core}. Toward the
magic angle the smooth fields collimate that channel and the band shrinks; left of the dotted line the sign no longer
depends on the core phase, down to where a second channel reaches the core (near $1.31^\circ$; Sec.~\ref{sec:S-phases}). The reversal between valleys never does.}
\label{fig:core-hall}
\end{figure*}

\subsection{Core phase and the sign of the skew near the magic angle}\label{sec:S-magic}
Here we prove that the scattering phase of a core that conserves the cone and the valley cannot change the sign of the skew once the smooth fields collimate the channel that reaches it, Fig.~\ref{fig:core-hall}. A real core also converts one cone into the other, which is the main correction at low density (Sec.~\ref{sec:S-lattice}) and is not covered by the proof; the lattice calculation stops at $2^\circ$, so near the magic angle the sign for a real core is open.
Write the skew as $k\sigma_\perp=K[S]={\rm Im\,Tr}(S^\dagger T^\dagger ST)$, with $T$ the shift $m\to m+1$ of angular momentum
(multiplication by $e^{i\varphi}$). A change of the core phase is a rank-one unitary update of the reference,
$S(\phi)=S_0\big[1+(e^{i\phi}-1)|w\rangle\langle w|\big]$, with $w$ the incoming wave of the critical channel; numerically the
change of $S$ is rank one to $10^{-9}$. With $A=S_0^\dagger T^\dagger S_0$, the outgoing-angle shift pulled back to incoming
states, and $|e^{i\phi}-1|^2=-2\,{\rm Re}(e^{i\phi}-1)$,
\begin{equation}
K(\phi)-K_0={\rm Im}\big[(e^{i\phi}-1)\,\Gamma\big],\qquad
\Gamma={\rm Cov}_w(T,A)-{\rm Cov}_w(A,T)^*,\qquad {\rm Cov}(X,Y)=\langle XY\rangle-\langle X\rangle\langle Y\rangle .
\end{equation}
The skew therefore varies with the core phase as a single harmonic of amplitude $|\Gamma|$, and by the Cauchy--Schwarz
inequality its full swing obeys $2|\Gamma|\le4\,\Delta_{\rm in}\Delta_{\rm out}$, $\Delta_{\rm in}^2=1-|\langle w|T|w\rangle|^2$,
$\Delta_{\rm out}^2=1-|\langle w|A|w\rangle|^2$: the circular angular spreads of the incoming and outgoing waves of the
channel. A collimated channel gives the core little leverage. The bound explains the trend but does not by itself fix
the sign. Since $K(\phi)$ is a single harmonic centred at $K_0-{\rm Im}\,\Gamma$, the skew is positive for every core phase
exactly when $K_{\rm min}=K_0-{\rm Im}\,\Gamma-|\Gamma|>0$. Flux cone, all fields, $k/q\to0$:
\begin{center}
\begin{tabular}{lcccccc}
\hline
twist angle & $3.0^\circ$ & $2.0^\circ$ & $1.7^\circ$ & $1.6^\circ$ & $1.5^\circ$ & $1.4^\circ$\\
\hline
swing of $k\sigma_\perp$ (12 phases) & $2.92$ & $2.48$ & $1.83$ & $1.42$ & $0.84$ & $0.37$\\
$2|\Gamma|$ & $3.00$ & $2.53$ & $1.85$ & $1.42$ & $0.86$ & $0.43$\\
angular spread $\Delta_{\rm in}=\Delta_{\rm out}$ & $0.99$ & $0.94$ & $0.86$ & $0.81$ & $0.73$ & $0.62$\\
Hall angle over all core phases & $-22^\circ$..$40^\circ$ & $-16^\circ$..$34^\circ$ & $-7^\circ$..$27^\circ$ & $-2^\circ$..$23^\circ$ & $5^\circ$..$19^\circ$ &
$11^\circ$..$16^\circ$\\
$K_{\rm min}$ & $-1.45$ & $-1.09$ & $-0.51$ & $-0.13$ & $+0.43$ & $+1.08$\\
\hline
\end{tabular}
\end{center}
(The first row samples the phase at only $12$ points and can miss the extrema.) Toward the magic angle
the critical channel becomes a beam about $30^\circ$ wide, turned by about $70^\circ$ by the fields. Without the flux the
skew of the flux cone is negligible ($|k\sigma_\perp|\le0.12$) at every angle: the skew is made by the flux, and the core
only modulates it. $K_{\rm min}$ changes sign between $1.6^\circ$ and $1.55^\circ$ ($-0.13$ and $+0.13$), with the same values to $0.02$
for $M=30,X_c=10$ and $M=55,X_c=20$: below about $1.57^\circ$ the sign no
longer depends on the core phase. The window is bounded below near $1.31^\circ$, where a second channel reaches the core
(Sec.~\ref{sec:S-phases}) and one phase no longer suffices. The window is a result for this one-channel problem with the smooth fields of the linear theory and without the velocity texture, whose positive-definite form loses unitarity at $1.4^\circ$, and without the tilt of the cone
and the bias-induced terms. The texture and the tilt are corrections of relative order $k/q$, so they vanish in the limit
$k/q\to0$ in which the window is computed; at finite density they shift it, which we have not computed. Its upper edge depends on the coupling: a $3\%$ larger $\alpha$ moves it to about $1.63^\circ$. It also needs the full dipole: with a dipole of only the geometric strength $K_{\rm min}$ is negative even at $1.4^\circ$ ($-0.27$). It is a prediction of the model, not a protected property of a real core.

\emph{Which field collimates.} Repeating the analysis with the smooth fields switched on separately (flux cone, $k/q\to0$):
\begin{center}
\begin{tabular}{lccc}
\hline
& angular spread & swing of $k\sigma_\perp$ & Hall angle over all core phases\\
\hline
$1.4^\circ$, flux only & $1.00$ & $3.46$ & $-30^\circ$..$60^\circ$\\
$1.4^\circ$, flux and dipole & $0.69$ & $1.67$ & $-21^\circ$..$22^\circ$\\
$1.4^\circ$, flux and gauge field & $1.00$ & $2.69$ & $-10^\circ$..$19^\circ$\\
$1.4^\circ$, all & $0.62$ & $0.43$ & $11^\circ$..$16^\circ$\\
$2^\circ$, dipole / gauge field / all & $0.95$ / $1.00$ / $0.94$ & $3.14$ / $2.97$ / $2.53$ & \\
\hline
\end{tabular}
\end{center}
The dipole collimates the channel and removes most of the leverage of the core. The gauge field leaves the channel
uncollimated; it increases $\sigma_\parallel$, which reduces the effect of the core on the Hall angle, and adds a skew of fixed
sign. The sign becomes independent of the core only with both. The geometric part of the dipole, which corresponds to the non-Abelian part
of the holonomy of Sec.~\ref{sec:S-core-flux} (Sec.~\ref{sec:S-rectification}), is $-0.72$, $-0.59$ and $-0.49$ times the full
dipole at $2^\circ$, $1.6^\circ$ and $1.4^\circ$. By itself it does not protect the sign: with the gauge field and only the
geometric part, the Hall angle over all core phases is $-10^\circ$..$26^\circ$ at $1.6^\circ$ and $-3^\circ$..$18^\circ$ at
$1.4^\circ$. (Only the magnitude of the dipole matters here: a rotation by $\pi$ about the core reverses the dipole and leaves the flux, the gauge field and the average over directions
unchanged.) The protection needs a dipole of the full strength. The window is therefore a trend of the scale-free model rather than a guarantee: it is computed
without the velocity texture, which cannot be included reliably below $1.6^\circ$ (Sec.~\ref{sec:S-texture}); its edges
depend on the strength of the dipole, which is uncertain at the level of tens of percent; and it concerns the flux cone
only, while a core as large as the moir\'e period also skews the other cone (Sec.~\ref{sec:S-core}). The twist texture does not change the
leverage of the core at $2^\circ$ and $k/q=0.1$ (swing $0.55$ with it, $0.56$ without, for a boundary condition varied at a
point-like core).

\subsection{Boltzmann equation and current patterns}
\label{sec:S-kinetic}
In this subsection we write the Boltzmann equation with all its anomalous terms, which the main text describes in words, and derive its consequences.

\emph{The equation.} For the distribution $f_{\mathbf k}(\mathbf r)$ of
electrons in one cone, in the smooth fields of the defect and an applied field $\mathbf E$~\cite{Sundaram1999,Xiao2010,Sinitsyn2006,Sinitsyn2008},
\begin{equation}
\begin{aligned}
&\partial_tf+\dot{\mathbf r}\cdot\boldsymbol\nabla_{\mathbf r}f+\dot{\mathbf k}\cdot\boldsymbol\nabla_{\mathbf k}f
=-\sum_{\mathbf k'}\big[w_{\mathbf k'\mathbf k}f_{\mathbf k}-w_{\mathbf k\mathbf k'}f_{\mathbf k'}\big],\\
&\hbar\dot{\mathbf k}=-e\mathbf E-\boldsymbol\nabla_{\mathbf r}\big(\varepsilon_{\mathbf k}+U\big)
+e\,\dot{\mathbf r}\times B\hat{\mathbf z},\\
&\dot{\mathbf r}=\hbar^{-1}\boldsymbol\nabla_{\mathbf k}\varepsilon_{\mathbf k}-\dot{\mathbf k}\times\boldsymbol\Omega_{\mathbf k}
+{\textstyle\sum_{\mathbf k'}}w_{\mathbf k'\mathbf k}\,\delta\mathbf r_{\mathbf k'\mathbf k}.
\end{aligned}
\label{eq:main-boltzmann}
\end{equation}
The force contains the pseudo-electric field $-\boldsymbol\nabla U$ and the pseudomagnetic field $B$ of
Eq.~\eqref{eq:main-B}; since $\mathbf A$ enters as $\mathbf k-\mathbf A$, $B=(\hbar/e)(\boldsymbol\nabla\times\mathbf A)_z$ acts as a magnetic field on a charge $+e$, hence the sign of the last term; the texture enters through the local dispersion $\varepsilon_{\mathbf k}(\mathbf r)$, and all three depend on position. The velocity has
two anomalous parts. The intrinsic one, $-\dot{\mathbf k}\times\boldsymbol\Omega_{\mathbf k}$, vanishes, since
$C_2\mathcal T$ makes $\boldsymbol\Omega_{\mathbf k}=0$ away from the Dirac points. The extrinsic one is the side jump: at each collision the electron is
displaced by $\delta\mathbf r_{\mathbf k'\mathbf k}$, built from the Berry connection of the states and the phase of the
scattering amplitude, and the same displacement shifts the energy balance of the collision by $e\mathbf E\cdot\delta\mathbf
r_{\mathbf k'\mathbf k}$. The rates $w_{\mathbf k'\mathbf k}$, proportional to the density $n_d$ of dislocations,
contain the third anomalous term, skew scattering: their part odd under exchange of $\mathbf k$ and $\mathbf k'$.

Each part of the geometry enters this equation in its own place. The smooth fields appear in the force, which is their
semiclassical form, and through it they reshape the flow. The flux appears nowhere in the force or the velocity: it exerts no force and has no side
jump, so it enters only the collision integral, through the longitudinal relaxation and the skew scattering it produces. The topological part of the geometry acts only
through collisions. The smooth fields also add a side jump, of the order of the wavelength; its contribution to the Hall
conductivity does not depend on the density of scatterers, while that of skew scattering grows as the dislocations become
dilute~\cite{Messica2023}, so for dilute dislocations the Hall response is skew scattering. The force terms and the cross section are two descriptions of the smooth fields, not two contributions:
the semiclassical force applies when the fields are strong on the scale of a wavelength, whereas here they are weak and act
by diffraction, so we keep them only in the cross section of one dislocation. For a rotationally symmetric scatterer the rates are fixed by the phase shifts $\delta_m$ of the
angular-momentum channels,
\begin{equation}
\begin{gathered}
k\sigma_\parallel=2\sum_m\sin^2(\delta_m-\delta_{m+1}),\\
k\sigma_\perp=\sum_m\sin2(\delta_{m+1}-\delta_m),
\end{gathered}
\label{eq:main-phases}
\end{equation}
and each cone contributes a longitudinal resistivity $\propto n_d\sigma_\parallel/k$ and a Hall resistivity
$\propto n_d\sigma_\perp/k$. The Hall part requires an imbalance $n_+\neq n_-$ between the two flux classes: the flux reverses with the Burgers vector, while
the three $C_3$-related Burgers vectors $\mathbf b_1,\mathbf b_2,\mathbf b_3$ ($\mathbf b_1+\mathbf b_2+\mathbf b_3=0$) carry the same flux, since
$\mathbf K\cdot\mathbf b_i$ agree modulo $2\pi$. A vanishing net Burgers vector therefore does not imply a vanishing Hall resistivity; a single defect probed locally
needs no imbalance at all. For $N$ randomly oriented dislocations the imbalance is only of order $\sqrt N$, unless strain or growth favours one class.

\begin{figure}[h]
\centering
\includegraphics[width=\textwidth]{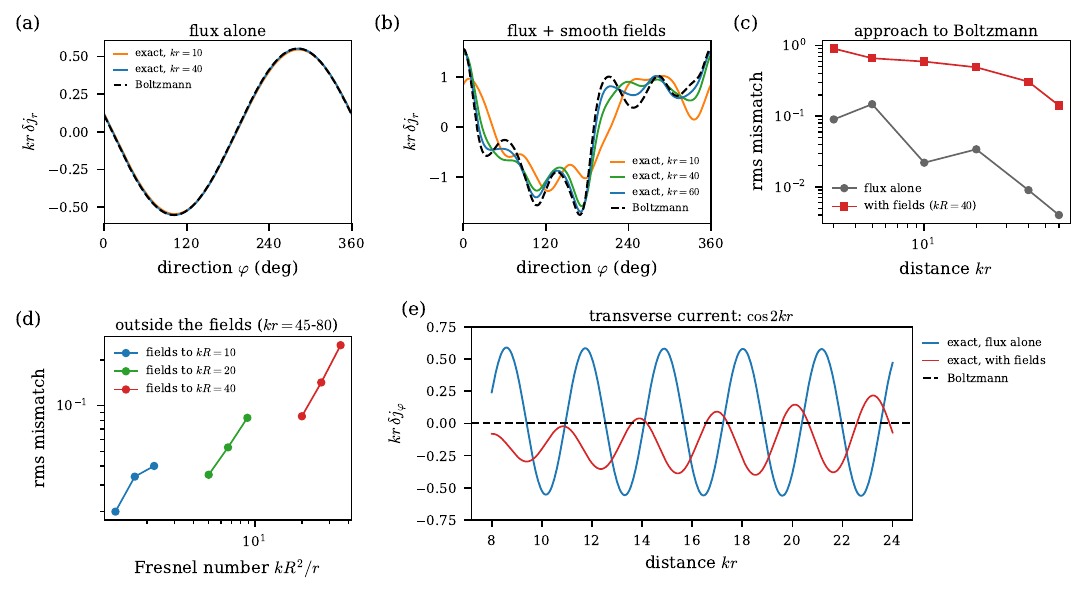}
\caption{Boltzmann equation versus the exact scattering states for the extra current of one dislocation (flux cone,
$2^\circ$, point-like core, smooth fields switched off beyond $kR$; Burgers vector at $\varphi=30^\circ$, current at $75^\circ$). (a) Flux alone: angular profile of the radial current
$kr\,\delta j_r$ at $kr=10$ and $40$, and the prediction of the Boltzmann equation; they coincide. (b) With all smooth fields
($kR=40$): the exact profile approaches the Boltzmann one only slowly. (c) Rms mismatch of the radial current versus
distance. (d) Outside the field region the mismatch grows with the extent $R$ of the fields and roughly follows the Fresnel
number $kR^2/r$: the weak, long-ranged fields act by diffraction. (e) The transverse current at one direction versus distance:
it oscillates as $\cos2kr$ (interference of incident and backscattered waves), which the Boltzmann equation does not
contain; with the fields it also has a small non-oscillating part.}
\label{fig:S-boltzmann}
\end{figure}

\emph{Bulk Hall angle.} The two cones of a valley conduct in parallel, so their conductivities, not their resistivities, add:
\[
\tan\theta_H^{\rm bulk}=\frac{\sum_c\sigma^{(c)}_{xy}}{\sum_c\sigma^{(c)}_{xx}},\qquad
\hat\sigma^{(c)}\propto\frac{k}{n_d}\begin{pmatrix}\sigma^{(c)}_\parallel&-\sigma^{(c)}_\perp\\ \sigma^{(c)}_\perp&\sigma^{(c)}_\parallel\end{pmatrix}^{-1}.
\]
The cone without flux scatters weakly ($k\sigma_\parallel=0.33$ against $2.56$ for the flux cone at $2^\circ$, $k/q=0.1$) and carries
most of the current. The bulk Hall angle is therefore, for $k/q\le0.1$, $2$--$5^\circ$ at $2$--$2.4^\circ$ and $6$--$9^\circ$ at $1.6^\circ$. If a displacement
field empties the cone without flux, only the flux cone conducts and the same formula gives $\tan\theta_H^{\rm bulk}=\sigma_\perp/\sigma_\parallel$ of that cone, $21.8^\circ$ at
$2^\circ$ and $10^{10}\,$cm$^{-2}$. These values assume that the dislocations dominate the scattering and carry the same sign of flux. Other scattering on the cone without flux
increases the bulk angle, since it lowers that cone's share of the current; other scattering on the flux cone reduces it. A local probe of one dislocation measures a different quantity, the direction of the momentum that this dislocation takes from the current. These bulk angles hold for a point core, with
independent cones; conversion by the real core couples the two cones, and the bulk angle then needs the coupled equations, which we have not solved. Since every cross section is $\propto1/k$, both resistivities scale as $n_d/n$ with the carrier
density $n$, and the Hall angle depends neither on $n_d$ nor, apart from the core and the texture, on $n$. With the exact, anisotropic rates
Eq.~\eqref{eq:main-boltzmann} reproduces the full wave calculation of the momentum transfer
(Fig.~\ref{fig:S-boltzmann} and below).

\begin{figure*}[t]
\centering
\includegraphics[width=\textwidth]{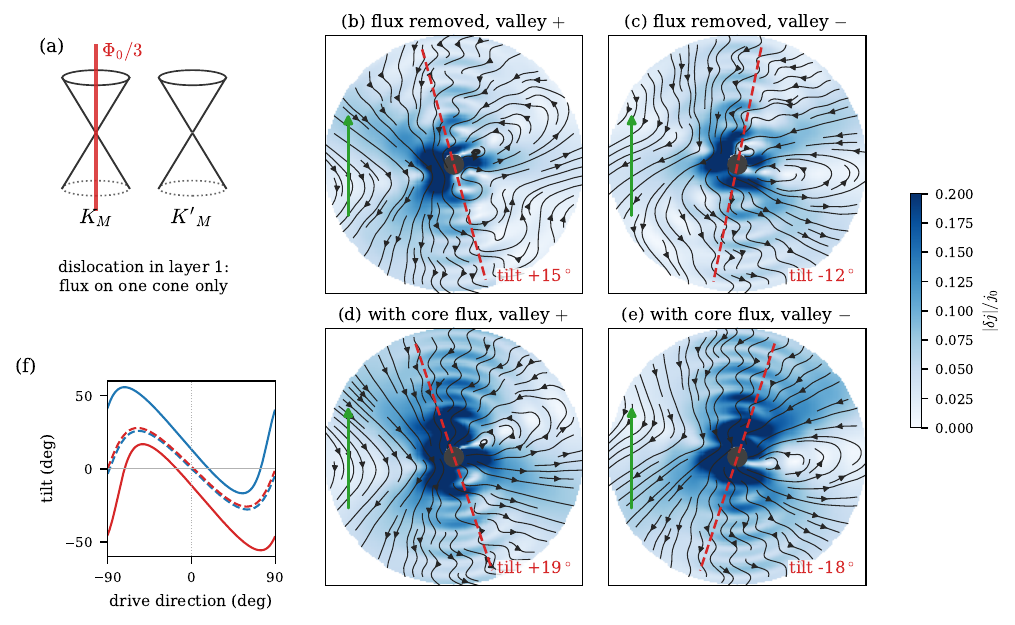}
\caption{What the elastic displacement field and the flux do to the current.
(a) A dislocation in layer~1 threads $\Phi_0/3$ through the moir\'e cone of that layer, $K_M$ in graphene valley $K$; the cone $K'_M$ sees no flux. In valley $K'$ the two corners are exchanged and the flux is $-\Phi_0/3$.
(b)--(e) The extra current $\delta\mathbf j$ that the dislocation adds to a uniform current $j_0$ flowing upward (green
arrow), with the Burgers vector pointing to the right, carried by both moir\'e cones of a graphene valley, at $\theta=2^\circ$ and $k/q=0.1$: point-core predictions at finite density.
Stream lines show its direction, colour its strength; the dashed line marks the net extra current, and the tilt is its
angle from the backward direction. (b), (c) Elastic displacement field only (all smooth fields and the twist texture, core flux
removed), valleys $+$ and $-$: the pseudomagnetic field deforms the pattern differently in the two valleys. (d), (e) With
the core flux. (f) Tilt of the net extra current against the direction of the drive, measured from the drive of
(b)--(e), from the momentum transfer of the full scattering problem ($k/q\to0$); blue: valley $+$, red: valley $-$; dashed: flux removed, solid: with flux. Without the flux the tilt nearly
averages out over drive directions; the flux adds a tilt of fixed sign. Lengths in units of $1/k$; the dark disk marks the core
region.}
\label{fig:flow}
\end{figure*}

\emph{Equation and isotropic solution.} For transport by a dilute density $n_d$ of dislocations the smooth fields of each
dislocation act within its own scattering region, so their effect is contained in its cross section. On scales larger
than that region Eq.~\eqref{eq:main-boltzmann} then reduces, to linear order in $\mathbf E$ and without the side jump,
to its collision integral, with rates $w(\theta'\!\leftarrow\!\theta)=n_dv_*|f(\theta'\!\leftarrow\!\theta)|^2$ given by
the differential cross section $|f|^2$ of one dislocation, including its forward-interference part, which carries the
skew of the flux and is kept exactly by the difference form of Sec.~\ref{sec:S-onsager}. For a rotationally symmetric scatterer $f(\theta)=(2\pi ik)^{-1/2}\sum_m(e^{2i\delta_m}-1)
e^{im\theta}$, which gives Eq.~\eqref{eq:main-phases}; for the flux alone $\delta_m=\frac\pi2(|j|-|j-\Phi/\Phi_0|)$ with
$j=m+\frac12$, as in Eq.~\eqref{eq:main-ab}. Projecting on
the first harmonics, as in Ref.~\cite{Messica2023}, the relaxation rates are $1/\tau_\parallel=n_dv_*\sigma_\parallel$ and
$1/\tau_\perp=n_dv_*\sigma_\perp$, and with the density of states $\nu=k/2\pi\hbar v_*$ per spin and cone,
\begin{equation}
\rho_{xx}=\frac{h}{e^2}\,\frac{2n_d}{k}\,\sigma_\parallel,\qquad \rho_{yx}=-\rho_{xy}=\frac{h}{e^2}\,\frac{2n_d}{k}\,\sigma_\perp
\end{equation}
per spin and cone, with $E_i=\rho_{ij}j_j$ (conductivities of different cones and spins add). With $k\sigma=c$ a number, $\rho\propto n_d/k^2\propto n_d/n$.
For one dislocation in a clean sample the same cross sections give the momentum absorbed by the defect, $\mathbf F\propto
(\sigma_\parallel\hat{\mathbf e}+\sigma_\perp\hat{\mathbf z}\times\hat{\mathbf e})$ for a drift along $\hat{\mathbf e}$. For a point
core at $2^\circ$ and $k/q=0.1$, averaged over drive directions, the net extra current of both cones is tilted by about
$18^\circ$ in the maps and $19.5^\circ$ from the momentum transfer at $k/q\to0$ [Fig.~\ref{fig:flow}(f)].

\emph{Anomalous terms.} Besides the skew part of $w$, the Boltzmann equation of a spinor problem contains the side jump
(coordinate shift at each collision) and the anomalous distribution and velocity it induces. Their contribution to
$\sigma_{xy}$ does not depend on $n_d$, while the skew contribution grows as $1/n_d$; for dilute strong scatterers, here
$k\sigma_\parallel\approx2$--$5$, skew scattering dominates~\cite{Messica2023}. The intrinsic contribution is a property of the Fermi sea,
an integral of the Berry curvature over the occupied states; $C_2\mathcal T$ makes the curvature vanish away from the Dirac points, and $\sigma_{xy}$, odd under $C_2\mathcal T$, vanishes, so it is zero.

We compute the coordinate shift~\cite{Sinitsyn2006} from the exact scattering matrix, $\delta\mathbf r(\varphi\!\leftarrow\!\alpha)=\boldsymbol{\mathcal
A}(\varphi)-\boldsymbol{\mathcal A}(\alpha)-(\nabla_{\mathbf k'}+\nabla_{\mathbf k})\arg f(\varphi\!\leftarrow\!\alpha)$, with the Berry
connection $\boldsymbol{\mathcal A}=-\hat{\boldsymbol\theta}/2k$ of the spinors $(1,\xi e^{i\theta})/\sqrt2$ in which the
amplitude is evaluated; for a point core the scattering is scale free and only the angular derivatives contribute. As a
measure we use $Y_\perp=k^2\langle\int d\varphi\,\frac{w}{n_dv_*}\,\delta\mathbf r\cdot(\hat{\mathbf z}\times\hat{\mathbf k}_\alpha)\rangle_\alpha$, the
transverse shift weighted by the cross section and averaged over incidence. For the flux alone the amplitude depends only on
$\varphi-\alpha$ and is real in the symmetric gauge, so $\delta\mathbf r=0$ off the forward direction; numerically $|Y_\perp|\le0.02$. The forward direction, where the Aharonov--Bohm amplitude is singular, is not covered by this statement; it is treated through the difference kernel of the cross sections, and there the flux produces its skew, Eq.~\eqref{eq:main-ab}. The smooth fields
give a nonzero shift that grows roughly logarithmically with their extent $R$, as for a Coulomb scatterer: at $2^\circ$,
$Y_\perp=-0.04,-0.10,-0.15$ (flux and dipole) and $0.82,1.09,1.35$ (all fields) for $kR=5,10,20$. These values are accurate
only to about a factor of two, because the forward region of the amplitude of the $1/r$ fields is not resolved by this angular
integration (the same integration misses $k\sigma_\perp$ by $+17\%$ with the dipole and by up to $-63\%$ with all
fields). In a sample the extent is cut off by
screening, by the sample size or by the distance between dislocations. For one dislocation the shift is a lateral
displacement of the order of $Y_\perp/k$, below the wavelength; for a dilute ensemble its contribution to $\sigma_{xy}$ is
smaller than the skew contribution by a factor of order $1/k\ell$, up to the logarithm.

\emph{Anisotropic kernel.} The smooth fields make $w$ depend on both angles, not only on their difference. We write the
collision integral in angular harmonics, in the difference form of Sec.~\ref{sec:S-onsager} (the forward singularity of the
flux cancels), and keep all harmonics. Two limits matter: dislocations that dominate the scattering (full inverse of the
collision operator) and dislocations added to other scattering (the extra resistivity is the momentum-transfer tensor $M$).
Averaging the kernel over the three orientations of $\mathbf b$ makes the response isotropic. Checks: for an isotropic
kernel the solution reproduces $k\sigma_\parallel$ and $k\sigma_\perp$ of Eq.~\eqref{eq:main-phases} exactly (flux alone:
$1.5$ and $0.866$); solving the other valley directly, $M^{(-)}=M^{(+){\rm T}}$ to $10^{-6}$--$10^{-8}$ with all fields and the
core.

The Boltzmann equation also predicts the far field of the extra current of one dislocation in a clean sample: radial,
$kr\,\delta j_r(\varphi)=\pi^{-1}\int d\alpha\,W(\varphi\leftarrow\alpha)\cos(\alpha-\varphi_E)$, where the kernel $W$ here includes the diagonal loss term (gain minus loss), with no
azimuthal component at order $1/r$ once the electrons have left the region of the smooth fields. We compare it with the current computed from the scattering states. For the flux
alone the radial current agrees to $9$--$15\%$ at $kr=3$--$5$, $2$--$3\%$ at $kr=10$--$20$ and $0.4\%$ at $kr=60$. The exact
current also has an azimuthal component of the same magnitude, $kr\,\delta j_\varphi=a(\varphi)\cos2kr+b(\varphi)\sin2kr$ (fit
residual $5\times10^{-4}$), whose average over a period is $0.8\%$ of the radial flow: an interference between the incident and
the backscattered waves, the current analogue of Friedel oscillations, which the Boltzmann equation does not contain.

With the smooth fields the agreement sets in much later: the radial mismatch is $59\%$ at $kr=10$ and $14\%$ at $kr=60$
for fields switched off beyond $kR=20$--$40$, and averaging over a period of $2kr$ does not remove it. Outside the field
region it grows with the extent $R$ of the fields (at $kr=60$: $3.4\%$, $5.3\%$, $14\%$ for $kR=10,20,40$) and roughly
follows the Fresnel number $kR^2/r$: the fields act by diffraction. A semiclassical Boltzmann equation with the fields as
forces, $H=\hbar v_*|\mathbf k-\mathbf A|+U$ outside a radius $kr=3$ and the scattering matrix inside, improves the
agreement for the dipole but overestimates the bending by the gauge field. Classical trajectories need a field strength
$g\gg1$ in units of $\hbar v_*/r$, the analogue of the Bohr criterion for Coulomb scattering, whereas $g\approx0.1$--$0.3$ at
$2^\circ$; with the gauge field multiplied by $8$ ($g\approx2.3$) the semiclassical equation does better than the
collision kernel alone ($39\%$ against $96\%$ mismatch at $kr=10$). Corrections from the spinor structure (side jump,
interband coherence) are bounded by the residual for short-range fields, $\lesssim2$--$4\%$. The transport coefficients
therefore follow from the Boltzmann equation, while the current pattern within the Fresnel distance of the strained region
is a wave phenomenon and is computed from the scattering states (Fig.~\ref{fig:S-boltzmann}).

\section{Atomistic model of the dislocation core}
\label{sec:S-core}
In this section we model the core atomistically to see what a real core does: how strongly it scatters, how much it mixes the cones and the valleys, and down to which density the flux decides the deflection.
\emph{Why the core matters.} For a flux $\Phi=\Phi_0/3$ the channel $j=1/2$ has two square-integrable solutions at the
origin (Sec.~\ref{sec:S-phases}). In the simplest model the core is a boundary condition $g/f=i\tan(\gamma/2)$ imposed on
all channels at the core radius $r_c$, two real parameters $(r_c,\gamma)$, $\gamma\in(-\pi,\pi]$; it is a two-parameter slice
of the general description by phases.
Its effect decays only as $(kr_c)^{1/3}$, and for a moir\'e dislocation $r_c\sim L_M$, so $kr_c\approx0.4$ at $k/q=0.1$. In
this regime the Hall angle depends on $\gamma$ and changes sign within the family (Table~\ref{tab:S-gamma}). The values in
Sec.~\ref{sec:one-dislocation} use a point core, $kr_c=10^{-5}$, $\gamma=\pi/2$.
\begin{table}[h]
\centering
\caption{Hall angle of the flux cone at $2^\circ$, $k/q=0.1$ (all smooth fields and texture) versus the core boundary
condition, for three core radii.}
\label{tab:S-gamma}
\begin{tabular}{lcccccccc}
\hline
$\gamma/\pi$ & 0 & 0.25 & 0.5 & 0.583 & 0.667 & 0.75 & 0.833 & 0.917\\
\hline
$kr_c=10^{-5}$ & 22 & 22 & 21 & 20 & 20 & 19 & 16 & 1\\
$kr_c=0.1$ & 15 & 8 & $-10$ & $-15$ & $-17$ & $-17$ & $-13$ & 1\\
$kr_c=0.42$ & 8 & 0 & $-18$ & $-23$ & $-28$ & $-28$ & $-1$ & 6\\
\hline
\end{tabular}
\end{table}

\begin{figure}[!t]
\centering
\includegraphics[width=\textwidth]{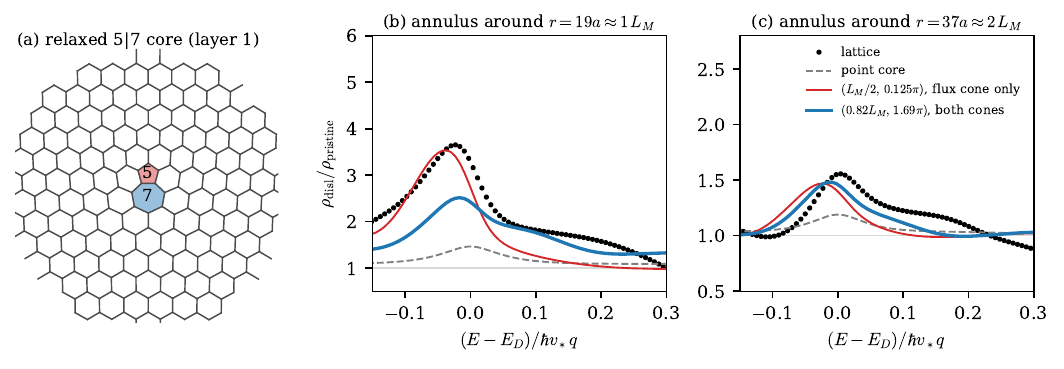}
\caption{Atomistic dislocation core. (a) The relaxed $5|7$ core in layer~1; the Burgers vector points to the right. (b), (c) Ratio of the local density of states
of the dislocated and pristine flakes, averaged over annuli one moir\'e period wide around $r\approx L_M$ and $2L_M$, against
energy: lattice model (dots), continuum model with a point core (dashed), with one boundary condition for both cones fitted
to the density of states and the packet deflections together (blue), and with the best fit to the density of states alone,
which leaves the other cone without a core (red); the labels give $(r_c,\gamma)$. The density of states requires a core of finite size; it does not fix the
scattering (Sec.~\ref{sec:S-lattice}).}
\label{fig:S-core}
\end{figure}

\emph{Lattice model.} To model a realistic core we use a tight-binding model of TBG with a real $5|7$ dislocation. Layer~2
is pristine graphene rotated about a hexagon centre (which keeps $C_{2z}$). Layer~1 contains an edge dislocation with
$\mathbf b=\mathbf a_1$, built from the isotropic elastic displacement (Volterra cut), with the core position chosen so that
every atom is threefold coordinated, and relaxed locally with bond and angle springs: the core is one pentagon and one
heptagon, with bond lengths within $10\%$ of the ideal value [Fig.~\ref{fig:S-core}(a)]. Intralayer hopping depends on the
bond length, $t(d)=-t\,e^{-3.37(d/a-1)}$~\cite{Pereira2009}, which includes the atomic pseudo-gauge field. Interlayer hopping is a Gaussian of
the in-plane distance, $t_0e^{-(\rho/\rho_0)^2}$ with $\rho_0=0.5\sqrt3a$, whose first-star Fourier component sets the tunneling.
To keep the size manageable the model uses a larger twist, $3.15^\circ$, with the tunneling increased so that
$\alpha=0.308$, the value of $2^\circ$; the continuum physics depends only on $\alpha$. Validation on commensurate cells:
decoupled layers give $v=v_F$ exactly; with tunneling the moir\'e velocity is $0.362$, $0.371$, $0.375$, $0.379\,v_F$ at
$4.41^\circ$, $3.15^\circ$, $2.45^\circ$, $1.70^\circ$, converging to the continuum value $0.387\,v_F$. The real core
automatically contains intervalley and inter-cone scattering.

\emph{Local density of states.} We compute the local density of states of a flake of radius $180\sqrt3a$ ($4.3\times10^5$
sites) by the kernel polynomial method~\cite{Weisse2006} (Jackson kernel, $5000$ moments, common spectral scale for the dislocated and
pristine flakes), averaged with random phases over annuli one moir\'e period wide. The width matters: the dislocation shifts
the moir\'e pattern by $\mathbf b_M\varphi/2\pi$ around the core, so thin rings sample AA and AB regions differently in the
two flakes. The pristine reference has the same layer-1 lattice translation. Figure~\ref{fig:S-core}(b,c) shows the ratio of
the dislocated to the pristine density of states.

\emph{Comparison with the continuum model.} The continuum density of states (smooth fields at $\alpha=0.3175$), $\rho/\rho_0=\langle|\psi_\alpha|^2\rangle_\alpha$
for scattering states normalized to unit incident density, summed over both cones and broadened with the same kernel, is
computed for $\gamma$ over its full range and $r_c=10^{-4}a$, $L_M/2$, $L_M$. Energies below the Dirac point follow from
$\psi(-E;U,\gamma)=\sigma_z\psi(E;-U,-\gamma)$: $\sigma_z$ anticommutes with the kinetic and texture terms and commutes
with the scalar potential, and since it reverses $g$ it maps the boundary condition $g/f=i\tan(\gamma/2)$ to $-\gamma$. The
hole side is therefore computed with the scalar potential reversed and the core parameter $-\gamma$. A point core gives at most a $50\%$ enhancement and cannot
reproduce the lattice. Finite cores can: on a grid of step $\pi/8$ in $\gamma$, the best fits are
$(r_c,\gamma)=(L_M/2,0.125\pi)$ and $(L_M/2,1.125\pi)$, with rms deviations $0.24$ and $0.26$ outside the core region,
followed by $(L_M,0.25\pi)$ and $(L_M,1.25\pi)$ ($0.31$, $0.32$). In these fits the core is a strong scatterer, with
$k\sigma_\parallel=2.8$--$3.5$ for the flux cone (point core: $2.6$). These fits leave the cone from layer~2 without a core
($\gamma=\pi/2$). Given the same boundary condition as the flux cone, as for the transport below, the density of states is
fitted by $(r_c,\gamma)=(0.82L_M,1.69\pi)$ with rms deviation $0.31$, and on a grid of step $\pi/16$ and $r_c=L_M/2$,
$0.82L_M$, $L_M$ the best fits reach $0.14$--$0.23$ when the cone from layer~2 has a slightly different $\gamma$
($1.75$--$1.81\pi$). The core $(0.82L_M,1.69\pi)$ misses the height of the peak near the Dirac point at $r\approx L_M$ [Fig.~\ref{fig:S-core}(b)].

\begin{figure}[h]
\centering
\includegraphics[width=\textwidth]{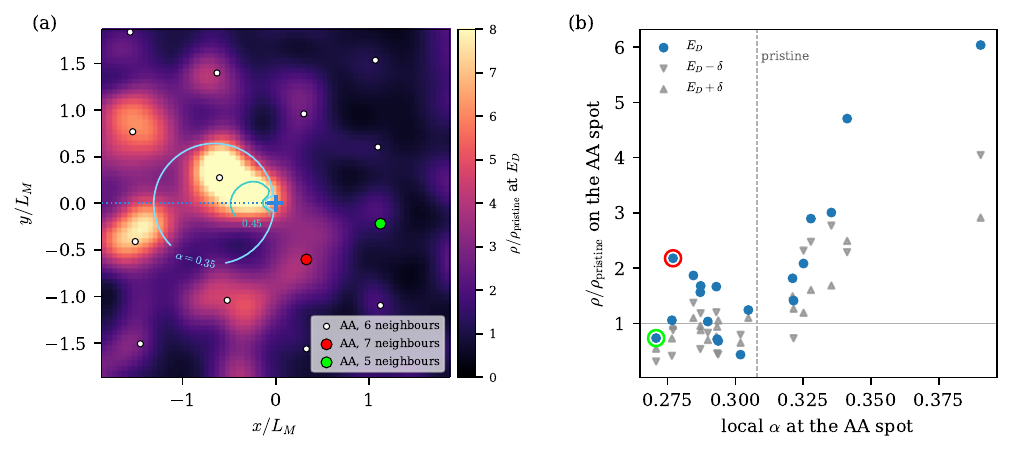}
\caption{The core on the moir\'e scale (lattice model, $3.15^\circ$, $\alpha=0.308$; Burgers vector along $+x$). (a) Local density of states at the Dirac
energy, dislocated over pristine flake (smoothed over $0.16L_M$; noise $25\%$), with the AA spots of the dislocated flake
coloured by their number of Delaunay neighbours: the moir\'e $5|7$ pair is red and green. Cross: the atomic $5|7$ core;
dotted: the Volterra cut; contours: local $\alpha=0.35$ and $0.45$ from the local twist and strain. (b) The same ratio on each
AA spot (disk of radius $0.16L_M$) against its local $\alpha$, at the Dirac energy and at $\pm\delta$, $\delta=0.1\,\hbar v_*q$;
circles: the sevenfold (red) and fivefold (green) spots. The enhancement follows the local twist, not the moir\'e defect.}
\label{fig:S-moire-core}
\end{figure}

\emph{The core on the moir\'e scale.} The atomic $5|7$ pair becomes a $5|7$ pair of the moir\'e lattice. We locate the AA
spots as maxima of the fraction of layer-1 atoms eclipsed by a layer-2 atom. In the pristine flake every interior AA spot
has six Delaunay neighbours; in the dislocated flake one spot has seven ($r=0.69L_M$) and one has five ($r=1.15L_M$). Their
positions follow from the moir\'e phases $(R_\theta\mathbf G-\mathbf G)\cdot\mathbf r+\mathbf G\cdot\mathbf u(\mathbf r)$,
with $\mathbf G$ the reciprocal vectors of layer~1 and $\mathbf u$ the Volterra displacement, to within $0.01L_M$ at all
radii. Electronically, however, the moir\'e defect is not special. We map the density of states at the Dirac energy with
random vectors restricted to square patches of side $0.44L_M$ ($3\times3$ colouring, so that patches probed together are at
least two patch widths apart); after smoothing over $0.16L_M$ the noise, estimated from two independent halves of the
vectors, is $25\%$ [Fig.~\ref{fig:S-moire-core}(a)]. The enhancement sits on the ordinary AA spots on the side of reduced
twist, out to about $2L_M$, and not on the fivefold and sevenfold spots. Spot by spot it follows the local $\alpha$, obtained
from the local moir\'e wavevectors $R_\theta\mathbf K-(1+\nabla\mathbf u)^{-T}\mathbf K$ (correlation $0.83$ over 19
spots, Fig.~\ref{fig:S-moire-core}(b)). It grows with the local $\alpha$ up to a factor of six, at the Dirac energy and on
both sides of it, as expected for a lower velocity rather than a shifted Dirac point; spots with $\alpha<0.31$ stay within a
factor of about two of the pristine value. The sevenfold spot ($2.2$ at the Dirac energy only) and the fivefold spot ($0.7$)
do not stand out from their neighbours of similar $\alpha$. Down to the AA spot nearest the core ($0.66L_M$), the
density of states is therefore set by the smooth texture of the local twist, which the continuum model contains; the
boundary condition at $r_c\approx0.8L_M$ describes what is left inside.

\emph{What the density of states does not fix.} The density of states is equal in the two valleys, whereas the transverse
response is odd, so the density of states cannot fix the sign of the skew: within the family, $\gamma$ and $\gamma+\pi$ fit
almost equally well, and the Hall angle of the flux cone changes sign within one or two grid steps of the best fits
(Table~\ref{tab:S-gamma}). A direct test of the sign needs an observable odd under time reversal within one valley. We use
transport itself.

\emph{Direct lattice transport.} From here on $a$ denotes the graphene lattice constant, not the C--C distance. In the same scaled model ($3.15^\circ$, $L_M=18.2a$), on a flake of radius $600a$
($4.7\times10^6$ sites), we prepare a wave packet in graphene valley $K$ of layer~1, i.e.\ on the flux cone: a Gaussian of
width $100a$ with momentum $k\hat{\mathbf e}$, $k/q=0.3$, projected onto the upper moir\'e band at $E_D+\hbar v_*k$ by a
Chebyshev Gaussian filter of width $0.25\hbar v_*k$, and started $250a$ from the core. It is evolved by Chebyshev
propagation, and we record the velocity $\langle i[H,\mathbf r]\rangle$. In the pristine flake the velocity stays constant to
$10^{-4}$ until the packet reaches the edge; because of trigonal warping, strong at this density, it points $6$--$20^\circ$
away from $\hat{\mathbf e}$, so each packet is aimed along its pristine drift to hit the core. The change of the velocity
relative to the pristine packet, once the packet is about $150a$ past the core, is ($v_*=0.321\,ta/\hbar$; $\alpha$
measured from $\mathbf b$; $\Delta v_\perp>0$ in the sense of the deflection by the flux alone):
\begin{center}
\begin{tabular}{lcccc}
\hline
$\alpha$ & $0^\circ$ & $90^\circ$ & $180^\circ$ & $270^\circ$\\
\hline
$\Delta v_\parallel/v_*$ & $-0.44$ & $-0.49$ & $-0.19$ & $-0.22$\\
$\Delta v_\perp/v_*$ & $-0.16$ & $+0.01$ & $+0.26$ & $-0.01$\\
deflection & $-20^\circ$ & $+1^\circ$ & $+54^\circ$ & $-3^\circ$\\
\hline
\end{tabular}
\end{center}
The deflection for one direction is dominated by a part that is odd under $\alpha\to\alpha+\pi$. This is mostly
kinematic: the packet measures a change of velocity, and on the trigonally warped Fermi contour the velocity is not
parallel to the momentum. By the Onsager relations (Sec.~\ref{sec:S-onsager}) the Hall part is the average over
directions, $\theta_H=\arctan(\langle\Delta v_\perp\rangle/\langle-\Delta v_\parallel\rangle)$. Four directions resolve it
only up to the fourth angular harmonic, so we add the four diagonal directions, and repeat the calculation at $k/q=0.2$
and for the cone from layer~2. With the sign of the flux counted positive:
\begin{center}
\begin{tabular}{lcccc}
\hline
& flux cone, $k/q=0.3$ & flux cone, $k/q=0.2$ & other cone, $k/q=0.3$ & other cone, $k/q=0.2$\\
\hline
lattice (8 directions) & $10.6^\circ$ & $13^\circ$ & $-13^\circ$ & $-11^\circ$ to $-13^\circ$\\
\hline
\end{tabular}
\end{center}
The flux cone is deflected with the sign of the flux; the cone from layer~2, which has no flux, with the opposite sign
and a comparable magnitude. The run at $k/q=0.2$ on the other cone uses packets of width $150a$ instead of $100a$. These
densities are above those of the main text. A packet is only a few moir\'e periods wide, so its
deflection is not the Hall angle of a plane wave; Sec.~\ref{sec:S-lattice} compares the two on equal terms.

\emph{Skew scattering by the core itself.} A finite core also skews the cone without flux. The boundary condition
$g/f=i\tan(\gamma/2)$ breaks the sublattice symmetry, as the five- and seven-membered rings of a $5|7$ core do, and with it the antiunitary
symmetry of a single linearized cone; it then produces a transverse cross section without any flux, which reverses under
$\gamma\to\gamma+\pi$ and between the valleys. For the bare cone without flux at $\gamma=\pi/2$:
\begin{center}
\begin{tabular}{lccccc}
\hline
$kr_c$ & $0.025$ & $0.05$ & $0.1$ & $0.21$ & $0.42$\\
$k\sigma_\perp$ & $0.000$ & $0.004$ & $0.03$ & $0.24$ & $0.93$\\
\hline
\end{tabular}
\end{center}
It grows steeply with $kr_c$, while the skew of the flux cone, $k\sigma_\perp\approx1$, is scale free. The flux therefore
dominates the skew for $kr_c\lesssim0.1$, and at $kr_c\approx0.4$, a core of radius $L_M$ at $k/q=0.1$, the two are
comparable. For continuum cores of the size of the moir\'e period ($2^\circ$, $k/q=0.1$, all
fields and texture; $c=k\sigma_\parallel+ik\sigma_\perp$; the last four are the fits to the density of states):
\begin{center}
\begin{tabular}{lccc}
\hline
core & flux cone & other cone, same $\gamma$ & other cone, $\gamma+\pi$\\
\hline
point core & $2.6+1.0i$ & $0.33+0.01i$ & $0.33+0.01i$\\
$0.82L_M$, $1.69\pi$ & $2.73+0.93i$ & $1.65-0.31i$ & $1.65+0.32i$\\
$L_M$, $1.63\pi$ & $2.77+0.95i$ & $2.03-0.57i$ & $2.03+0.57i$\\
\hline
\multicolumn{4}{l}{density of states alone:}\\
$L_M/2$, $0.125\pi$ & $2.88+0.52i$ & $2.84+0.50i$ & $2.90-0.50i$\\
$L_M/2$, $1.125\pi$ & $2.78+0.24i$ & $2.90-0.50i$ & $2.84+0.50i$\\
$L_M$, $0.25\pi$ & $3.13+0.00i$ & $3.77+1.68i$ & $3.80-1.68i$\\
$L_M$, $1.25\pi$ & $2.85+0.27i$ & $3.80-1.68i$ & $3.77+1.68i$\\
\hline
\end{tabular}
\end{center}
The other cone sees a core of its own, whose parameter the density of states alone does not determine; depending on it, its
skew adds to or cancels that of the flux cone. For a core of the size of the moir\'e period the Hall response at
$k/q=0.1$ is therefore not a signature of the flux alone. What distinguishes the flux is that it dominates the
scale-invariant part of the skew: its contribution to the Hall angle stays finite as the density is lowered, while that of
the core fades. How low the density has to be is a property of the real core, which we now compute.

\subsection{Scattering matrix of the lattice core}\label{sec:S-lattice}
Here we obtain the scattering matrix of the $5|7$ dislocation directly from the lattice model, with no assumption about the core.

\emph{Method.} The lattice model is that of the previous paragraphs ($3.15^\circ$, $\alpha=0.308$, $L_M=18.2a$). On a flake of radius $120a$ ($2.0\times10^5$ sites) we solve $(H-E-i\Gamma)\psi=s$ for $52$
sources $s$ on a ring at $0.76$ of the radius (two layers, two sublattices, thirteen angular momenta), with an absorbing layer $\Gamma(r)$ at the rim, by
direct factorization and iterative refinement to a relative residual below $10^{-8}$. From $\psi$ we extract the smooth envelopes
of both moir\'e cones; the envelopes of the other graphene valley follow from $\psi^*$, since $H$ is real. In windows
between $1.5L_M$ and $3.5L_M$ they are fitted by the solutions of the continuum model, with the flux and all smooth fields,
at the same energy. In each channel the solutions come in pairs, regular and singular at the origin. The core enters only through the linear relation between singular and regular amplitudes, a matrix that contains
the core phases, the conversion between the cones and the scattering between the valleys. With this matrix
the continuum equations are integrated outward to the scattering matrix. The momentum transfer includes all outgoing
electrons, in both cones and both valleys.

Current conservation and time reversal restrict the matrix. We do not impose them in the fit but project onto them
afterwards, so the size of the violation tests the extraction. It is $9$--$33\%$ of the matrix at $k/q\le0.05$ and $8$--$64\%$ at $0.1$; the valley block obeys time reversal to $3$--$13\%$ at the
three lower densities and to $28\%$ or better at $0.1$. The fit leaves $20$--$37\%$ of the singular
amplitudes unexplained at the three lower densities and $21$--$60\%$ at $0.1$. The angles are more stable than these numbers suggest: six
choices of window and of the number of waves change the Hall angle by at most $1^\circ$ at $k/q\le0.05$ and by up to $4^\circ$ at $0.1$. Three further tests at all ten
positions: (a) imposing current conservation and time reversal inside the fit, instead of projecting afterwards, changes the averages by at most $0.4^\circ$; (b) fits to a random half of
the solutions scatter by at most $0.7^\circ$ for any position at $k/q\le0.02$ and $1.0^\circ$ at $0.05$; their relative misfit on the half not used is on average $0.35$, $0.35$, $0.36$ and $0.54$
at the four densities; (c) moving the window outward, up to $4L_M$, raises the averages at $k/q=0.01$, $0.02$ and $0.05$ from $21.0^\circ$, $16.6^\circ$, $7.4^\circ$ to at most $22.0^\circ$, $18.0^\circ$,
$9.4^\circ$; at $0.1$ the average ranges from $-0.6^\circ$ to $4.6^\circ$, consistent with zero. At $k/q\le0.02$ every position keeps the sense of the flux in every variant; the weakest one,
$6.7^\circ$ at $0.02$, ranges from $5.8^\circ$ to $9.0^\circ$. All variants use the same continuum waves outside, so an error of the continuum model is not included. At the two lowest densities the wavelength exceeds the flake: there the lattice determines the core matrix close to the Dirac
energy, and the dependence on density comes mostly from the continuum waves outside.

\begin{figure}[t]
\centering
\includegraphics[width=0.5\textwidth]{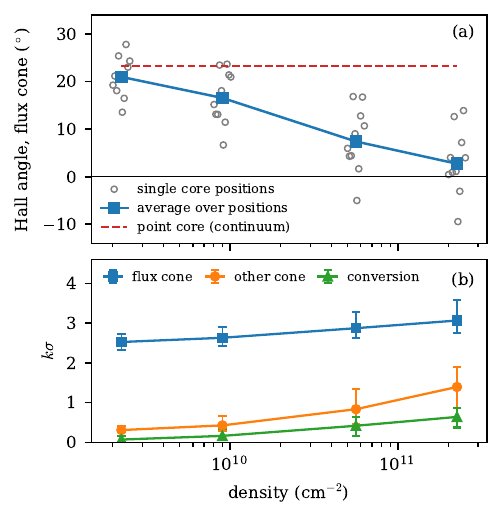}
\caption{The real core at different densities. Scattering by a $5|7$ dislocation from the atomistic lattice model, without displacement field, for ten
positions of the core in the moir\'e cell. (a) Hall angle of the flux cone (positive: sense of the flux) for single positions (circles) and averaged over them
(squares); dashed: continuum model with a point core. (b) Momentum relaxation of the flux cone and of the other cone,
and conversion from the flux cone into the other, as cross sections times $k$; bars: range over the positions. Densities are
those at $2^\circ$ with the same $k/q$.}
\label{fig:lattice}
\end{figure}

\emph{Position of the core.} The atomic core can sit anywhere in the moir\'e cell. We shift layer~2 rigidly, which moves
the core in the cell without changing it, and use ten positions, two interleaved sets of five that each sample the cell
evenly. Angles are labelled by the valley of the incoming electrons; the momentum transfer counts the outgoing electrons of both valleys. Averages are taken over the complex momentum transfer $c=k\sigma_\parallel+ik\sigma_\perp$, not over angles. The velocity
texture outside the core is left out here (see the checks), so that the scattering matrix is exactly unitary. With densities quoted for $2^\circ$ at the same $k/q$ (Fig.~\ref{fig:lattice}):
\begin{center}
\begin{tabular}{lcccc}
\hline
$k/q$ & $0.01$ & $0.02$ & $0.05$ & $0.1$\\
density (cm$^{-2}$) & $2\times10^9$ & $9\times10^9$ & $6\times10^{10}$ & $2\times10^{11}$\\
\hline
Hall angle, flux cone, average & $21.0^\circ$ & $16.6^\circ$ & $7.4^\circ$ & $2.7^\circ$\\
\quad the two sets of five & $21.1^\circ$, $20.9^\circ$ & $16.5^\circ$, $16.6^\circ$ & $8.0^\circ$, $6.8^\circ$ & $3.5^\circ$, $2.0^\circ$\\
\quad single positions & $14^\circ$ to $28^\circ$ & $7^\circ$ to $24^\circ$ & $-5^\circ$ to $17^\circ$ & $-9^\circ$ to $14^\circ$\\
Hall angle, both cones, average & $18.9^\circ$ & $14.1^\circ$ & $4.8^\circ$ & $1.2^\circ$\\
Hall angle, flux cone, point core & $23.3^\circ$ & $23.3^\circ$ & $23.3^\circ$ & $23.3^\circ$\\
$k\sigma_\parallel$, flux cone (point core) & $2.5$ ($2.5$) & $2.6$ ($2.5$) & $2.9$ ($2.5$) & $3.1$ ($2.5$)\\
$k\sigma_\parallel$, other cone (point core) & $0.3$ ($0.2$) & $0.4$ ($0.2$) & $0.8$ ($0.2$) & $1.4$ ($0.2$)\\
conversion flux cone $\to$ other cone, $k\sigma$ & $0.07$ & $0.16$ & $0.42$ & $0.64$\\
scattering into the other valley, $k\sigma$ & $0.0$--$0.2$ & $0.0$--$0.35$ & $0.0$--$0.35$ & $0.0$--$0.4$\\
\hline
\end{tabular}
\end{center}
At $k/q\le0.02$ every position gives the sense of the flux. At $0.05$ nine of ten do. At $0.1$ the sign depends on the
position, and the average is too close to zero for its sign to be determined with certainty.
Toward zero density the average approaches the point-core value: at $k/q=0.01$ it is within about $2^\circ$ of it, and the spread over the
positions narrows. An estimate of the limit itself agrees: with the core matrix taken from the lattice solution at the Dirac energy, for the
same ten positions, the waves outside at $k/q=10^{-3}$ give $24^\circ$ on average ($22^\circ$ to $28^\circ$ for single positions), against
$23^\circ$, and the conversion between the cones is negligible. This estimate neglects the energy dependence of the core, so it holds only in the
limit $k\to0$ and not at the densities of the table.

\emph{Interlayer potential.} For the two limits of Fig.~\ref{fig:main-switch} the potentials $\pm U/2$ are put on the two layers of the
lattice itself, with $|U|$ chosen such that the Fermi energy lies at the Dirac point of one cone while the other is filled to
$k/q=0.030$ ($10^{10}\,$cm$^{-2}$ at $2^\circ$). In units of $\hbar v_Fq$ this potential, $0.0502$, agrees with the continuum value, $0.0510$. The lattice waves are fitted by the
continuum waves of both cones at their shifted Dirac energies, with the bias-induced fields of Sec.~\ref{sec:S-current-flux-removed} outside the core. The empty cone has only decaying waves at the
Fermi energy; they are kept in the fit but carry no current away. For the same ten positions:
\begin{center}
\begin{tabular}{lcc}
\hline
filled cone & dislocated layer's (flux) & pristine layer's\\
\hline
Hall angle, average & $22.8^\circ$ & $2.5^\circ$\\
\quad the two sets of five & $23.2^\circ$, $22.4^\circ$ & $2.6^\circ$, $2.5^\circ$\\
\quad single positions & $14^\circ$ to $32^\circ$ & $1^\circ$ to $4^\circ$\\
Hall angle, point core & $23.1^\circ$ & $2.9^\circ$\\
$k\sigma_\parallel$, average (point core) & $2.49$ ($2.49$) & $0.27$ ($0.24$)\\
\hline
\end{tabular}
\end{center}
The average is that of a point core, although single positions still differ by up to $9^\circ$. Without field the same cone gives $16.6^\circ$ at a slightly lower density; the difference is mainly the conversion, which the field closes. Checks: closing one cone by hand in
the field-free calculation gives $20.8^\circ$ and $3.4^\circ$, close to the direct result; the choice of windows and waves changes
the angle of a single position by at most $1^\circ$; and removing or reversing the bias-induced fields outside the core changes it by less than $1^\circ$
(tested for one position). The quality of the fits is that of the field-free runs at low density. Fields between the limits were not computed.

\emph{Checks.} (i) With the layers decoupled, the same procedure at $k/q=0.1$ gives a Hall angle of $17.6^\circ$ to $18.0^\circ$ where the independent
calculation of the atomic core in single-layer graphene predicts $18.8^\circ$; at $k/q=0.01$, $0.02$ and $0.05$ it gives $22.4^\circ$, $21.5^\circ$ and $19.7^\circ$ against
$22.9^\circ$, $22.1^\circ$ and $20.5^\circ$ (an ideal point core would give $25.0^\circ$ at the lower two). The response of this core is weak and most of the fitted amplitude is residual, so this tests the angle, not the quality of the fit. (ii) A flake of radius $150a$ reproduces the
angles at $k/q=0.02$ to $1^\circ$ for the two positions tested, with a small and with a large angle. (iii) The two sets of five
positions agree to $1.5^\circ$ or better. (iv) With the velocity texture included the averages at $k/q\ge0.02$ change by less than $1^\circ$. That calculation is
less controlled: the projection does not include the contribution of the texture to the current, and unitarity is violated by up to $7\%$, $11\%$ and
$40\%$ at $k/q=0.02$, $0.05$ and $0.1$. (v) Its
coefficients follow from the lattice itself: the clean lattice bands with layer~1 uniformly rotated or sheared give $39.7$ and $31.0$,
against $38.0$ and $25.9$ from Table~\ref{tab:shear} scaled to $3.15^\circ$, with the same signs.

\emph{Other twist angles.} The runs above use $3.15^\circ$. We repeated them at $k/q=0.02$ with the same coupling $\alpha$ at $4.5^\circ$ (flake radius $84a$) and at the angle of the
main text, $2^\circ$ ($165a$, the largest we can solve, $5.8L_M$). A run at $3.15^\circ$ with the same radius in units of $L_M$ ($105a$) separates the effect of size. One set of five
evenly spaced positions, and in addition the position with the weakest deflection:
\begin{center}
\begin{tabular}{lcccc}
\hline
twist angle & $4.5^\circ$ & $3.15^\circ$ & $3.15^\circ$, small flake & $2^\circ$\\
\hline
Hall angle, flux cone, average of five & $18.3^\circ$ & $16.6^\circ$ & $16.9^\circ$ & $15.2^\circ$\\
\quad single positions & $14^\circ$ to $25^\circ$ & $13^\circ$ to $24^\circ$ & $14^\circ$ to $25^\circ$ & $12^\circ$ to $23^\circ$\\
Hall angle, weakest position & $9.3^\circ$ & $6.7^\circ$ & $4.8^\circ$ & $3.0^\circ$\\
$k\sigma_\parallel$, flux cone & $2.58$ & $2.63$ & $2.62$ & $2.67$\\
$k\sigma_\parallel$, other cone & $0.44$ & $0.44$ & $0.44$ & $0.44$\\
conversion, $k\sigma$ & $0.17$ & $0.17$ & $0.17$ & $0.18$\\
\hline
\end{tabular}
\end{center}
The momentum relaxation and the conversion scale with the moir\'e period within $4\%$ and $6\%$. The deflection keeps the sense of the flux at all computed positions but decreases slowly
with the angle; at $2^\circ$ the average is about $1.5^\circ$ below the value of the scaled model. We have not identified the origin of this drift; because of it the statement holds for the angles computed, $2^\circ$ and above, and should not be extrapolated to smaller ones. The choice of the fit changes the averages by at most $0.6^\circ$.

At $2^\circ$ we also computed all ten positions, without field and at the two limits of the displacement field (filled cone at $k/q=0.030$). These are the squares of
Fig.~\ref{fig:main-switch}. Without field the average for the flux cone is then $14.9^\circ$ ($16.6^\circ$ at $3.15^\circ$). For the total current of the filled cones:
\begin{center}
\begin{tabular}{lcc}
\hline
 & $3.15^\circ$ & $2^\circ$\\
\hline
pristine layer's cone only, Hall angle & $2.5^\circ$ ($1^\circ$ to $4^\circ$) & $2.7^\circ$ ($1.5^\circ$ to $3.5^\circ$)\\
no field, Hall angle & $14.1^\circ$ ($6^\circ$ to $20^\circ$) & $12.6^\circ$ ($2^\circ$ to $20^\circ$)\\
dislocated layer's cone only (flux), Hall angle & $22.8^\circ$ ($14^\circ$ to $32^\circ$) & $21.1^\circ$ ($10^\circ$ to $32^\circ$)\\
resistance relative to zero field, the two limits & $0.18$, $1.63$ & $0.17$, $1.63$\\
resistance ratio of the limits & $9.1$ & $9.3$\\
\hline
\end{tabular}
\end{center}
The brackets give the range over the positions. At $2^\circ$ the two sets of five positions agree to $1.6^\circ$. The field switches the deflection and the resistance as at $3.15^\circ$. The position with the weakest
deflection, which without field had dropped to $3.0^\circ$ for the flux cone, returns to $10.9^\circ$ when the other cone is empty: closing
the conversion recovers a large part of the deflection. The size of the flake matters little: at $3.15^\circ$ the smaller flake, tested for three positions, changes the angles of the flux
cone by at most $2^\circ$.

\emph{Why the deflection fades.} At low energy a core couples to a channel $a$ with an amplitude $\propto(kr_c)^{\Delta_a/2}$,
where $\Delta_a$ is the difference of the two exponents of the channel (Sec.~\ref{sec:S-phases}). The phase of the critical channel
therefore scales as $(kr_c)^{\Delta_F}$ with $\Delta_F\approx1/3$, and the probability of conversion between the cones as
$(kr_c)^{\Delta_F+\Delta_O}$ with $\Delta_F+\Delta_O\approx4/3$. In the limit $k\to0$ both vanish, the critical phase last. On the lattice, however,
the critical phase starts small: at the Dirac energy the ratio of the singular to the regular wave of the critical channel at $r=L_M$ is purely imaginary
for a core that conserves current; its signed imaginary part lies between $-0.70$ and $0.26$ over $25$ positions, with average $-0.19$,
while the amplitude of conversion is $0.4$ to $1.3$. Conversion is
then the larger correction at low density. The converted wave ends in the other cone and does not interfere with
the incident one, so it adds momentum relaxation and removes current from the forward interference that gives the flux its
transverse force. The computed conversion grows roughly as $k$ between $k/q=0.01$ and $0.05$ and more slowly above, somewhat more slowly than the asymptotic law.
The size of the core explains why the cones mix strongly and the valleys less: the continuum description fails where the local
twist changes by of order itself, at $r\sim L_M\sim1/q$, so the core supplies momenta of order $q$, which connect the
cones; the valleys are connected only by the atomic core, whose effect depends on where it sits.

To test this we switch off parts of the extracted core matrix, keeping current conservation and time reversal exact. Hall angle of the flux cone,
averaged over the ten positions (one choice of the fit; the point core gives $23.3^\circ$):
\begin{center}
\begin{tabular}{lcccc}
\hline
$k/q$ & $0.01$ & $0.02$ & $0.05$ & $0.1$\\
\hline
full core matrix & $21.0^\circ$ & $16.6^\circ$ & $7.4^\circ$ & $2.4^\circ$\\
no conversion between the cones & $23.3^\circ$ & $20.8^\circ$ & $11.7^\circ$ & $-0.2^\circ$\\
no scattering between the valleys & $22.4^\circ$ & $17.9^\circ$ & $5.7^\circ$ & $7.0^\circ$\\
only scattering within each cone and valley & $24.6^\circ$ & $22.4^\circ$ & $10.6^\circ$ & $7.3^\circ$\\
only conversion & $21.0^\circ$ & $18.8^\circ$ & $12.0^\circ$ & $10.2^\circ$\\
\hline
\end{tabular}
\end{center}
At $k/q\le0.02$ conversion is the main cause: without it most of the loss disappears. At $0.05$ the phase shifts within the flux cone reduce the angle as much
as conversion does, and at $0.1$ removing the conversion does not restore the deflection. The effects do not add. The fall of the angle is mainly a loss of transverse
momentum transfer, $k\sigma_\perp=0.97$, $0.79$, $0.37$ and $0.13$ at the four densities, not a growth of $k\sigma_\parallel$. The loss occurs in the wave that stays in its cone;
the converted wave itself carries almost no transverse momentum ($|k\sigma_\perp|\le0.03$).

\emph{Comparison with the wave packets.} From the scattering matrix we predict what the packets should show. The prediction includes the angular width of the
packet, the velocities of the trigonally warped band measured on the pristine flake, all outgoing cones and valleys, and the overlap
of the initial state with the band. This overlap matters: a packet with equal weight on the two sublattices
is orthogonal to the upper band for one direction of motion ($173^\circ$ and $192^\circ$ for the two cones, close to the direction
$180^\circ$), so there the packet is double-peaked; this explains its large deflection in the table above. At $k/q=0.2$, direction average, sign of the flux positive for both cones:
\begin{center}
\begin{tabular}{lcccc}
\hline
& flux cone, angle & flux cone, $\langle-\Delta v_\parallel\rangle$ & other cone, angle & other cone, $\langle-\Delta v_\parallel\rangle$\\
\hline
wave packets & $13^\circ$ & $0.126$ & $-12^\circ$ & $0.050$\\
from the scattering matrix & $-3^\circ$ to $9^\circ$ & $0.12$--$0.14$ & $-4^\circ$ to $-13^\circ$ & $0.04$--$0.08$\\
point core & $17^\circ$ & $0.084$ & $9^\circ$ & $0.006$\\
\hline
\end{tabular}
\end{center}
(velocities in units of $ta/\hbar$; the ranges are over the choices of the fit). Leaving out the direction $180^\circ$, the changes of the
velocity for single directions correlate with the prediction with a coefficient of $0.9$ on the flux cone and
$0.8$--$0.9$ on the other. The packets thus confirm the signs, the strength of the scattering and its dependence on direction, and exclude a point core, which leaves the other
cone almost undisturbed. They do not fix the angle of the flux cone. At this density the pristine
cones are strongly warped (the velocity varies by a third with direction), while the continuum model outside the core has round
cones; the scattering matrix is therefore not converged at $k/q\gtrsim0.15$, and we quote no Hall angles there.

\emph{Why not a fitted boundary condition.} A single boundary condition $g/f=i\tan(\gamma/2)$, the same for both cones, can be
fitted to the density of states and to the packet deflections together: $(r_c,\gamma)=(0.82L_M,1.69\pi)$ gives all four signs
($4.5^\circ$ rms) and an rms deviation of $0.31$ in the density of states. But it cannot convert one cone into the other, and
its extrapolation fails: at $10^{10}\,$cm$^{-2}$ it gives a Hall angle of about $34^\circ$, above the lattice value for every position of the core. We therefore do not
use it for transport. It shows that a fit at high density does not determine the core at low density.

\emph{Limitations.} (i) In a displacement field the lattice core is computed only at the two limits where one cone is empty,
at one density, and without the velocity texture and the tilt of the cones. (ii) The lattice model is scaled: it uses $3.15^\circ$ with the interlayer coupling of
$2^\circ$. At $k/q=0.02$ the real $2^\circ$ lattice gives a deflection about $1.5^\circ$ smaller, with the same sense (see above); the limits of the
displacement field agree within $2^\circ$ on average (ten positions); the other densities were computed only at $3.15^\circ$. The matching uses the strain parameter of the lattice, $\beta=3.37$; the continuum figures use $\beta=3$. (iii) Neither the lattice nor the continuum model includes relaxation of the moir\'e pattern, out-of-plane buckling,
electron--electron interactions or disorder. (iv) The average over positions assumes that the core is found anywhere in the
moir\'e cell with equal probability; relaxation may favour some positions. We studied one structure of the core, the 5$|$7 pair, and one Burgers vector. (v) For the density of states, the flake radius is $9.9\,L_M$, smaller than the Fermi wavelength at $k/q=0.1$
($15\,L_M$); the finite-size energy $\hbar v_*/R\approx0.024\,\hbar v_*q$ is comparable to the broadening, and the pristine
reference removes only part of it.

\bibliography{tbg_refs,single_dislocation_refs}

\begin{thebibliography}{48}%
\makeatletter
\providecommand \@ifxundefined [1]{%
 \@ifx{#1\undefined}
}%
\providecommand \@ifnum [1]{%
 \ifnum #1\expandafter \@firstoftwo
 \else \expandafter \@secondoftwo
 \fi
}%
\providecommand \@ifx [1]{%
 \ifx #1\expandafter \@firstoftwo
 \else \expandafter \@secondoftwo
 \fi
}%
\providecommand \natexlab [1]{#1}%
\providecommand \enquote  [1]{``#1''}%
\providecommand \bibnamefont  [1]{#1}%
\providecommand \bibfnamefont [1]{#1}%
\providecommand \citenamefont [1]{#1}%
\providecommand \href@noop [0]{\@secondoftwo}%
\providecommand \href [0]{\begingroup \@sanitize@url \@href}%
\providecommand \@href[1]{\@@startlink{#1}\@@href}%
\providecommand \@@href[1]{\endgroup#1\@@endlink}%
\providecommand \@sanitize@url [0]{\catcode `\\12\catcode `\$12\catcode
  `\&12\catcode `\#12\catcode `\^12\catcode `\_12\catcode `\%12\relax}%
\providecommand \@@startlink[1]{}%
\providecommand \@@endlink[0]{}%
\providecommand \url  [0]{\begingroup\@sanitize@url \@url }%
\providecommand \@url [1]{\endgroup\@href {#1}{\urlprefix }}%
\providecommand \urlprefix  [0]{URL }%
\providecommand \Eprint [0]{\href }%
\providecommand \doibase [0]{https://doi.org/}%
\providecommand \selectlanguage [0]{\@gobble}%
\providecommand \bibinfo  [0]{\@secondoftwo}%
\providecommand \bibfield  [0]{\@secondoftwo}%
\providecommand \translation [1]{[#1]}%
\providecommand \BibitemOpen [0]{}%
\providecommand \bibitemStop [0]{}%
\providecommand \bibitemNoStop [0]{.\EOS\space}%
\providecommand \EOS [0]{\spacefactor3000\relax}%
\providecommand \BibitemShut  [1]{\csname bibitem#1\endcsname}%
\let\auto@bib@innerbib\@empty
%</preamble>
\bibitem [{\citenamefont {Cosma}\ \emph {et~al.}(2014)\citenamefont {Cosma},
  \citenamefont {Wallbank}, \citenamefont {Cheianov},\ and\ \citenamefont
  {Fal'ko}}]{Cosma2014}%
  \BibitemOpen
  \bibfield  {author} {\bibinfo {author} {\bibfnamefont {D.~A.}\ \bibnamefont
  {Cosma}}, \bibinfo {author} {\bibfnamefont {J.~R.}\ \bibnamefont {Wallbank}},
  \bibinfo {author} {\bibfnamefont {V.}~\bibnamefont {Cheianov}},\ and\
  \bibinfo {author} {\bibfnamefont {V.~I.}\ \bibnamefont {Fal'ko}},\ }\bibfield
   {title} {\bibinfo {title} {Moir\'e pattern as a magnifying glass for strain
  and dislocations in van der {W}aals heterostructures},\ }\href@noop {}
  {\bibfield  {journal} {\bibinfo  {journal} {Faraday Discuss.}\ }\textbf
  {\bibinfo {volume} {173}},\ \bibinfo {pages} {137} (\bibinfo {year}
  {2014})}\BibitemShut {NoStop}%
\bibitem [{\citenamefont {de~Jong}\ \emph {et~al.}(2022)\citenamefont {de~Jong}
  \emph {et~al.}}]{deJong2022}%
  \BibitemOpen
  \bibfield  {author} {\bibinfo {author} {\bibfnamefont {T.~A.}\ \bibnamefont
  {de~Jong}} \emph {et~al.},\ }\bibfield  {title} {\bibinfo {title} {Imaging
  moir\'e deformation and dynamics in twisted bilayer graphene},\ }\href@noop
  {} {\bibfield  {journal} {\bibinfo  {journal} {Nat. Commun.}\ }\textbf
  {\bibinfo {volume} {13}},\ \bibinfo {pages} {70} (\bibinfo {year}
  {2022})}\BibitemShut {NoStop}%
\bibitem [{\citenamefont {Guinea}\ \emph {et~al.}(2010)\citenamefont {Guinea},
  \citenamefont {Katsnelson},\ and\ \citenamefont
  {Geim}}]{GuineaKatsnelsonGeim2010}%
  \BibitemOpen
  \bibfield  {author} {\bibinfo {author} {\bibfnamefont {F.}~\bibnamefont
  {Guinea}}, \bibinfo {author} {\bibfnamefont {M.~I.}\ \bibnamefont
  {Katsnelson}},\ and\ \bibinfo {author} {\bibfnamefont {A.~K.}\ \bibnamefont
  {Geim}},\ }\bibfield  {title} {\bibinfo {title} {Energy gaps and a zero-field
  quantum {Hall} effect in graphene by strain engineering},\ }\href
  {https://doi.org/10.1038/nphys1420} {\bibfield  {journal} {\bibinfo
  {journal} {Nat. Phys.}\ }\textbf {\bibinfo {volume} {6}},\ \bibinfo {pages}
  {30} (\bibinfo {year} {2010})}\BibitemShut {NoStop}%
\bibitem [{\citenamefont {Vozmediano}\ \emph {et~al.}(2010)\citenamefont
  {Vozmediano}, \citenamefont {Katsnelson},\ and\ \citenamefont
  {Guinea}}]{Katsnelson2010}%
  \BibitemOpen
  \bibfield  {author} {\bibinfo {author} {\bibfnamefont {M.~A.~H.}\
  \bibnamefont {Vozmediano}}, \bibinfo {author} {\bibfnamefont {M.~I.}\
  \bibnamefont {Katsnelson}},\ and\ \bibinfo {author} {\bibfnamefont
  {F.}~\bibnamefont {Guinea}},\ }\bibfield  {title} {\bibinfo {title} {Gauge
  fields in graphene},\ }\href@noop {} {\bibfield  {journal} {\bibinfo
  {journal} {Physics Reports}\ }\textbf {\bibinfo {volume} {496}},\ \bibinfo
  {pages} {109} (\bibinfo {year} {2010})}\BibitemShut {NoStop}%
\bibitem [{\citenamefont {Levy}\ \emph {et~al.}(2010)\citenamefont {Levy},
  \citenamefont {Burke}, \citenamefont {Meaker}, \citenamefont {Panlasigui},
  \citenamefont {Zettl}, \citenamefont {Guinea}, \citenamefont {Castro~Neto},\
  and\ \citenamefont {Crommie}}]{Levy2010}%
  \BibitemOpen
  \bibfield  {author} {\bibinfo {author} {\bibfnamefont {N.}~\bibnamefont
  {Levy}}, \bibinfo {author} {\bibfnamefont {S.~A.}\ \bibnamefont {Burke}},
  \bibinfo {author} {\bibfnamefont {K.~L.}\ \bibnamefont {Meaker}}, \bibinfo
  {author} {\bibfnamefont {M.}~\bibnamefont {Panlasigui}}, \bibinfo {author}
  {\bibfnamefont {A.}~\bibnamefont {Zettl}}, \bibinfo {author} {\bibfnamefont
  {F.}~\bibnamefont {Guinea}}, \bibinfo {author} {\bibfnamefont {A.~H.}\
  \bibnamefont {Castro~Neto}},\ and\ \bibinfo {author} {\bibfnamefont {M.~F.}\
  \bibnamefont {Crommie}},\ }\bibfield  {title} {\bibinfo {title}
  {Strain-induced pseudo-magnetic fields greater than 300 tesla in graphene
  nanobubbles},\ }\href {https://doi.org/10.1126/science.1191700} {\bibfield
  {journal} {\bibinfo  {journal} {Science}\ }\textbf {\bibinfo {volume}
  {329}},\ \bibinfo {pages} {544} (\bibinfo {year} {2010})}\BibitemShut
  {NoStop}%
\bibitem [{\citenamefont {Aharonov}\ and\ \citenamefont
  {Bohm}(1959)}]{AharonovBohm1959}%
  \BibitemOpen
  \bibfield  {author} {\bibinfo {author} {\bibfnamefont {Y.}~\bibnamefont
  {Aharonov}}\ and\ \bibinfo {author} {\bibfnamefont {D.}~\bibnamefont
  {Bohm}},\ }\bibfield  {title} {\bibinfo {title} {Significance of
  electromagnetic potentials in the quantum theory},\ }\href@noop {} {\bibfield
   {journal} {\bibinfo  {journal} {Phys. Rev.}\ }\textbf {\bibinfo {volume}
  {115}},\ \bibinfo {pages} {485} (\bibinfo {year} {1959})}\BibitemShut
  {NoStop}%
\bibitem [{\citenamefont {Kawamura}(1978)}]{Kawamura1978}%
  \BibitemOpen
  \bibfield  {author} {\bibinfo {author} {\bibfnamefont {K.}~\bibnamefont
  {Kawamura}},\ }\bibfield  {title} {\bibinfo {title} {A new theory on
  scattering of electrons due to spiral dislocations},\ }\href
  {https://doi.org/10.1007/BF01313193} {\bibfield  {journal} {\bibinfo
  {journal} {Z. Phys. B}\ }\textbf {\bibinfo {volume} {29}},\ \bibinfo {pages}
  {101} (\bibinfo {year} {1978})}\BibitemShut {NoStop}%
\bibitem [{\citenamefont {Mesaros}\ \emph {et~al.}(2009)\citenamefont
  {Mesaros}, \citenamefont {Sadri},\ and\ \citenamefont
  {Zaanen}}]{Mesaros2009}%
  \BibitemOpen
  \bibfield  {author} {\bibinfo {author} {\bibfnamefont {A.}~\bibnamefont
  {Mesaros}}, \bibinfo {author} {\bibfnamefont {D.}~\bibnamefont {Sadri}},\
  and\ \bibinfo {author} {\bibfnamefont {J.}~\bibnamefont {Zaanen}},\
  }\bibfield  {title} {\bibinfo {title} {{B}erry phase of dislocations in
  graphene and valley conserving decoherence},\ }\href
  {https://doi.org/10.1103/PhysRevB.79.155111} {\bibfield  {journal} {\bibinfo
  {journal} {Phys. Rev. B}\ }\textbf {\bibinfo {volume} {79}},\ \bibinfo
  {pages} {155111} (\bibinfo {year} {2009})}\BibitemShut {NoStop}%
\bibitem [{\citenamefont {Garcia}\ \emph {et~al.}(2026)\citenamefont {Garcia},
  \citenamefont {Carvalho},\ and\ \citenamefont {Furtado}}]{Garcia2026}%
  \BibitemOpen
  \bibfield  {author} {\bibinfo {author} {\bibfnamefont {G.~Q.}\ \bibnamefont
  {Garcia}}, \bibinfo {author} {\bibfnamefont {A.~M. d.~M.}\ \bibnamefont
  {Carvalho}},\ and\ \bibinfo {author} {\bibfnamefont {C.}~\bibnamefont
  {Furtado}},\ }\href@noop {} {\bibinfo {title} {Torsion, valley holonomy, and
  {B}erry phases of quasiparticles encircling dislocations and defect complexes
  in graphene}} (\bibinfo {year} {2026}),\ \bibinfo {note}
  {arXiv:2611.04938}\BibitemShut {NoStop}%
\bibitem [{\citenamefont {Po}\ \emph {et~al.}(2018)\citenamefont {Po},
  \citenamefont {Zou}, \citenamefont {Vishwanath},\ and\ \citenamefont
  {Senthil}}]{Po2018}%
  \BibitemOpen
  \bibfield  {author} {\bibinfo {author} {\bibfnamefont {H.~C.}\ \bibnamefont
  {Po}}, \bibinfo {author} {\bibfnamefont {L.}~\bibnamefont {Zou}}, \bibinfo
  {author} {\bibfnamefont {A.}~\bibnamefont {Vishwanath}},\ and\ \bibinfo
  {author} {\bibfnamefont {T.}~\bibnamefont {Senthil}},\ }\bibfield  {title}
  {\bibinfo {title} {Origin of {M}ott insulating behavior and superconductivity
  in twisted bilayer graphene},\ }\href@noop {} {\bibfield  {journal} {\bibinfo
   {journal} {Phys. Rev. X}\ }\textbf {\bibinfo {volume} {8}},\ \bibinfo
  {pages} {031089} (\bibinfo {year} {2018})}\BibitemShut {NoStop}%
\bibitem [{\citenamefont {Haldane}(2004)}]{Haldane2004}%
  \BibitemOpen
  \bibfield  {author} {\bibinfo {author} {\bibfnamefont {F.~D.~M.}\
  \bibnamefont {Haldane}},\ }\bibfield  {title} {\bibinfo {title} {{Berry}
  curvature on the {Fermi} surface: Anomalous {Hall} effect as a topological
  {Fermi}-liquid property},\ }\href
  {https://doi.org/10.1103/PhysRevLett.93.206602} {\bibfield  {journal}
  {\bibinfo  {journal} {Phys. Rev. Lett.}\ }\textbf {\bibinfo {volume} {93}},\
  \bibinfo {pages} {206602} (\bibinfo {year} {2004})}\BibitemShut {NoStop}%
\bibitem [{\citenamefont {Xiao}\ \emph {et~al.}(2007)\citenamefont {Xiao},
  \citenamefont {Yao},\ and\ \citenamefont {Niu}}]{Xiao2007}%
  \BibitemOpen
  \bibfield  {author} {\bibinfo {author} {\bibfnamefont {D.}~\bibnamefont
  {Xiao}}, \bibinfo {author} {\bibfnamefont {W.}~\bibnamefont {Yao}},\ and\
  \bibinfo {author} {\bibfnamefont {Q.}~\bibnamefont {Niu}},\ }\bibfield
  {title} {\bibinfo {title} {Valley-contrasting physics in graphene: magnetic
  moment and topological transport},\ }\href@noop {} {\bibfield  {journal}
  {\bibinfo  {journal} {Phys. Rev. Lett.}\ }\textbf {\bibinfo {volume} {99}},\
  \bibinfo {pages} {236809} (\bibinfo {year} {2007})}\BibitemShut {NoStop}%
\bibitem [{\citenamefont {Gorbachev}\ \emph {et~al.}(2014)\citenamefont
  {Gorbachev} \emph {et~al.}}]{Gorbachev2014}%
  \BibitemOpen
  \bibfield  {author} {\bibinfo {author} {\bibfnamefont {R.~V.}\ \bibnamefont
  {Gorbachev}} \emph {et~al.},\ }\bibfield  {title} {\bibinfo {title}
  {Detecting topological currents in graphene superlattices},\ }\href@noop {}
  {\bibfield  {journal} {\bibinfo  {journal} {Science}\ }\textbf {\bibinfo
  {volume} {346}},\ \bibinfo {pages} {448} (\bibinfo {year}
  {2014})}\BibitemShut {NoStop}%
\bibitem [{\citenamefont {Sinitsyn}\ \emph {et~al.}(2006)\citenamefont
  {Sinitsyn}, \citenamefont {Niu},\ and\ \citenamefont
  {MacDonald}}]{Sinitsyn2006}%
  \BibitemOpen
  \bibfield  {author} {\bibinfo {author} {\bibfnamefont {N.~A.}\ \bibnamefont
  {Sinitsyn}}, \bibinfo {author} {\bibfnamefont {Q.}~\bibnamefont {Niu}},\ and\
  \bibinfo {author} {\bibfnamefont {A.~H.}\ \bibnamefont {MacDonald}},\
  }\bibfield  {title} {\bibinfo {title} {Coordinate shift in the semiclassical
  {Boltzmann} equation and the anomalous {Hall} effect},\ }\href
  {https://doi.org/10.1103/PhysRevB.73.075318} {\bibfield  {journal} {\bibinfo
  {journal} {Phys. Rev. B}\ }\textbf {\bibinfo {volume} {73}},\ \bibinfo
  {pages} {075318} (\bibinfo {year} {2006})}\BibitemShut {NoStop}%
\bibitem [{\citenamefont {Sinitsyn}\ \emph {et~al.}(2007)\citenamefont
  {Sinitsyn}, \citenamefont {MacDonald}, \citenamefont {Jungwirth},
  \citenamefont {Dugaev},\ and\ \citenamefont {Sinova}}]{Sinitsyn2007}%
  \BibitemOpen
  \bibfield  {author} {\bibinfo {author} {\bibfnamefont {N.~A.}\ \bibnamefont
  {Sinitsyn}}, \bibinfo {author} {\bibfnamefont {A.~H.}\ \bibnamefont
  {MacDonald}}, \bibinfo {author} {\bibfnamefont {T.}~\bibnamefont
  {Jungwirth}}, \bibinfo {author} {\bibfnamefont {V.~K.}\ \bibnamefont
  {Dugaev}},\ and\ \bibinfo {author} {\bibfnamefont {J.}~\bibnamefont
  {Sinova}},\ }\bibfield  {title} {\bibinfo {title} {Anomalous {Hall} effect in
  a two-dimensional {Dirac} band: The link between the {Kubo-Streda} formula
  and the semiclassical {Boltzmann} equation approach},\ }\href
  {https://doi.org/10.1103/PhysRevB.75.045315} {\bibfield  {journal} {\bibinfo
  {journal} {Phys. Rev. B}\ }\textbf {\bibinfo {volume} {75}},\ \bibinfo
  {pages} {045315} (\bibinfo {year} {2007})}\BibitemShut {NoStop}%
\bibitem [{\citenamefont {Sinitsyn}(2008)}]{Sinitsyn2008}%
  \BibitemOpen
  \bibfield  {author} {\bibinfo {author} {\bibfnamefont {N.~A.}\ \bibnamefont
  {Sinitsyn}},\ }\bibfield  {title} {\bibinfo {title} {Semiclassical theories
  of the anomalous {Hall} effect},\ }\href
  {https://doi.org/10.1088/0953-8984/20/02/023201} {\bibfield  {journal}
  {\bibinfo  {journal} {J. Phys.: Condens. Matter}\ }\textbf {\bibinfo {volume}
  {20}},\ \bibinfo {pages} {023201} (\bibinfo {year} {2008})}\BibitemShut
  {NoStop}%
\bibitem [{\citenamefont {Nagaosa}\ \emph {et~al.}(2010)\citenamefont
  {Nagaosa}, \citenamefont {Sinova}, \citenamefont {Onoda}, \citenamefont
  {MacDonald},\ and\ \citenamefont {Ong}}]{Nagaosa2010}%
  \BibitemOpen
  \bibfield  {author} {\bibinfo {author} {\bibfnamefont {N.}~\bibnamefont
  {Nagaosa}}, \bibinfo {author} {\bibfnamefont {J.}~\bibnamefont {Sinova}},
  \bibinfo {author} {\bibfnamefont {S.}~\bibnamefont {Onoda}}, \bibinfo
  {author} {\bibfnamefont {A.~H.}\ \bibnamefont {MacDonald}},\ and\ \bibinfo
  {author} {\bibfnamefont {N.~P.}\ \bibnamefont {Ong}},\ }\bibfield  {title}
  {\bibinfo {title} {Anomalous {Hall} effect},\ }\href
  {https://doi.org/10.1103/RevModPhys.82.1539} {\bibfield  {journal} {\bibinfo
  {journal} {Rev. Mod. Phys.}\ }\textbf {\bibinfo {volume} {82}},\ \bibinfo
  {pages} {1539} (\bibinfo {year} {2010})}\BibitemShut {NoStop}%
\bibitem [{\citenamefont {Ado}\ \emph {et~al.}(2016)\citenamefont {Ado},
  \citenamefont {Dmitriev}, \citenamefont {Ostrovsky},\ and\ \citenamefont
  {Titov}}]{Ado2016}%
  \BibitemOpen
  \bibfield  {author} {\bibinfo {author} {\bibfnamefont {I.~A.}\ \bibnamefont
  {Ado}}, \bibinfo {author} {\bibfnamefont {I.~A.}\ \bibnamefont {Dmitriev}},
  \bibinfo {author} {\bibfnamefont {P.~M.}\ \bibnamefont {Ostrovsky}},\ and\
  \bibinfo {author} {\bibfnamefont {M.}~\bibnamefont {Titov}},\ }\bibfield
  {title} {\bibinfo {title} {Anomalous {Hall} effect in a {2D} {Rashba}
  ferromagnet},\ }\href {https://doi.org/10.1103/PhysRevLett.117.046601}
  {\bibfield  {journal} {\bibinfo  {journal} {Phys. Rev. Lett.}\ }\textbf
  {\bibinfo {volume} {117}},\ \bibinfo {pages} {046601} (\bibinfo {year}
  {2016})}\BibitemShut {NoStop}%
\bibitem [{\citenamefont {Messica}\ \emph {et~al.}(2023)\citenamefont
  {Messica}, \citenamefont {Gutman},\ and\ \citenamefont
  {Ostrovsky}}]{Messica2023}%
  \BibitemOpen
  \bibfield  {author} {\bibinfo {author} {\bibfnamefont {Y.}~\bibnamefont
  {Messica}}, \bibinfo {author} {\bibfnamefont {D.~B.}\ \bibnamefont
  {Gutman}},\ and\ \bibinfo {author} {\bibfnamefont {P.~M.}\ \bibnamefont
  {Ostrovsky}},\ }\bibfield  {title} {\bibinfo {title} {Anomalous {Hall} effect
  in disordered {Weyl} semimetals},\ }\href
  {https://doi.org/10.1103/PhysRevB.108.045121} {\bibfield  {journal} {\bibinfo
   {journal} {Phys. Rev. B}\ }\textbf {\bibinfo {volume} {108}},\ \bibinfo
  {pages} {045121} (\bibinfo {year} {2023})}\BibitemShut {NoStop}%
\bibitem [{\citenamefont {Xu}\ \emph {et~al.}(2017)\citenamefont {Xu},
  \citenamefont {Huang}, \citenamefont {Huang},\ and\ \citenamefont
  {Lai}}]{Xu2017}%
  \BibitemOpen
  \bibfield  {author} {\bibinfo {author} {\bibfnamefont {H.-Y.}\ \bibnamefont
  {Xu}}, \bibinfo {author} {\bibfnamefont {L.}~\bibnamefont {Huang}}, \bibinfo
  {author} {\bibfnamefont {D.}~\bibnamefont {Huang}},\ and\ \bibinfo {author}
  {\bibfnamefont {Y.-C.}\ \bibnamefont {Lai}},\ }\bibfield  {title} {\bibinfo
  {title} {Geometric valley {H}all effect and valley filtering through a
  singular {B}erry flux},\ }\href {https://doi.org/10.1103/PhysRevB.96.045412}
  {\bibfield  {journal} {\bibinfo  {journal} {Phys. Rev. B}\ }\textbf {\bibinfo
  {volume} {96}},\ \bibinfo {pages} {045412} (\bibinfo {year}
  {2017})}\BibitemShut {NoStop}%
\bibitem [{\citenamefont {Bistritzer}\ and\ \citenamefont
  {MacDonald}(2011)}]{BistritzerMacDonald2011}%
  \BibitemOpen
  \bibfield  {author} {\bibinfo {author} {\bibfnamefont {R.}~\bibnamefont
  {Bistritzer}}\ and\ \bibinfo {author} {\bibfnamefont {A.~H.}\ \bibnamefont
  {MacDonald}},\ }\bibfield  {title} {\bibinfo {title} {Moir{\'e} bands in
  twisted double-layer graphene},\ }\href
  {https://doi.org/10.1073/pnas.1108174108} {\bibfield  {journal} {\bibinfo
  {journal} {Proc. Natl. Acad. Sci. U.S.A.}\ }\textbf {\bibinfo {volume}
  {108}},\ \bibinfo {pages} {12233} (\bibinfo {year} {2011})}\BibitemShut
  {NoStop}%
\bibitem [{SM()}]{SM}%
  \BibitemOpen
  \bibinfo {note} {See the Supplemental Material following the main text for
  the derivations, the scattering calculations and the atomistic
  model}\BibitemShut {NoStop}%
\bibitem [{\citenamefont {Ochoa}(2020)}]{Ochoa2020}%
  \BibitemOpen
  \bibfield  {author} {\bibinfo {author} {\bibfnamefont {H.}~\bibnamefont
  {Ochoa}},\ }\bibfield  {title} {\bibinfo {title} {Strain-induced excitonic
  instability in twisted bilayer graphene},\ }\href
  {https://doi.org/10.1103/PhysRevB.102.201107} {\bibfield  {journal} {\bibinfo
   {journal} {Phys. Rev. B}\ }\textbf {\bibinfo {volume} {102}},\ \bibinfo
  {pages} {201107(R)} (\bibinfo {year} {2020})}\BibitemShut {NoStop}%
\bibitem [{\citenamefont {Sharpe}\ \emph {et~al.}(2019)\citenamefont {Sharpe}
  \emph {et~al.}}]{Sharpe2019}%
  \BibitemOpen
  \bibfield  {author} {\bibinfo {author} {\bibfnamefont {A.~L.}\ \bibnamefont
  {Sharpe}} \emph {et~al.},\ }\bibfield  {title} {\bibinfo {title} {Emergent
  ferromagnetism near three-quarters filling in twisted bilayer graphene},\
  }\href@noop {} {\bibfield  {journal} {\bibinfo  {journal} {Science}\ }\textbf
  {\bibinfo {volume} {365}},\ \bibinfo {pages} {605} (\bibinfo {year}
  {2019})}\BibitemShut {NoStop}%
\bibitem [{\citenamefont {Serlin}\ \emph {et~al.}(2020)\citenamefont {Serlin}
  \emph {et~al.}}]{Serlin2020}%
  \BibitemOpen
  \bibfield  {author} {\bibinfo {author} {\bibfnamefont {M.}~\bibnamefont
  {Serlin}} \emph {et~al.},\ }\bibfield  {title} {\bibinfo {title} {Intrinsic
  quantized anomalous {H}all effect in a moir\'e heterostructure},\ }\href@noop
  {} {\bibfield  {journal} {\bibinfo  {journal} {Science}\ }\textbf {\bibinfo
  {volume} {367}},\ \bibinfo {pages} {900} (\bibinfo {year}
  {2020})}\BibitemShut {NoStop}%
\bibitem [{\citenamefont {Grover}\ \emph {et~al.}(2022)\citenamefont {Grover}
  \emph {et~al.}}]{Grover2022}%
  \BibitemOpen
  \bibfield  {author} {\bibinfo {author} {\bibfnamefont {S.}~\bibnamefont
  {Grover}} \emph {et~al.},\ }\bibfield  {title} {\bibinfo {title} {{C}hern
  mosaic and {B}erry-curvature magnetism in magic-angle graphene},\ }\href@noop
  {} {\bibfield  {journal} {\bibinfo  {journal} {Nat. Phys.}\ }\textbf
  {\bibinfo {volume} {18}},\ \bibinfo {pages} {885} (\bibinfo {year}
  {2022})}\BibitemShut {NoStop}%
\bibitem [{\citenamefont {Pe{\~n}aranda}\ and\ \citenamefont
  {de~Juan}(2026)}]{Penaranda2026}%
  \BibitemOpen
  \bibfield  {author} {\bibinfo {author} {\bibfnamefont {F.}~\bibnamefont
  {Pe{\~n}aranda}}\ and\ \bibinfo {author} {\bibfnamefont {F.}~\bibnamefont
  {de~Juan}},\ }\bibfield  {title} {\bibinfo {title} {Transport signatures of
  valley polarization in graphene multilayers: In-plane linear
  magnetoconductivity vs anomalous {H}all effect},\ }\href@noop {} {\bibfield
  {journal} {\bibinfo  {journal} {arXiv:2605.16061}\ } (\bibinfo {year}
  {2026})}\BibitemShut {NoStop}%
\bibitem [{\citenamefont {Sonin}(1997)}]{Sonin1997}%
  \BibitemOpen
  \bibfield  {author} {\bibinfo {author} {\bibfnamefont {E.~B.}\ \bibnamefont
  {Sonin}},\ }\bibfield  {title} {\bibinfo {title} {Magnus force in superfluids
  and superconductors},\ }\href@noop {} {\bibfield  {journal} {\bibinfo
  {journal} {Phys. Rev. B}\ }\textbf {\bibinfo {volume} {55}},\ \bibinfo
  {pages} {485} (\bibinfo {year} {1997})}\BibitemShut {NoStop}%
\bibitem [{\citenamefont {Shelankov}(2000)}]{Shelankov2000}%
  \BibitemOpen
  \bibfield  {author} {\bibinfo {author} {\bibfnamefont {A.}~\bibnamefont
  {Shelankov}},\ }\bibfield  {title} {\bibinfo {title} {Paraxial propagation of
  a quantum charge in a random magnetic field},\ }\href
  {https://doi.org/10.1103/PhysRevB.62.3196} {\bibfield  {journal} {\bibinfo
  {journal} {Phys. Rev. B}\ }\textbf {\bibinfo {volume} {62}},\ \bibinfo
  {pages} {3196} (\bibinfo {year} {2000})}\BibitemShut {NoStop}%
\bibitem [{\citenamefont {Phinney}\ \emph {et~al.}(2021)\citenamefont
  {Phinney}, \citenamefont {Bandurin}, \citenamefont {Collignon}, \citenamefont
  {Dmitriev}, \citenamefont {Taniguchi}, \citenamefont {Watanabe},\ and\
  \citenamefont {Jarillo-Herrero}}]{Phinney2021}%
  \BibitemOpen
  \bibfield  {author} {\bibinfo {author} {\bibfnamefont {I.~Y.}\ \bibnamefont
  {Phinney}}, \bibinfo {author} {\bibfnamefont {D.~A.}\ \bibnamefont
  {Bandurin}}, \bibinfo {author} {\bibfnamefont {C.}~\bibnamefont {Collignon}},
  \bibinfo {author} {\bibfnamefont {I.~A.}\ \bibnamefont {Dmitriev}}, \bibinfo
  {author} {\bibfnamefont {T.}~\bibnamefont {Taniguchi}}, \bibinfo {author}
  {\bibfnamefont {K.}~\bibnamefont {Watanabe}},\ and\ \bibinfo {author}
  {\bibfnamefont {P.}~\bibnamefont {Jarillo-Herrero}},\ }\bibfield  {title}
  {\bibinfo {title} {Strong interminivalley scattering in twisted bilayer
  graphene revealed by high-temperature magneto-oscillations},\ }\href
  {https://doi.org/10.1103/PhysRevLett.127.056802} {\bibfield  {journal}
  {\bibinfo  {journal} {Phys. Rev. Lett.}\ }\textbf {\bibinfo {volume} {127}},\
  \bibinfo {pages} {056802} (\bibinfo {year} {2021})}\BibitemShut {NoStop}%
\bibitem [{\citenamefont {Vasyukov}\ \emph {et~al.}(2013)\citenamefont
  {Vasyukov} \emph {et~al.}}]{Vasyukov2013}%
  \BibitemOpen
  \bibfield  {author} {\bibinfo {author} {\bibfnamefont {D.}~\bibnamefont
  {Vasyukov}} \emph {et~al.},\ }\bibfield  {title} {\bibinfo {title} {A
  scanning superconducting quantum interference device with single electron
  spin sensitivity},\ }\href@noop {} {\bibfield  {journal} {\bibinfo  {journal}
  {Nat. Nanotechnol.}\ }\textbf {\bibinfo {volume} {8}},\ \bibinfo {pages}
  {639} (\bibinfo {year} {2013})}\BibitemShut {NoStop}%
\bibitem [{\citenamefont {Ku}\ \emph {et~al.}(2020)\citenamefont {Ku} \emph
  {et~al.}}]{Ku2020}%
  \BibitemOpen
  \bibfield  {author} {\bibinfo {author} {\bibfnamefont {M.~J.~H.}\
  \bibnamefont {Ku}} \emph {et~al.},\ }\bibfield  {title} {\bibinfo {title}
  {Imaging viscous flow of the {D}irac fluid in graphene},\ }\href@noop {}
  {\bibfield  {journal} {\bibinfo  {journal} {Nature}\ }\textbf {\bibinfo
  {volume} {583}},\ \bibinfo {pages} {537} (\bibinfo {year}
  {2020})}\BibitemShut {NoStop}%
\bibitem [{\citenamefont {Uri}\ \emph {et~al.}(2020)\citenamefont {Uri} \emph
  {et~al.}}]{Uri2020}%
  \BibitemOpen
  \bibfield  {author} {\bibinfo {author} {\bibfnamefont {A.}~\bibnamefont
  {Uri}} \emph {et~al.},\ }\bibfield  {title} {\bibinfo {title} {Mapping the
  twist-angle disorder and {L}andau levels in magic-angle graphene},\
  }\href@noop {} {\bibfield  {journal} {\bibinfo  {journal} {Nature}\ }\textbf
  {\bibinfo {volume} {581}},\ \bibinfo {pages} {47} (\bibinfo {year}
  {2020})}\BibitemShut {NoStop}%
\bibitem [{\citenamefont {De~Beule}\ \emph {et~al.}(2020)\citenamefont
  {De~Beule}, \citenamefont {Silvestrov}, \citenamefont {Liu},\ and\
  \citenamefont {Recher}}]{DeBeule2020}%
  \BibitemOpen
  \bibfield  {author} {\bibinfo {author} {\bibfnamefont {C.}~\bibnamefont
  {De~Beule}}, \bibinfo {author} {\bibfnamefont {P.~G.}\ \bibnamefont
  {Silvestrov}}, \bibinfo {author} {\bibfnamefont {M.-H.}\ \bibnamefont
  {Liu}},\ and\ \bibinfo {author} {\bibfnamefont {P.}~\bibnamefont {Recher}},\
  }\bibfield  {title} {\bibinfo {title} {Valley splitter and transverse valley
  focusing in twisted bilayer graphene},\ }\href
  {https://doi.org/10.1103/PhysRevResearch.2.043151} {\bibfield  {journal}
  {\bibinfo  {journal} {Phys. Rev. Research}\ }\textbf {\bibinfo {volume}
  {2}},\ \bibinfo {pages} {043151} (\bibinfo {year} {2020})}\BibitemShut
  {NoStop}%
\bibitem [{\citenamefont {Bonilla}\ \emph {et~al.}(2015)\citenamefont
  {Bonilla}, \citenamefont {Carpio}, \citenamefont {Gong},\ and\ \citenamefont
  {Warner}}]{Bonilla2015}%
  \BibitemOpen
  \bibfield  {author} {\bibinfo {author} {\bibfnamefont {L.~L.}\ \bibnamefont
  {Bonilla}}, \bibinfo {author} {\bibfnamefont {A.}~\bibnamefont {Carpio}},
  \bibinfo {author} {\bibfnamefont {C.}~\bibnamefont {Gong}},\ and\ \bibinfo
  {author} {\bibfnamefont {J.~H.}\ \bibnamefont {Warner}},\ }\bibfield  {title}
  {\bibinfo {title} {Measuring strain and rotation fields at the dislocation
  core in graphene},\ }\href@noop {} {\bibfield  {journal} {\bibinfo  {journal}
  {Phys. Rev. B}\ }\textbf {\bibinfo {volume} {92}},\ \bibinfo {pages} {155417}
  (\bibinfo {year} {2015})}\BibitemShut {NoStop}%
\bibitem [{\citenamefont {Balents}(2019)}]{Balents2019}%
  \BibitemOpen
  \bibfield  {author} {\bibinfo {author} {\bibfnamefont {L.}~\bibnamefont
  {Balents}},\ }\bibfield  {title} {\bibinfo {title} {General continuum model
  for twisted bilayer graphene and arbitrary smooth deformations},\ }\href@noop
  {} {\bibfield  {journal} {\bibinfo  {journal} {SciPost Phys.}\ }\textbf
  {\bibinfo {volume} {7}},\ \bibinfo {pages} {048} (\bibinfo {year}
  {2019})}\BibitemShut {NoStop}%
\bibitem [{\citenamefont {Ribeiro}\ \emph {et~al.}(2009)\citenamefont
  {Ribeiro}, \citenamefont {Pereira}, \citenamefont {Peres}, \citenamefont
  {Briddon},\ and\ \citenamefont {Castro~Neto}}]{Ribeiro2009}%
  \BibitemOpen
  \bibfield  {author} {\bibinfo {author} {\bibfnamefont {R.~M.}\ \bibnamefont
  {Ribeiro}}, \bibinfo {author} {\bibfnamefont {V.~M.}\ \bibnamefont
  {Pereira}}, \bibinfo {author} {\bibfnamefont {N.~M.~R.}\ \bibnamefont
  {Peres}}, \bibinfo {author} {\bibfnamefont {P.~R.}\ \bibnamefont {Briddon}},\
  and\ \bibinfo {author} {\bibfnamefont {A.~H.}\ \bibnamefont {Castro~Neto}},\
  }\bibfield  {title} {\bibinfo {title} {Strained graphene: tight-binding and
  density functional calculations},\ }\href@noop {} {\bibfield  {journal}
  {\bibinfo  {journal} {New J. Phys.}\ }\textbf {\bibinfo {volume} {11}},\
  \bibinfo {pages} {115002} (\bibinfo {year} {2009})}\BibitemShut {NoStop}%
\bibitem [{\citenamefont {Georgi}\ \emph {et~al.}(2017)\citenamefont {Georgi}
  \emph {et~al.}}]{Georgi2017}%
  \BibitemOpen
  \bibfield  {author} {\bibinfo {author} {\bibfnamefont {A.}~\bibnamefont
  {Georgi}} \emph {et~al.},\ }\bibfield  {title} {\bibinfo {title} {Tuning the
  pseudospin polarization of graphene by a pseudomagnetic field},\ }\href@noop
  {} {\bibfield  {journal} {\bibinfo  {journal} {Nano Lett.}\ }\textbf
  {\bibinfo {volume} {17}},\ \bibinfo {pages} {2240} (\bibinfo {year}
  {2017})}\BibitemShut {NoStop}%
\bibitem [{\citenamefont {{de Sousa Gerbert}}(1989)}]{Gerbert1989}%
  \BibitemOpen
  \bibfield  {author} {\bibinfo {author} {\bibfnamefont {P.}~\bibnamefont {{de
  Sousa Gerbert}}},\ }\bibfield  {title} {\bibinfo {title} {Fermions in an
  {A}haronov-{B}ohm field and cosmic strings},\ }\href
  {https://doi.org/10.1103/PhysRevD.40.1346} {\bibfield  {journal} {\bibinfo
  {journal} {Phys. Rev. D}\ }\textbf {\bibinfo {volume} {40}},\ \bibinfo
  {pages} {1346} (\bibinfo {year} {1989})}\BibitemShut {NoStop}%
\bibitem [{\citenamefont {Nam}\ and\ \citenamefont
  {Koshino}(2017)}]{NamKoshino2017}%
  \BibitemOpen
  \bibfield  {author} {\bibinfo {author} {\bibfnamefont {N.~N.~T.}\
  \bibnamefont {Nam}}\ and\ \bibinfo {author} {\bibfnamefont {M.}~\bibnamefont
  {Koshino}},\ }\bibfield  {title} {\bibinfo {title} {Lattice relaxation and
  energy band modulation in twisted bilayer graphene},\ }\href
  {https://doi.org/10.1103/PhysRevB.96.075311} {\bibfield  {journal} {\bibinfo
  {journal} {Phys. Rev. B}\ }\textbf {\bibinfo {volume} {96}},\ \bibinfo
  {pages} {075311} (\bibinfo {year} {2017})}\BibitemShut {NoStop}%
\bibitem [{\citenamefont {Slizovskiy}\ \emph {et~al.}(2021)\citenamefont
  {Slizovskiy}, \citenamefont {Garcia-Ruiz}, \citenamefont {Berdyugin},
  \citenamefont {Xin}, \citenamefont {Taniguchi}, \citenamefont {Watanabe},
  \citenamefont {Geim}, \citenamefont {Drummond},\ and\ \citenamefont
  {Fal'ko}}]{Slizovskiy2021}%
  \BibitemOpen
  \bibfield  {author} {\bibinfo {author} {\bibfnamefont {S.}~\bibnamefont
  {Slizovskiy}}, \bibinfo {author} {\bibfnamefont {A.}~\bibnamefont
  {Garcia-Ruiz}}, \bibinfo {author} {\bibfnamefont {A.~I.}\ \bibnamefont
  {Berdyugin}}, \bibinfo {author} {\bibfnamefont {N.}~\bibnamefont {Xin}},
  \bibinfo {author} {\bibfnamefont {T.}~\bibnamefont {Taniguchi}}, \bibinfo
  {author} {\bibfnamefont {K.}~\bibnamefont {Watanabe}}, \bibinfo {author}
  {\bibfnamefont {A.~K.}\ \bibnamefont {Geim}}, \bibinfo {author}
  {\bibfnamefont {N.~D.}\ \bibnamefont {Drummond}},\ and\ \bibinfo {author}
  {\bibfnamefont {V.~I.}\ \bibnamefont {Fal'ko}},\ }\bibfield  {title}
  {\bibinfo {title} {Out-of-plane dielectric susceptibility of graphene in
  twistronic and {B}ernal bilayers},\ }\href
  {https://doi.org/10.1021/acs.nanolett.1c02211} {\bibfield  {journal}
  {\bibinfo  {journal} {Nano Lett.}\ }\textbf {\bibinfo {volume} {21}},\
  \bibinfo {pages} {6678} (\bibinfo {year} {2021})}\BibitemShut {NoStop}%
\bibitem [{\citenamefont {Tseng}\ \emph {et~al.}(2022)\citenamefont {Tseng},
  \citenamefont {Ma}, \citenamefont {Liu}, \citenamefont {Watanabe},
  \citenamefont {Taniguchi}, \citenamefont {Chu},\ and\ \citenamefont
  {Yankowitz}}]{Tseng2022}%
  \BibitemOpen
  \bibfield  {author} {\bibinfo {author} {\bibfnamefont {C.-C.}\ \bibnamefont
  {Tseng}}, \bibinfo {author} {\bibfnamefont {X.}~\bibnamefont {Ma}}, \bibinfo
  {author} {\bibfnamefont {Z.}~\bibnamefont {Liu}}, \bibinfo {author}
  {\bibfnamefont {K.}~\bibnamefont {Watanabe}}, \bibinfo {author}
  {\bibfnamefont {T.}~\bibnamefont {Taniguchi}}, \bibinfo {author}
  {\bibfnamefont {J.-H.}\ \bibnamefont {Chu}},\ and\ \bibinfo {author}
  {\bibfnamefont {M.}~\bibnamefont {Yankowitz}},\ }\bibfield  {title} {\bibinfo
  {title} {Anomalous {Hall} effect at half filling in twisted bilayer
  graphene},\ }\href {https://doi.org/10.1038/s41567-022-01697-7} {\bibfield
  {journal} {\bibinfo  {journal} {Nat. Phys.}\ }\textbf {\bibinfo {volume}
  {18}},\ \bibinfo {pages} {1038} (\bibinfo {year} {2022})}\BibitemShut
  {NoStop}%
\bibitem [{\citenamefont {He}\ \emph {et~al.}(2022)\citenamefont {He},
  \citenamefont {Koon}, \citenamefont {Isobe}, \citenamefont {Tan},
  \citenamefont {Hu}, \citenamefont {Neto}, \citenamefont {Fu},\ and\
  \citenamefont {Yang}}]{He2022NatNano}%
  \BibitemOpen
  \bibfield  {author} {\bibinfo {author} {\bibfnamefont {P.}~\bibnamefont
  {He}}, \bibinfo {author} {\bibfnamefont {G.~K.~W.}\ \bibnamefont {Koon}},
  \bibinfo {author} {\bibfnamefont {H.}~\bibnamefont {Isobe}}, \bibinfo
  {author} {\bibfnamefont {J.~Y.}\ \bibnamefont {Tan}}, \bibinfo {author}
  {\bibfnamefont {J.}~\bibnamefont {Hu}}, \bibinfo {author} {\bibfnamefont
  {A.~H.~C.}\ \bibnamefont {Neto}}, \bibinfo {author} {\bibfnamefont
  {L.}~\bibnamefont {Fu}},\ and\ \bibinfo {author} {\bibfnamefont
  {H.}~\bibnamefont {Yang}},\ }\bibfield  {title} {\bibinfo {title} {Graphene
  moir\'e superlattices with giant quantum nonlinearity of chiral {B}loch
  electrons},\ }\href@noop {} {\bibfield  {journal} {\bibinfo  {journal} {Nat.
  Nanotechnol.}\ }\textbf {\bibinfo {volume} {17}},\ \bibinfo {pages} {378}
  (\bibinfo {year} {2022})}\BibitemShut {NoStop}%
\bibitem [{\citenamefont {Duan}\ \emph {et~al.}(2022)\citenamefont {Duan},
  \citenamefont {Jian}, \citenamefont {Gao}, \citenamefont {Peng},
  \citenamefont {Zhong}, \citenamefont {Feng}, \citenamefont {Mao},\ and\
  \citenamefont {Yao}}]{Duan2022}%
  \BibitemOpen
  \bibfield  {author} {\bibinfo {author} {\bibfnamefont {J.}~\bibnamefont
  {Duan}}, \bibinfo {author} {\bibfnamefont {Y.}~\bibnamefont {Jian}}, \bibinfo
  {author} {\bibfnamefont {Y.}~\bibnamefont {Gao}}, \bibinfo {author}
  {\bibfnamefont {H.}~\bibnamefont {Peng}}, \bibinfo {author} {\bibfnamefont
  {J.}~\bibnamefont {Zhong}}, \bibinfo {author} {\bibfnamefont
  {Q.}~\bibnamefont {Feng}}, \bibinfo {author} {\bibfnamefont {J.}~\bibnamefont
  {Mao}},\ and\ \bibinfo {author} {\bibfnamefont {Y.}~\bibnamefont {Yao}},\
  }\bibfield  {title} {\bibinfo {title} {Giant second-order nonlinear {H}all
  effect in twisted bilayer graphene},\ }\href@noop {} {\bibfield  {journal}
  {\bibinfo  {journal} {Phys. Rev. Lett.}\ }\textbf {\bibinfo {volume} {129}},\
  \bibinfo {pages} {186801} (\bibinfo {year} {2022})}\BibitemShut {NoStop}%
\bibitem [{\citenamefont {Sundaram}\ and\ \citenamefont
  {Niu}(1999)}]{Sundaram1999}%
  \BibitemOpen
  \bibfield  {author} {\bibinfo {author} {\bibfnamefont {G.}~\bibnamefont
  {Sundaram}}\ and\ \bibinfo {author} {\bibfnamefont {Q.}~\bibnamefont {Niu}},\
  }\bibfield  {title} {\bibinfo {title} {Wave-packet dynamics in slowly
  perturbed crystals: Gradient corrections and {B}erry-phase effects},\
  }\href@noop {} {\bibfield  {journal} {\bibinfo  {journal} {Phys. Rev. B}\
  }\textbf {\bibinfo {volume} {59}},\ \bibinfo {pages} {14915} (\bibinfo {year}
  {1999})}\BibitemShut {NoStop}%
\bibitem [{\citenamefont {Xiao}\ \emph {et~al.}(2010)\citenamefont {Xiao},
  \citenamefont {Chang},\ and\ \citenamefont {Niu}}]{Xiao2010}%
  \BibitemOpen
  \bibfield  {author} {\bibinfo {author} {\bibfnamefont {D.}~\bibnamefont
  {Xiao}}, \bibinfo {author} {\bibfnamefont {M.-C.}\ \bibnamefont {Chang}},\
  and\ \bibinfo {author} {\bibfnamefont {Q.}~\bibnamefont {Niu}},\ }\bibfield
  {title} {\bibinfo {title} {{B}erry phase effects on electronic properties},\
  }\href@noop {} {\bibfield  {journal} {\bibinfo  {journal} {Rev. Mod. Phys.}\
  }\textbf {\bibinfo {volume} {82}},\ \bibinfo {pages} {1959} (\bibinfo {year}
  {2010})}\BibitemShut {NoStop}%
\bibitem [{\citenamefont {Pereira}\ \emph {et~al.}(2009)\citenamefont
  {Pereira}, \citenamefont {Castro~Neto},\ and\ \citenamefont
  {Peres}}]{Pereira2009}%
  \BibitemOpen
  \bibfield  {author} {\bibinfo {author} {\bibfnamefont {V.~M.}\ \bibnamefont
  {Pereira}}, \bibinfo {author} {\bibfnamefont {A.~H.}\ \bibnamefont
  {Castro~Neto}},\ and\ \bibinfo {author} {\bibfnamefont {N.~M.~R.}\
  \bibnamefont {Peres}},\ }\bibfield  {title} {\bibinfo {title} {Tight-binding
  approach to uniaxial strain in graphene},\ }\href
  {https://doi.org/10.1103/PhysRevB.80.045401} {\bibfield  {journal} {\bibinfo
  {journal} {Phys. Rev. B}\ }\textbf {\bibinfo {volume} {80}},\ \bibinfo
  {pages} {045401} (\bibinfo {year} {2009})}\BibitemShut {NoStop}%
\bibitem [{\citenamefont {Wei{\ss}e}\ \emph {et~al.}(2006)\citenamefont
  {Wei{\ss}e}, \citenamefont {Wellein}, \citenamefont {Alvermann},\ and\
  \citenamefont {Fehske}}]{Weisse2006}%
  \BibitemOpen
  \bibfield  {author} {\bibinfo {author} {\bibfnamefont {A.}~\bibnamefont
  {Wei{\ss}e}}, \bibinfo {author} {\bibfnamefont {G.}~\bibnamefont {Wellein}},
  \bibinfo {author} {\bibfnamefont {A.}~\bibnamefont {Alvermann}},\ and\
  \bibinfo {author} {\bibfnamefont {H.}~\bibnamefont {Fehske}},\ }\bibfield
  {title} {\bibinfo {title} {The kernel polynomial method},\ }\href
  {https://doi.org/10.1103/RevModPhys.78.275} {\bibfield  {journal} {\bibinfo
  {journal} {Rev. Mod. Phys.}\ }\textbf {\bibinfo {volume} {78}},\ \bibinfo
  {pages} {275} (\bibinfo {year} {2006})}\BibitemShut {NoStop}%
\end{thebibliography}%
\end{document}